\documentclass[acmsmall,screen,nonacm]{acmart}

\usepackage{multirow}
\usepackage{array}
\usepackage{tablefootnote}
\usepackage{algorithm}
\usepackage[noend]{algpseudocode}
\makeatletter
\def\theHALG@line{\arabic{algorithm}.\arabic{ALG@line}}
\makeatother
\usepackage[nameinlink]{cleveref}
\usepackage{flafter}
\usepackage{placeins}
\usepackage{tikz}
\usepackage{xspace}
\usetikzlibrary{arrows.meta,calc,patterns,positioning}
\usepackage[only,llbracket,rrbracket]{stmaryrd}
\DeclareFontFamily{U}{stmry}{}
\DeclareFontShape{U}{stmry}{m}{n}{%
    <-6>stmary5 <6-7>stmary6 <7-8>stmary7
    <8-9>stmary8 <9-10>stmary9 <10->stmary10
}{}
\SetSymbolFont{stmry}{bold}{U}{stmry}{m}{n}

\theoremstyle{acmplain}
\newtheorem{theorem}{Theorem}[section]
\newtheorem{lemma}{Lemma}[section]
\newtheorem{corollary}{Corollary}[section]

\newcommand{\toolnameplain}{RelLens}
\newcommand{\toolname}{\textnormal{\textsc{\toolnameplain}}\xspace}
\newcommand{\papertitle}{\toolname: Relational Reasoning for Floating-Point Constraint Solving}

\makeatletter
\newcommand{\parahead}[1]{%
  \@startsection{paragraph}{4}{\z@}%
    {-\smallskipamount}{-.5em}{\normalfont\bfseries}*{#1}}
\makeatother

\AtBeginDocument{}
\setcopyright{none}
\renewcommand\footnotetextcopyrightpermission[1]{}
\begin{document}
\title{\papertitle}

\author{Junjie Li}
\orcid{0009-0005-3751-9281}
\email{junjieli0722@hnu.edu.cn}
\author{Yufeng Zhang}
\orcid{0000-0001-6082-4501}
\authornote{Yufeng Zhang and Kenli Li are the corresponding authors.}
\email{yufengzhang@hnu.edu.cn}
\author{Kenli Li}
\orcid{0000-0002-2635-7716}
\authornotemark[1]
\email{lkl@hnu.edu.cn}
\affiliation{%
  \institution{College of Computer Science and Electronic Engineering,
    Hunan University}
  \city{Changsha}
  \country{China}}
\author{Zhenbang Chen}
\orcid{0000-0002-4066-7892}
\email{zbchen@nudt.edu.cn}
\author{Ji Wang}
\orcid{0000-0003-0637-8744}
\email{wj@nudt.edu.cn}
\affiliation{%
  \institution{College of Computer Science and Technology,
    National University of Defense Technology}
  \city{Changsha}
  \country{China}}
\renewcommand{\shortauthors}{Junjie Li et al.}

\begin{abstract}
Floating-point constraint solving is challenging due to the complex semantics of floating-point arithmetic and nonlinear computations.
Constraint programming (CP) provides a sound and complete
approach to floating-point constraint solving.
However, conventional floating-point CP primarily relies
on interval representations, which fail to capture
relations among variables.
This limitation may compromise the solving efficiency.

We present \toolname, a floating-point constraint solver
that extends interval-based CP with relational reasoning.
To support this reasoning, we develop rounding-aware
Taylor models for arithmetic expressions in floating-point
constraints.
Each Taylor model consists of a polynomial part and an
interval remainder. The former captures dependencies
among the original variables, while the latter bounds
higher-order terms and accumulated rounding errors.
Building on these models, \toolname strengthens
floating-point constraint solving in three ways.
First, Taylor model-based contraction strengthens domain
contraction within individual constraints beyond
interval propagation.
Second, joint conflict detection detects conflicts across
constraints by checking
the satisfiability of joint linear
relaxations derived from these models.
Third, Taylor model-guided search
exploits the retained
relational information to guide variable selection and
branch ordering.
Finally, we show that integrating these techniques yields
a floating-point CP solver that is both sound and complete.

We conduct extensive experiments comparing \toolname with
five complete and six incomplete floating-point solvers
on SMT-LIB and program-derived benchmarks.
Compared with the state-of-the-art (SOTA) complete baselines,
\toolname solves the most instances on both benchmark
sets, solving all 40,651 SMT-LIB instances and 1,637
of the 1,678 program-derived instances.
It further achieves PAR-2 reductions of 98.6\% and
44.9\%, respectively.
On the common satisfiable subsets supported by all
incomplete solvers, \toolname solves the most instances,
finding models for all 240 SMT-LIB instances and all
834 program-derived instances.
It further achieves PAR-2 reductions of 99.0\% and
98.6\%, respectively, relative to the corresponding
SOTA incomplete baselines.
An ablation study further demonstrates the effectiveness of the key components.

\end{abstract}


\maketitle
\hypersetup{pdfauthor={Junjie Li, Yufeng Zhang, Kenli Li, Zhenbang Chen, Ji Wang}}


\section{Introduction}
\label{sec:introduction}

Floating-point constraint solving plays an important role in
program
verification~\cite{darulova2014sound,ponsini2016verifying}, symbolic
execution~\cite{collingbourne2011symbolic,liew2017floating,guo2020efficient},
and compiler correctness checking~\cite{notzli2016lifejacket,menendez2016alive}.
An important problem in floating-point constraint solving is
deciding the satisfiability of quantifier-free
floating-point (\texttt{QF\_FP}) formulas in satisfiability modulo theories (SMT)~\cite{brain2015automatable}.
However, solving such formulas remains challenging because nonlinear
numerical relationships must be reasoned about under rounding,
exceptional values, and non-associativity~\cite{goldberg1991every,brain2015automatable}.

Existing approaches to floating-point constraint solving
follow several distinct paradigms.
Bit-precise SMT solvers employ bit-blasting to reduce
floating-point arithmetic to Boolean constraints,
enabling exact and complete reasoning via
propositional satisfiability (SAT) solving~\cite{niemetz2023bitwuzla,barbosa2022cvc5,brain2019building,de2008z3}.
However, the resulting bit-level formulas can be large
and computationally expensive to solve.
Alternatively, optimization-based and fuzzing-based approaches
search for solutions using optimization objectives
or execution
feedback~\cite{fu2016xsat,khadra2017gosat,liew2019just,chen2025solving,yang2025qsf,zhang2026scalable}.
Although effective at finding candidate models, these approaches
generally lack completeness guarantees.
Moreover, when satisfiability
is assessed using approximate objectives or numerical tolerances,
a solution may fail to satisfy the original formula~\cite{chen2025graterartifact}.

\parahead{Constraint Programming for Floating-Point Solving.}
Constraint programming (CP) provides another approach to
complete floating-point solving through sound propagation
over floating-point domains 
and systematic finite search~\cite{michel2001solving,marre2010improving,marre2017real}.
Conventional floating-point CP solvers decompose expressions into
primitive constraints and propagate interval domains for
variables until reaching a fixed point~\cite{michel2001solving}.

Since interval domains represent variables independently,
they cannot directly capture dependencies arising from repeated
occurrences of the same variable or interactions among
subexpressions.
The resulting loss of dependency information is known as the
\emph{dependency problem}, which can lead to overly
wide interval enclosures and insufficient domain
contraction~\cite{puget1999revising,nedialkov2004interval,moore2009introduction}.
Moreover, propagation over primitive constraints typically
enforces local consistency on each constraint separately.
Such local consistency does not guarantee the consistency
of their conjunction, allowing conflicts arising from
interactions among multiple constraints to remain undetected.
This limitation is known as the \emph{locality problem}~\cite{araya2019enhancing}.

Prior work has sought to alleviate
these problems
in floating-point CP.
FPLP constructs safe linear relaxations of floating-point
operations and uses mixed-integer linear programming (MILP)
to contract variable domains~\cite{belaid2012boosting}.
COLIBRI employs difference logic, represented using
Difference-Bound Matrices (DBMs), to maintain relations
between floating-point variables.
It also employs linearization and rational simplex
reasoning to strengthen constraint propagation~\cite{marre2017real}.

Despite these advances, both approaches have limitations
in exploiting relational information.
FPLP primarily uses linear relaxations to tighten
variable bounds without retaining the derived relations
for subsequent search.
The DBM representation used by COLIBRI is restricted
to difference constraints.
Moreover, COLIBRI does not exploit the retained relational
information to guide search.

More expressive relational representations,
such as octagons and Taylor models,
have also been explored
in CP over real arithmetic.
By capturing relations among variables
through relational domain
representations, these approaches have shown promising
results in constraint solving~\cite{pelleau2011octagonal,pelleau2013constraint,ziat2019combination,lin2006deterministic}.
This motivates exploring a sound relational representation
that respects floating-point semantics and can be
effectively exploited throughout the solving process.
We therefore ask the following research question:
\textit{Can we develop a sound relational representation
that respects floating-point semantics and achieves
more efficient constraint solving in floating-point CP?}

\parahead{Challenge 1: Sound relational representation.}
Unlike real arithmetic, floating-point arithmetic rounds
the result of each operation, making its semantics dependent
on the evaluation order and rounding mode.
Constructing a sound relational representation therefore
requires retaining relations among the original variables
while accurately enclosing the results of floating-point
computations and their rounding effects.

\parahead{Challenge 2: Effective exploitation of relational information.}
Although relational representations capture relations
among variables, effectively exploiting this information
during constraint solving remains challenging.
Specifically, the objective is to exploit
relational information to strengthen propagation,
improve conflict detection, and guide search,
while preserving the soundness and completeness
of floating-point CP.

\parahead{Our Approach.}
We present \toolname, a floating-point constraint solver
that extends interval-based CP with relational reasoning.
To address Challenge~1,
we develop rounding-aware Taylor models for arithmetic
expressions in floating-point constraints.
Each Taylor model consists of a polynomial part and an
interval remainder. The former captures dependencies
among the original variables, while the latter bounds
higher-order terms and accumulated rounding errors.
The construction proceeds compositionally according to
the floating-point evaluation order and accounts
for rounding at each operation.
We prove that these models soundly enclose the results
of floating-point computations.

To address Challenge~2,
we propose three complementary techniques.
First, Taylor model-based contraction strengthens domain
contraction within individual constraints beyond
interval propagation.
Second, joint conflict detection detects conflicts across
constraints by checking
the satisfiability of joint linear
relaxations derived from these models.
We collect the resulting linear constraints into a relaxed linear system
and check its feasibility
using an exact rational simplex method~\cite{dutertre2006fast}.
Third, Taylor model-guided search exploits the retained
relational information to guide variable selection and
branch ordering.
It prioritizes promising search regions to accelerate
model finding.

\parahead{Main Results.}
We conduct extensive experiments with \toolname on all
40,406 \texttt{QF\_FP} instances and all 245 instances
from the Pine \texttt{FP} collection, both included in
the 2025 SMT-LIB release~\cite{preiner2025smtlib},
as well as 1,678 program-derived constraints from the
QSF Program suite~\cite{yang2025qsf}.
We compare \toolname against five complete
floating-point solvers (Bitwuzla~\cite{niemetz2023bitwuzla},
cvc5~\cite{barbosa2022cvc5},
MathSAT5~\cite{cimatti2013mathsat5},
Z3~\cite{de2008z3}, and
COLIBRI~\cite{marre2017real})
and six incomplete solvers (StageSAT~\cite{zhang2026scalable},
Grater~\cite{chen2025solving},
XSat~\cite{fu2016xsat},
goSAT~\cite{khadra2017gosat},
QSF~\cite{yang2025qsf}, and
JFS~\cite{liew2019just}).

Compared with the state-of-the-art (SOTA) complete baselines,
\toolname solves the most instances on both benchmark
sets, solving all 40,651 SMT-LIB instances and 1,637
of the 1,678 program-derived instances.
It further achieves PAR-2 reductions of 98.6\% and
44.9\%, respectively.
On the common satisfiable subsets supported by all
incomplete solvers, \toolname solves the most instances,
finding models for all 240 SMT-LIB instances and all
834 program-derived instances.
It further achieves PAR-2 reductions of 99.0\% and
98.6\%, respectively, relative to the corresponding
SOTA incomplete baselines.
An ablation study further demonstrates the effectiveness of the key components.

\parahead{Contributions.}
Our contributions are as follows.

\begingroup
\setlength{\leftmargini}{1em}
\setlength{\listisep}{2pt}
\setlength{\partopsep}{0pt}
\setlength{\parsep}{0pt}
\setlength{\itemsep}{2pt}
\begin{itemize}

\item
We introduce rounding-aware Taylor models for arithmetic
expressions in floating-point constraints and prove their
soundness.

\item
We develop a Taylor model-based contraction method
that extends conventional interval propagation
by exploiting relations among variables within
individual constraints.

\item
We propose a joint conflict detection method that
identifies conflicts among multiple constraints by
checking the feasibility of their relaxed linear
constraints.

\item
We present a Taylor model-guided search heuristic that
exploits the retained relational information to guide
variable selection and branch ordering, thereby
accelerating model finding.

\item
We conduct extensive experiments comparing \toolname with
five complete and six incomplete floating-point constraint
solvers on SMT-LIB and program-derived benchmarks.
The results show substantial improvements in solving
performance.

\end{itemize}
\endgroup

\section{Motivation and Overview}
\label{sec:motivation-and-overview}

Floating-point CP typically decomposes arithmetic expressions
into primitive constraints and iteratively propagates
interval bounds until reaching a fixed point~\cite{michel2001solving,marre2010improving}.
Representing intermediate results by separate intervals
may lose dependencies among the original variables,
weakening domain contraction within individual constraints
and conflict detection across constraints.
The following example illustrates these limitations and
shows how rounding-aware Taylor models preserve such
dependencies to strengthen both forms of reasoning.
All variables in the example take IEEE~754 FP64 values,
and all rounded operations use round-to-nearest,
ties-to-even (RNE).

\parahead{Notations.}
Let $\mathbb{F}$ denote the set of floating-point values.
A floating-point expression $e$ and a \texttt{QF\_FP} formula
$\varphi$ are defined as follows:
\[
\begin{aligned}
e &::= c \mid x \mid \ominus e
      \mid e_1 \odot e_2
      \mid f(e_1,\ldots,e_n),\\
\varphi &::= \mathsf{true} \mid \mathsf{false} \mid b
      \mid \neg\varphi
      \mid \varphi_1 \land \varphi_2
      \mid \varphi_1 \lor \varphi_2\\
&\quad \mid e_1 \bowtie e_2
      \mid p(e).
\end{aligned}
\]

Here, $c\in\mathbb{F}$ is a floating-point constant,
$x$ is a floating-point variable, and $b$ is a Boolean
variable.
The binary operator $\odot$ ranges over the circled
operators $\oplus$, $\ominus$, $\otimes$, and $\oslash$,
which denote IEEE~754 floating-point addition,
subtraction, multiplication, and division, respectively.
Unary $\ominus$ denotes floating-point negation.
The function $f$ denotes an $n$-ary floating-point
operation.
The relation $\bowtie$ denotes a floating-point comparison
or equality operator,
and $p$ denotes a floating-point classification predicate,
such as testing whether a value is infinite or NaN.
The ordinary arithmetic operators
$+$, $-$, $\times$, and $/$ denote real arithmetic.

\subsection{Primitive Interval Propagation}
\label{sec:motivation-primitive-interval-contraction}

Consider $x\in[0,1]$ and $y\in[1,2]$, with initial box
$B_0:=[0,1]\times[1,2]$, subject to
\begin{equation}
    C_1:\quad H_1(x,y):=\operatorname{rat}\!\left(
    \Bigl(\bigl((4\otimes x)\oplus(10\otimes y)\bigr)
    \ominus\bigl(4\otimes(y\otimes y)\bigr)\Bigr)
    \ominus7\right)\leq0.
    \label{eq:motivation-single-constraint}
\end{equation}
Here $\operatorname{rat}$ gives the exact rational value of a finite
floating-point result.
The expression is decomposed into primitive constraints
by introducing $a=4\otimes x$, $b=10\otimes y$,
$t=y\otimes y$, $c=4\otimes t$, $p=a\oplus b$,
$q=p\ominus c$, and $h=q\ominus7$.

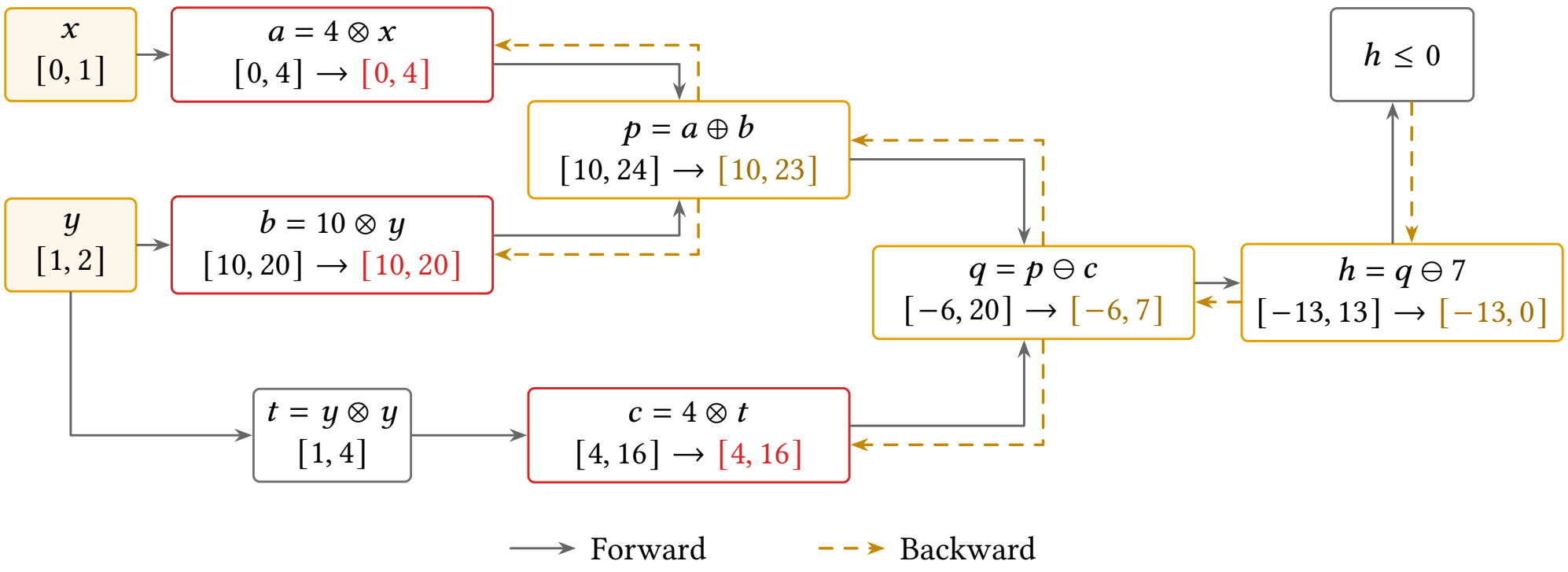
\begin{figure}[htbp]
    \centering
    \definecolor{flcp}{HTML}{E69F00}
    \definecolor{flunchanged}{HTML}{D62728}
    \begin{tikzpicture}[
        line cap=round,
        line join=round,
        every node/.style={font=\footnotesize},
        intermediate/.style={draw=black!55,line width=0.55pt,rounded corners=1.5pt,
            fill=white,align=center,inner sep=3pt,
            minimum width=1.2cm,minimum height=0.78cm},
        input/.style={intermediate,draw=flcp,fill=flcp!8,minimum width=1.1cm},
        changed/.style={intermediate,draw=flcp,minimum width=2.7cm},
        unchanged/.style={intermediate,draw=flunchanged,minimum width=2.7cm},
        forward/.style={draw=black!60,line width=0.55pt,
            -{Stealth[length=1.5mm,width=1.1mm]}},
        backward/.style={draw=flcp!85!black,dashed,line width=0.65pt,
            -{Stealth[length=1.5mm,width=1.1mm]}}
    ]
        \node[input] (x) at (0,1.6) {$x$\\$[0,1]$};
        \node[input] (y) at (0,0) {$y$\\$[1,2]$};
        \node[unchanged] (a) at (2.2,1.6)
            {$a=4\otimes x$\\$[0,4]\to\textcolor{flunchanged}{[0,4]}$};
        \node[unchanged] (b) at (2.2,0)
            {$b=10\otimes y$\\$[10,20]\to\textcolor{flunchanged}{[10,20]}$};
        \node[intermediate] (t) at (2.2,-1.6) {$t=y\otimes y$\\$[1,4]$};
        \node[unchanged] (c) at (5.2,-1.6)
            {$c=4\otimes t$\\$[4,16]\to\textcolor{flunchanged}{[4,16]}$};

        \node[changed] (p) at ($(a.center)!0.5!(b.center)+(3.0,0)$)
            {$p=a\oplus b$\\$[10,24]\to\textcolor{flcp!70!black}{[10,23]}$};
        \node[changed] (q) at ($(p.center)!0.5!(c.center)+(2.9,0)$)
            {$q=p\ominus c$\\$[-6,20]\to\textcolor{flcp!70!black}{[-6,7]}$};
        \node[changed] (h) at ($(q.center)+(3.1,0)$)
            {$h=q\ominus7$\\$[-13,13]\to\textcolor{flcp!70!black}{[-13,0]}$};
        \node[intermediate] (test) at (h.center |- a.center) {$h\leq0$};

        \draw[forward] (x.east) -- (a.west);
        \draw[forward] (y.east) -- (b.west);
        \draw[forward] (y.south) |- (t.west);
        \draw[forward] ([yshift=-0.8mm]a.east)
            -| ([xshift=-0.8mm]p.north);
        \draw[forward] ([yshift=0.8mm]b.east)
            -| ([xshift=-0.8mm]p.south);
        \draw[forward] (t.east) -- (c.west);
        \draw[forward] ([yshift=-0.8mm]p.east)
            -| ([xshift=-0.8mm]q.north);
        \draw[forward] ([yshift=0.8mm]c.east)
            -| ([xshift=-0.8mm]q.south);
        \draw[forward] ([yshift=0.8mm]q.east) -- ([yshift=0.8mm]h.west);
        \draw[forward] ([xshift=-0.8mm]h.north) --
            ([xshift=-0.8mm]test.south);

        \draw[backward] ([xshift=0.8mm]test.south) --
            ([xshift=0.8mm]h.north);
        \draw[backward] ([yshift=-0.8mm]h.west) --
            ([yshift=-0.8mm]q.east);
        \draw[backward] ([xshift=0.8mm]q.south)
            |- ([yshift=-0.8mm]c.east);
        \draw[backward] ([xshift=0.8mm]q.north)
            |- ([yshift=0.8mm]p.east);
        \draw[backward] ([xshift=0.8mm]p.north)
            |- ([yshift=0.8mm]a.east);
        \draw[backward] ([xshift=0.8mm]p.south)
            |- ([yshift=-0.8mm]b.east);

        \draw[forward] (3.7,-2.55) -- (4.25,-2.55)
            node[right,text=black] {Forward};
        \draw[backward] (6.3,-2.55) -- (6.85,-2.55)
            node[right,text=black] {Backward};
    \end{tikzpicture}
    \caption{Primitive constraint network for $C_1$.}
    \Description{Primitive constraint network whose linear and square
    branches share input y. Solid arrows show forward propagation;
    dashed arrows show backward projection. Orange-bordered boxes mark
    inputs or narrowed intermediate intervals; red borders mark intervals
    unchanged by projection. Propagation narrows intermediate intervals
    but leaves both input domains unchanged.}
    \label{fig:motivation-primitive-interval-network}
\end{figure}

As shown in
\Cref{fig:motivation-primitive-interval-network},
forward interval propagation bounds $a$ by $[0,4]$
and $b$ by $[10,20]$.
Further propagation through the remaining primitive constraints
bounds $h$ by $[-13,13]$.
Enforcing $h\leq0$ contracts its interval to $[-13,0]$.
Backward projection further contracts $q$ to $[-6,7]$
and $p$ to $[10,23]$.
Projections to $a$, $b$, and $c$ leave their intervals
unchanged, so the original variables $x$ and $y$ retain their
initial domains.
Let $B_{\mathrm{CP}}$ denote the box obtained when
primitive interval propagation reaches a fixed point.
In this example, $B_0$ is already a fixed point, so
$B_{\mathrm{CP}}=B_0$.
\Cref{fig:motivation-overview}(a) shows the resulting
unchanged box and the feasible region satisfying $C_1$.

\subsection{Taylor Model-Based Contraction}
\label{sec:motivation-relational-taylor-contraction}

After primitive interval propagation reaches a fixed point,
we use Taylor model-based contraction to further reduce
the variable domains.
For the remaining box
$B_{\mathrm{CP}}=[0,1]\times[1,2]$, we introduce
normalized symbolic variables $\xi_x,\xi_y\in[-1,1]$ such that
$x=1/2+\xi_x/2$ and $y=3/2+\xi_y/2$.
Let $\boldsymbol{\xi}:=(\xi_x,\xi_y)^{\mathsf T}$.
Applying the construction
(detailed in \Cref{sec:rounding-aware-relational-taylor-enclosures})
gives
\[
    H_1=1+2\xi_x-\xi_y-\xi_y^2+\varepsilon_1,
    \qquad \varepsilon_1\in[-u,u],
\]
where $u:=5\cdot2^{-49}$
bounds the accumulated rounding error.
Enclosing the quadratic term $-\xi_y^2$ by $[-1,0]$
and combining this bound with the rounding error
yields the first-order rounding-aware Taylor model for $H_1$:
\begin{equation}
    T_1(\boldsymbol{\xi})
    =
    1+2\xi_x-\xi_y+E_1,
    \qquad E_1=[-1-u,u].
    \label{eq:motivation-taylor-enclosure}
\end{equation}
The detailed derivation is provided in
\Cref{sec:app-motivation-initial-enclosure}.

\begin{figure*}[tbp]
    \centering
    \definecolor{flcp}{HTML}{E69F00}
    \definecolor{fltaylor}{HTML}{0072B2}
    \definecolor{flproject}{HTML}{009E73}
    \definecolor{flsolution}{HTML}{7B2CBF}
    \scalebox{0.92}{%
    \begin{tikzpicture}[
        line cap=round,
        line join=round,
        axis/.style={-{Stealth[length=1.5mm,width=1.1mm]},thin},
        tick/.style={thin},
        box/.style={line width=0.55pt},
        every node/.style={font=\footnotesize}
    ]
        \coordinate (panelA) at (0,0);
        \coordinate (panelB) at (4.8,0);
        \coordinate (panelC) at (9.55,0);

        \begin{scope}[shift={(panelA)}]
            \begin{scope}[x=3cm,y=3cm]
                \fill[flcp,opacity=0.12] (-0.5,0) rectangle (0.5,0.5);
                \draw[box,flcp] (-0.5,0) rectangle (0.5,0.5);

                \fill[flsolution,opacity=0.20]
                    (-0.5,0) -- (-0.5,0.5) -- (0.25,0.5)
                    -- plot[domain=1:0,variable=\t,samples=60]
                        ({\t*\t-0.5*\t-0.25},{\t/2}) -- cycle;
                \draw[flsolution!85!black,line width=0.65pt]
                    plot[domain=0:1,variable=\t,samples=60]
                        ({\t*\t-0.5*\t-0.25},{\t/2});

                \draw[axis] (-0.58,-0.5) -- (0.62,-0.5) node[below] {$x$};
                \draw[axis] (-0.5,-0.58) -- (-0.5,0.62) node[left] {$y$};

                \foreach \u/\lab in {-0.25/{1/4},0.25/{\bar x},0.5/1} {
                    \draw[tick] (\u,-0.515) -- (\u,-0.485);
                    \node[below] at (\u,-0.515) {$\lab$};
                }
                \foreach \v/\lab in {0/1,0.25/{3/2},0.5/2} {
                    \draw[tick] (-0.515,\v) -- (-0.485,\v);
                    \node[left] at (-0.515,\v) {$\lab$};
                }
                \node[below left,inner sep=1.5pt] at (-0.515,-0.515) {$0$};

                \node[text=flcp!75!black,anchor=north east] at (0.46,0.44)
                    {$B_{\mathrm{CP}}=B_0$};
                \node[text=flsolution!85!black,anchor=north west] at (-0.47,0.47)
                    {$H_1\leq0$};

                \node[font=\small\bfseries,align=center] at (0,-0.82)
                    {(a) Primitive interval\\contraction};
            \end{scope}
        \end{scope}

        \begin{scope}[shift={(panelB)}]
            \begin{scope}[x=3cm,y=3cm]
                \draw[box,flcp,dashed] (-0.5,0) rectangle (0.5,0.5);

                \fill[fltaylor,opacity=0.13]
                    (-0.5,0) rectangle (0.25,0.5);
                \draw[box,fltaylor]
                    (-0.5,0) rectangle (0.25,0.5);

                \fill[flsolution,opacity=0.20]
                    (-0.5,0) -- (-0.5,0.5) -- (0.25,0.5)
                    -- plot[domain=1:0,variable=\t,samples=60]
                        ({\t*\t-0.5*\t-0.25},{\t/2}) -- cycle;
                \draw[flsolution!85!black,line width=0.65pt]
                    plot[domain=0:1,variable=\t,samples=60]
                        ({\t*\t-0.5*\t-0.25},{\t/2});

                \draw[axis] (-0.58,-0.5) -- (0.62,-0.5) node[below] {$x$};
                \draw[axis] (-0.5,-0.58) -- (-0.5,0.62) node[left] {$y$};

                \foreach \u/\lab in {-0.25/{1/4},0.25/{\bar x},0.5/1} {
                    \draw[tick] (\u,-0.515) -- (\u,-0.485);
                    \node[below] at (\u,-0.515) {$\lab$};
                }
                \foreach \v/\lab in {0/1,0.25/{3/2},0.5/2} {
                    \draw[tick] (-0.515,\v) -- (-0.485,\v);
                    \node[left] at (-0.515,\v) {$\lab$};
                }
                \node[below left,inner sep=1.5pt] at (-0.515,-0.515) {$0$};

                \node[text=fltaylor!75!black,anchor=north east] at (0.23,0.30)
                    {$B_{\mathrm T}$};
                \node[text=flsolution!85!black,anchor=north west] at (-0.47,0.47)
                    {$H_1\leq0$};

                \draw[-{Stealth[length=1.5mm,width=1.1mm]},
                      draw=flcp,thin]
                    (0.46,0.12) -- (0.265,0.12);

                \node[font=\small\bfseries,align=center] at (0,-0.82)
                    {(b) Taylor model-based\\contraction};
            \end{scope}
        \end{scope}

        \begin{scope}[shift={(panelC)}]
            \begin{scope}[x=3cm,y=3cm]
                \fill[black!2] (-0.5,-0.5) rectangle (0.5,0.5);

                \fill[fltaylor,opacity=0.13]
                    (-0.5,-0.5) -- (-0.5,0.5) -- (0.5,0.5)
                    -- ({-1/6},-0.5) -- cycle;

                \fill[flproject,opacity=0.20]
                    (0,-0.5) -- (0.5,-0.5) -- (0.5,0.25) -- cycle;

                \draw[box,black!60,dashed] (-0.5,-0.5) rectangle (0.5,0.5);
                \draw[fltaylor!75!black,line width=0.65pt]
                    ({-1/6},-0.5) -- (0.5,0.5);
                \draw[flproject!70!black,line width=0.8pt]
                    (0,-0.5) -- (0.5,0.25);

                \draw[axis] (-0.58,0) -- (0.62,0) node[above] {$\xi_x$};
                \draw[axis] (0,-0.58) -- (0,0.62) node[above] {$\xi_y$};

                \draw[tick] (-0.5,-0.015) -- (-0.5,0.015);
                \node[below left,inner sep=1.5pt] at (-0.51,-0.02) {$-1$};
                \draw[tick] (0.5,-0.015) -- (0.5,0.015);
                \node[below right,inner sep=1.5pt] at (0.51,-0.02) {$1$};

                \draw[tick] (-0.015,-0.5) -- (0.015,-0.5);
                \node[below left,inner sep=1.5pt] at (-0.02,-0.51) {$-1$};
                \draw[tick] (-0.015,0.25) -- (0.015,0.25);
                \node[left] at (-0.015,0.25) {$1/2$};
                \draw[tick] (-0.015,0.5) -- (0.015,0.5);
                \node[above left,inner sep=1.5pt] at (-0.02,0.51) {$1$};
                \node[below left] at (-0.015,-0.015) {$0$};

                \node[text=fltaylor!75!black] at (-0.25,0.13)
                    {$\ell_1\leq0$};
                \node[text=flproject!70!black,align=center] at (0.36,-0.30)
                    {$\exists\,\xi_z:$\\$\ell_2\leq0$\\$\ell_3\leq0$};

                \node[font=\small\bfseries,align=center] at (0,-0.82)
                    {(c) Joint conflict\\detection};
            \end{scope}
        \end{scope}
    \end{tikzpicture}%
    }
\caption{Panels (a) and (b) illustrate primitive interval
    contraction
    and Taylor model-based contraction, respectively.
    Panel (c) shows the feasible region of $\ell_1\leq0$
    and the joint projection of $\ell_2\leq0$
    and $\ell_3\leq0$ onto the $(\xi_x,\xi_y)$ plane.}
    \Description{Three region plots. Panels (a) and (b) have horizontal x
    and vertical y axes: orange outlines mark the primitive interval box,
    purple shading the feasible region, and the blue box the Taylor-contracted
    domain. Primitive propagation leaves the box unchanged, whereas Taylor
    contraction reduces the upper x bound. Panel (c) uses normalized x and y
    coordinates. Its blue region for the first relaxed constraint is disjoint
    from the green joint projection of the other two, revealing a conflict.}
    \label{fig:motivation-overview}
\end{figure*}
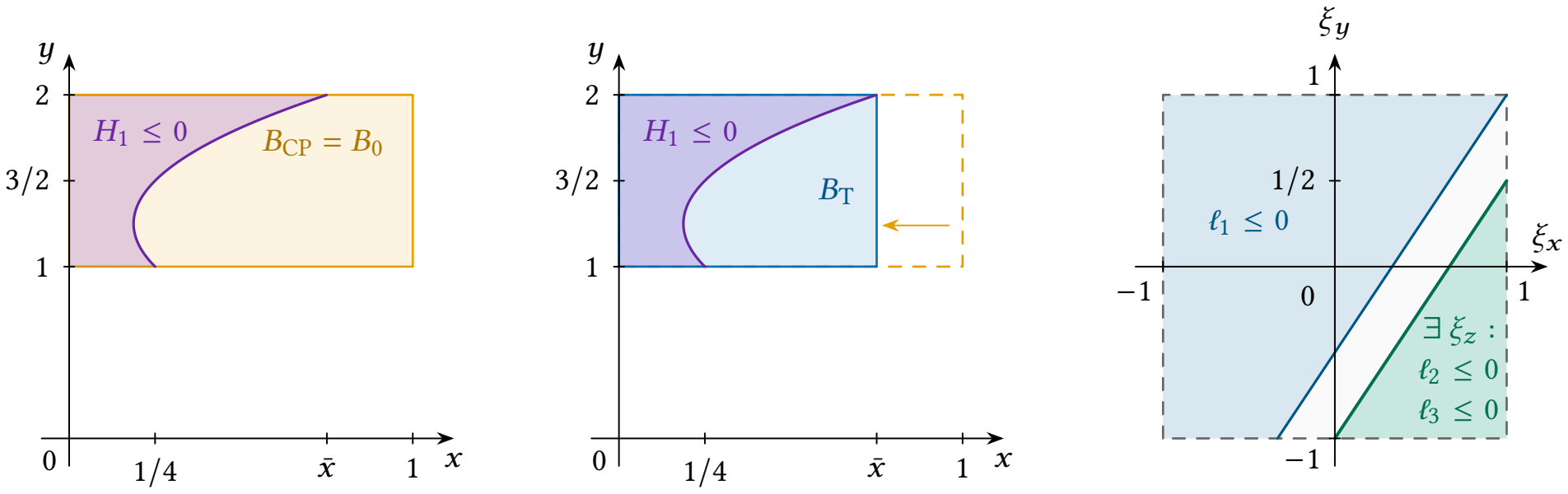

Let $I(e)$ denote the interval enclosure of an arithmetic
expression $e$ over the current variable domains.
Evaluating $T_1$ over $B_{\mathrm{CP}}$ gives
$I(H_1)=[-3-u,4+u]$.
Imposing $H_1\leq0$ restricts this interval to
$I(H_1)=[-3-u,0]$.
Using the dependencies captured by $T_1$, we propagate
the restricted residual interval to $\xi_x$, yielding
\[
    I(\xi_x)
    \gets
    I(\xi_x)\cap
    \frac{I(H_1)-1+I(\xi_y)-E_1}{2}
    =
    [-1,(1+u)/2].
\]
Mapping this result back to the original variable
gives the sound upper bound $\bar x:=3/4+5\cdot2^{-51}$.
Since the domain of $y$ remains unchanged,
the resulting box is
$B_{\mathrm T}=[0,\bar x]\times[1,2]$,
as shown in \Cref{fig:motivation-overview}(b).

\subsection{Joint Conflict Detection}
\label{sec:motivation-joint-conflict-detection}

Propagation over individual constraints may reach a
fixed point even when their conjunction is unsatisfiable.
We further detect conflicts across constraints by
checking the joint feasibility of relaxed linear
constraints derived from rounding-aware Taylor models.

Starting from the contracted box $B_{\mathrm T}$,
we consider the conjunction of the original constraint
$C_1$ with two additional constraints $C_2$ and $C_3$,
which introduce a new variable $z\in[0,1]$.
The resulting constraint system is
\begin{equation}
\label{eq:motivation-constraint-system}
\begin{aligned}
    C_1:\quad H_1(x,y,z)&:=\operatorname{rat}\!\left(
    \Bigl(\bigl((4\otimes x)\oplus(10\otimes y)\bigr)
    \ominus\bigl(4\otimes(y\otimes y)\bigr)\Bigr)
    \ominus7\right)\leq0,\\
    C_2:\quad H_2(x,y,z)&:=\operatorname{rat}\!\left(
    \Bigl(\bigl((4\otimes y)\oplus(6\otimes z)\bigr)
    \ominus(8\otimes x)\Bigr)\ominus4\right)\leq0,\\
    C_3:\quad H_3(x,y,z)&:=\operatorname{rat}\!\left(
    \Bigl(\bigl((4\otimes y)\ominus(6\otimes z)\bigr)
    \ominus(8\otimes x)\Bigr)\oplus2\right)\leq0.
\end{aligned}
\end{equation}
Primitive interval propagation reaches a fixed point
on the extended domain
$B_{\mathrm T}\times[0,1]$ without further domain reduction.

To construct the rounding-aware Taylor models
over this box, we introduce normalized symbolic variables via
$x=\bar x/2+(\bar x/2)\xi_x$,
$y=3/2+\xi_y/2$, and $z=1/2+\xi_z/2$,
where
$\boldsymbol{\xi}:=(\xi_x,\xi_y,\xi_z)^{\mathsf T}
\in[-1,1]^3$.
For brevity, let $s:=4\bar x\xi_x-2\xi_y$.
Over the extended box, the construction bounds the accumulated
rounding error in evaluating $H_1$ by $u_{h_1}=19\cdot2^{-51}$.
For $H_2$ and $H_3$, the corresponding bounds are
$u_{h_2}=u_{h_3}=5\cdot2^{-50}=u/2$.
The derivations are provided in
\Cref{sec:app-motivation-contracted-enclosure,sec:app-motivation-affine-enclosures}.

Replacing each interval remainder with its lower
bound yields a relaxed linear constraint for
the corresponding constraint.
We obtain
\begin{equation}
\label{eq:motivation-affine-conditions}
\begin{alignedat}{2}
    T_1(\boldsymbol{\xi})
        &= 2\bar x-1+\frac{s}{2}+[-1-u_{h_1},u_{h_1}],
        &\quad \ell_1(\boldsymbol{\xi})
        &:= \frac{s}{2}+2\bar x-2-u_{h_1} \leq 0,\\
    T_2(\boldsymbol{\xi})
        &= 5-4\bar x-s+3\xi_z+[-u/2,u/2],
        &\quad \ell_2(\boldsymbol{\xi})
        &:= -s+3\xi_z+5-4\bar x-\frac u2 \leq 0,\\
    T_3(\boldsymbol{\xi})
        &= 5-4\bar x-s-3\xi_z+[-u/2,u/2],
        &\quad \ell_3(\boldsymbol{\xi})
        &:= -s-3\xi_z+5-4\bar x-\frac u2 \leq 0.
\end{alignedat}
\end{equation}

Although each relaxed linear constraint is
individually feasible over the current box,
their conjunction is unsatisfiable.
As shown in \Cref{fig:motivation-overview}(c),
the joint projection of the last two constraints
onto the $(\xi_x,\xi_y)$ plane is disjoint from
the feasible region of the first.
\toolname detects such conflicts by checking
the joint feasibility of the relaxed linear
constraints using rational simplex~\cite{dutertre2006fast}.

\section{Taylor Models for Floating-Point Arithmetic}
\label{sec:rounding-aware-relational-taylor-enclosures}

This section develops rounding-aware Taylor
models for floating-point arithmetic.
We first present the construction of Taylor models over
the reals and then extend it to floating-point arithmetic
by accounting for rounding errors introduced by individual
operations.
Finally, we specialize the construction to constraint
residuals.

\subsection{Taylor Models over Real Arithmetic}
\label{sec:compositional-construction}

A Taylor model consists of a polynomial and an interval
remainder~\cite{makino2003taylor}.
We first construct Taylor models over real arithmetic,
following the standard compositional arithmetic of Taylor models.

\parahead{Domain normalization.}
Let $B:=\prod_{i=1}^{n}[\underline{x}_i,\overline{x}_i]$
be a box for the variables appearing in a real expression.
For each real variable $x_i$,
we define the center $c_i$ and radius $r_i$ of its current domain,
and its normalized symbolic variable $\xi_i$, as
\begin{equation}
\label{eq:taylor-normalization}
    c_i
    :=
    \frac{\underline{x}_i+\overline{x}_i}{2},
    \qquad
    r_i
    :=
    \frac{\overline{x}_i-\underline{x}_i}{2},
    \qquad
    x_i
    =
    c_i+r_i\xi_i,
    \qquad
    \xi_i\in[-1,1].
\end{equation}
We collect the normalized symbolic variables into the vector
$\boldsymbol{\xi}:=(\xi_1,\ldots,\xi_n)^{\mathsf T}
\in[-1,1]^n$.
For $r_i=0$, we set $\xi_i=0$.

\parahead{First-order Taylor model.}
For each $\mathbf{x}\in B$, let $f_S(\mathbf{x})$
denote the real value obtained by evaluating
expression $S$ at $\mathbf{x}$.
A first-order Taylor model of $f_S$ on $B$ is a pair
$(P,E^{\mathrm{real}})$ such that
\[
    f_S(\mathbf{x})\in
    T_S^{\mathrm{real}}(\boldsymbol{\xi})
    :=P(\boldsymbol{\xi})+E^{\mathrm{real}},
    \qquad \forall \mathbf{x}\in B,
\]
where
$P(\boldsymbol{\xi}):=\alpha+L(\boldsymbol{\xi})$
is the first-order Taylor polynomial in normalized coordinates,
with constant term $\alpha$ and linear part
$L(\boldsymbol{\xi}):=\boldsymbol{\beta}^{\mathsf T}\boldsymbol{\xi}$.
The coefficient vector
$\boldsymbol{\beta}:=(\beta_{1},\ldots,\beta_{n})^{\mathsf T}$
collects the linear coefficients.
The first-order polynomial $P(\boldsymbol{\xi})$
retains dependencies among the variables,
while the remainder interval
$E^{\mathrm{real}}$ bounds the higher-order
nonlinear terms omitted from $P(\boldsymbol{\xi})$.

For any expression in the normalized variables,
let $\mathcal{I}(\cdot)$ denote its interval evaluation over
$\boldsymbol{\xi}\in[-1,1]^n$. In particular, we have
\begin{equation}
\label{eq:taylor-polynomial-bounds}
    \mathcal{I}(L)=[-s,s],\quad
    s:=\|\boldsymbol{\beta}\|_1=\sum_i|\beta_{i}|,\quad
    \mathcal{I}(T^{\mathrm{real}})=[\alpha,\alpha]+\mathcal{I}(L)+E^{\mathrm{real}}.
\end{equation}
Although interval evaluation provides bounds on the
expression, it loses the explicit dependence on the
normalized coordinates.
Keeping $L$ explicit allows subsequent reasoning
to exploit the retained relational information.

\parahead{Compositional construction.}
The construction retains first-order dependencies while
bounding nonlinear contributions in interval remainders.
Constants and variables have exact initial models.
A rational constant $a$ is represented by $a+[0,0]$, while
a variable $x_i$ is represented by $c_i+r_i\xi_i+[0,0]$.
For subexpressions $A$ and $B$, write
$T_A^{\mathrm{real}}=P_A+E_A$ and
$T_B^{\mathrm{real}}=P_B+E_B$, where
$P_A:=\alpha_A+L_A$ and $P_B:=\alpha_B+L_B$.
For a binary real operation $S=A\diamond B$, where
$\diamond\in\{+,-,\times,/\}$, we combine the operand models
using real arithmetic and interval bounds to obtain
$T_S^{\mathrm{real}}:=P_S+E_S^{\mathrm{real}}$.

\emph{Addition, subtraction, and negation.}
For $S=A+B$ or $S=A-B$, the real
model is $T_S^{\mathrm{real}}:=(P_A\pm P_B)+(E_A\pm E_B)$,
where the signs match the corresponding operation.
Unary negation is represented exactly as
$T_{-A}^{\mathrm{real}}:=(-P_A)+(-E_A)$.
These operations introduce no additional polynomial
truncation.

\emph{Multiplication.}
For $S=A\times B$, we retain the constant and linear
terms of the product and bound all remaining
contributions in the interval remainder.
For fixed values of the normalized coordinates,
let $\rho_A\in E_A$ and $\rho_B\in E_B$
denote the corresponding operand remainders.
Expanding the product gives
\[
\begin{aligned}
(P_A+\rho_A)(P_B+\rho_B)
={}&\alpha_A\alpha_B
    +\alpha_A L_B+\alpha_B L_A\\
 &+L_AL_B+P_A\rho_B+P_B\rho_A
    +\rho_A\rho_B.
\end{aligned}
\]
The constant and linear terms form the retained
polynomial $P_S:=\alpha_A\alpha_B+\alpha_A L_B+\alpha_B L_A$.
We bound the quadratic term $L_AL_B$ by an interval
$Q_S$, using
$\xi_i^2\in[0,1]$ and
$\xi_i\xi_j\in[-1,1]$ for $i\neq j$.
The remaining contributions are enclosed using
interval arithmetic, yielding
\begin{equation}
\label{eq:taylor-multiplication}
    T_S^{\mathrm{real}}:=P_S+E_S^{\mathrm{real}},\quad
    E_S^{\mathrm{real}}:=Q_S
    +\mathcal{I}(P_A)\cdot E_B
    +\mathcal{I}(P_B)\cdot E_A
    +E_A\cdot E_B.
\end{equation}
Thus, $T_S^{\mathrm{real}}$ encloses the real
product of the operands.

\emph{Division.}
For $S=A/B$, we first construct a Taylor model of the reciprocal of the denominator
and then apply the multiplication rule.
The construction requires $\alpha_B\neq0$ and
$0\notin\mathcal{I}(T_B^{\mathrm{real}})$.

For fixed values of the normalized coordinates,
let $b$ denote the value of the denominator.
Then
$b=\alpha_B+L_B+\rho_B$ for some $\rho_B\in E_B$.
The reciprocal admits the following exact expansion:
\[
\frac{1}{b}
=
\underbrace{
    \frac{1}{\alpha_B}
    -\frac{L_B}{\alpha_B^2}
}_{P_{1/B}}
+
\underbrace{
    -\frac{\rho_B}{\alpha_B^2}
    +\frac{(L_B+\rho_B)^2}{\alpha_B^2 b}
}_{\text{remainder}}.
\]
The retained polynomial is therefore
$P_{1/B}:=1/\alpha_B-L_B/\alpha_B^2$.
To bound the remaining terms, we use
$\mathcal{I}(L_B)+E_B$ as an enclosure of
$L_B+\rho_B$ and
$\mathcal{I}(T_B^{\mathrm{real}})$ as an enclosure of $b$.
This yields
\begin{equation}
\label{eq:taylor-reciprocal-remainder}
    E_{1/B}
    :=
    -\frac{E_B}{\alpha_B^2}
    +
    \frac{
        \bigl(\mathcal{I}(L_B)+E_B\bigr)^2
    }{
        \alpha_B^2\,
        \mathcal{I}(T_B^{\mathrm{real}})
    },
\end{equation}
where the square and interval division are
evaluated using interval arithmetic.
Since $0\notin\mathcal{I}(T_B^{\mathrm{real}})$,
the interval division is well-defined.
Consequently, $T_{1/B}^{\mathrm{real}}
:=P_{1/B}+E_{1/B}$ encloses the real reciprocal
of the denominator.
Applying the multiplication rule to
$T_A^{\mathrm{real}}$ and $T_{1/B}^{\mathrm{real}}$
then gives $T_S^{\mathrm{real}}
:=P_S+E_S^{\mathrm{real}}$.

The current construction supports addition, subtraction,
multiplication, and division.
Prior work provides Taylor model constructions for
additional functions, including exponential, logarithm,
square root, sine, and cosine~\cite{makino2003taylor,lin2007validated}.
Extending our method to these functions requires
corresponding sound construction rules and remainder
bounds, which we leave for future work.

\subsection{Extending Taylor Models to Floating-Point Arithmetic}
\label{sec:ieee754-rounding-bounds}

Building on the Taylor models for real arithmetic,
we derive bounds on rounding errors based on
the unit in the last place (ULP) and the rounding mode~\cite{goldberg1991every,daumas2010certification}.
These bounds are incorporated into the interval
remainders to obtain rounding-aware Taylor models for floating-point arithmetic.

For a binary floating-point operation
$A\odot B$, where
$\odot\in\{\oplus,\ominus,\otimes,\oslash\}$,
we apply the rules in \Cref{sec:compositional-construction}
to operand models that already account for accumulated rounding errors
(requiring $\alpha_B\neq0$ and $0\notin\mathcal{I}(T_B^{\mathrm{fp}})$
for division).
This gives
$T_{A\odot B}^{\mathrm{real}}:=P_{A\odot B}+E_{A\odot B}^{\mathrm{real}}$,
which encloses the exact real result before rounding.
Let $V:=\mathcal{I}(T_{A\odot B}^{\mathrm{real}})$, and let
$\mathcal{R}_{F,\mathrm{rm}}(V)$ bound the rounding error
for target format $F$ and rounding mode $\mathrm{rm}$.
Incorporating this error yields the \emph{rounding-aware Taylor model}
\[
    T_{A\odot B}^{\mathrm{fp}}:=P_{A\odot B}+E_{A\odot B},
    \qquad
    E_{A\odot B}:=E_{A\odot B}^{\mathrm{real}}+\mathcal{R}_{F,\mathrm{rm}}(V).
\]
The retained polynomial remains unchanged,
while the interval remainder accounts for
the rounding introduced by the current operation.

Finite floating-point variables and constants are represented
by their exact rational values in the real Taylor models
and therefore have zero remainder.
Unary floating-point negation is also exact and introduces
no rounding error.
We next derive the rounding error bounds for rounded
arithmetic operations.

\parahead{ULP bounds.}
For a floating-point format $F$, a finite normal value
has the form $(-1)^s(1.m)_2 2^e$, where $s$ is the sign
bit, $m$ is a binary fraction of $p_F-1$ bits, and
$e$ is the unbiased exponent with minimum normal
exponent $e_{\min,F}$.
Subnormal values have the form
$(-1)^s(0.m)_2 2^{e_{\min,F}}$.
For FP32, $p_F=24$ and $e_{\min,F}=-126$,
while for FP64, $p_F=53$ and $e_{\min,F}=-1022$.

Write $V=[v_l,v_u]$ and let $M:=\max(|v_l|,|v_u|)$.
Within a normal binade $[2^e,2^{e+1})$, the spacing
between consecutive floating-point values is
$2^{e-p_F+1}$.
For subnormal values, the spacing is fixed at
$2^{e_{\min,F}-p_F+1}$.
We therefore define an upper bound on the ULP over $V$ as
\begin{equation}
\label{eq:taylor-ulp-bound}
u_F(V)
:=
\begin{cases}
0,
& M=0,\\
2^{\max(\lfloor\log_2 M\rfloor,e_{\min,F})-p_F+1},
& M>0.
\end{cases}
\end{equation}
For $M>0$, this bound covers the spacing relevant to
all values in $V$, including subnormal values.
When $M=0$, the exact real result is zero and
the rounding error in rational value is zero.

\parahead{Rounding error bounds.}
Let $\operatorname{rnd}_{F,\mathrm{rm}}(v)$ denote the
rounding of a real value $v$ to format $F$ under
rounding mode $\mathrm{rm}$.
The modes $\mathrm{RNE}$ and $\mathrm{RNA}$ round to
nearest with ties to even and away from zero,
respectively, while $\mathrm{RTP}$, $\mathrm{RTN}$,
and $\mathrm{RTZ}$ round toward $+\infty$,
$-\infty$, and zero.
Assuming $V=[v_l,v_u]$ lies within $[-f_{\max},f_{\max}]$,
where $f_{\max}$ is the largest finite magnitude representable
in the target format $F$, let $u:=u_F(V)$.
Here $\operatorname{rat}(v)$ denotes the exact rational value of
a finite floating-point number $v$.
For every $v\in V$, the rounding error
$\operatorname{rat}(\operatorname{rnd}_{F,\mathrm{rm}}(v))-v$
is bounded by the following interval:
\begin{equation}
\label{eq:taylor-rounding-bound}
\mathcal{R}_{F,\mathrm{rm}}(V)
:=
\begin{cases}
[-u/2,u/2],
& \mathrm{rm}\in\{\mathrm{RNE},\mathrm{RNA}\},\\
[0,u],
& \mathrm{rm}=\mathrm{RTP},\\
[-u,0],
& \mathrm{rm}=\mathrm{RTN},\\
[-u,0],
& \mathrm{rm}=\mathrm{RTZ}\land v_l\geq0,\\
[0,u],
& \mathrm{rm}=\mathrm{RTZ}\land v_u\leq0,\\
[-u,u],
& \mathrm{rm}=\mathrm{RTZ}\land v_l<0<v_u.
\end{cases}
\end{equation}
The nearest modes use symmetric bounds of half
an ULP, while the directed modes use bounds of
at most one ULP.
For $\mathrm{RTZ}$, the error direction depends
on the sign of $V$.
For an unfixed rounding mode, we use $[-u,u]$ as a
conservative rounding error bound.
Thus, $\mathcal{R}_{F,\mathrm{rm}}(V)$ bounds the rounding error
introduced by the current binary floating-point operation.

\subsection{Taylor Models for Constraint Residuals}
\label{sec:relational-taylor-representation}

\parahead{Constraint residuals.}
We consider ordered floating-point comparisons ($\leq$, $<$, $\geq$, and $>$)
and, for finite operands, their negations (e.g., $\neg(e_1\leq e_2)$ is
equivalent to $e_2<e_1$), normalizing each to use only $\leq$ or $<$ by
exchanging operands when necessary.
For finite operands, positive-polarity \texttt{fp.eq} is equivalent to
the conjunction of two non-strict ordered comparisons.\footnote{
We do not construct Taylor models directly for SMT-LIB \texttt{=}
constraints (which distinguish $+0$ and $-0$) or negated \texttt{fp.eq}
constraints (which are disjunctive); such constraints are handled by
primitive CP propagation and branching.
}
Each such ordered comparison is written as
\begin{equation}
\label{eq:active-comparison}
    C_k:
    \qquad
    e_k^{\mathrm L}
    \mathrel{\triangleleft_k}
    e_k^{\mathrm R},
    \qquad
    \triangleleft_k\in\{\leq,<\},
\end{equation}
where $e_k^{\mathrm L}$ and $e_k^{\mathrm R}$ denote the left and
right expressions.
We associate each constraint $C_k$ with the residual
\begin{equation}
\label{eq:taylor-residual}
    H_k
    :=
    \operatorname{rat}\!\left(e_k^{\mathrm L}\right)
    -
    \operatorname{rat}\!\left(e_k^{\mathrm R}\right).
\end{equation}
The residual is defined over real arithmetic, so its
subtraction does not introduce any additional rounding.
Let $\mathbf{x}:=(x_1,\ldots,x_n)^{\mathsf T}$ collect
the floating-point variables appearing in $C_k$.
For a floating-point assignment $\mathcal{A}$, we write
$\mathcal{A}\llbracket\mathbf{x}\rrbracket$ for the vector
of values assigned to these variables.
The assignment also determines the values of all
rounding mode variables.
We leave the dependence of the residual on these
values implicit in the notation.
For every floating-point assignment $\mathcal{A}$ for which
both sides of $C_k$ evaluate to finite values,
\begin{equation}
\label{eq:comparison-residual}
    \mathcal{A}\models C_k
    \iff
    H_k(\mathcal{A}\llbracket\mathbf{x}\rrbracket)
    \mathrel{\triangleleft_k}0.
\end{equation}

\parahead{Taylor models of residuals.}
After constructing the models
$T_{e_k^{\mathrm L}}^{\mathrm{fp}}$ and
$T_{e_k^{\mathrm R}}^{\mathrm{fp}}$
of the comparison operands, we obtain
the rounding-aware Taylor model of the residual $H_k$ as
$T_k^{\mathrm{fp}}
:=T_{e_k^{\mathrm L}}^{\mathrm{fp}}
-T_{e_k^{\mathrm R}}^{\mathrm{fp}}$.

We write the resulting model as
\begin{equation}
\label{eq:taylor-form}
    T_k^{\mathrm{fp}}(\boldsymbol{\xi})
    :=
    \alpha_k+L_k(\boldsymbol{\xi})+E_k,
\end{equation}
where
$L_k(\boldsymbol{\xi})
:=\boldsymbol{\beta}_k^{\mathsf T}\boldsymbol{\xi}$,
$\boldsymbol{\beta}_k
:=(\beta_{k,1},\ldots,\beta_{k,n})^{\mathsf T}$,
and $E_k:=[\rho_k^-,\rho_k^+]$ is an interval remainder.
All coefficients and remainder endpoints are exact
rational numbers.
We write $P_k(\boldsymbol{\xi}):=\alpha_k+L_k(\boldsymbol{\xi})$ for the retained first-order
polynomial.
The first-order polynomial $P_k$ retains dependencies
among the original variables.
The remainder $E_k$ bounds all contributions not
represented explicitly in $P_k$, including nonlinear
terms, propagated remainders, and rounding errors
introduced by floating-point operations.
When the context is clear, we write $T_k$ for
$T_k^{\mathrm{fp}}$.
In \Cref{sec:app-motivation-initial-enclosure,sec:app-motivation-contracted-enclosure,sec:app-motivation-affine-enclosures},
we illustrate the construction of rounding-aware Taylor models
in detail using the three models from the motivating example in
\Cref{sec:motivation-and-overview}.

\subsection{Applicability and Soundness of Rounding-Aware Taylor Models}
\label{sec:soundness-and-applicability}

\parahead{Applicability.}
Classical Taylor model theory requires the underlying
function to be sufficiently differentiable on an open
neighborhood of the domain and the remainder interval
to enclose the approximation error throughout the domain~\cite{makino2003taylor}.
Floating-point arithmetic introduces additional constraints due to the finite representable range and IEEE~754 exceptional values.
In particular, an operation may overflow or produce NaN,
and such outcomes cannot be represented by the corresponding
Taylor model over the reals.
We therefore require the following applicability conditions over the current
variable domains:
(1)~the expression consists only of finite constants, floating-point variables,
unary negation, and the supported binary operations
$\oplus$, $\ominus$, $\otimes$, and $\oslash$;
(2)~every leaf variable domain contains only finite floating-point values;
(3)~for each division $A\oslash B$, the denominator model satisfies
$\alpha_B\neq0$ and $0\notin\mathcal{I}(T_B^{\mathrm{fp}})$; and
(4)~the pre-rounding real interval $\mathcal{I}(T_S^{\mathrm{real}})$ of each
rounded operation lies within $[-f_{\max},f_{\max}]$ for its target format.
When these conditions are not satisfied over the current
domain, the rounding-aware Taylor model construction
is not applicable.
CP search can refine the domain through splitting and
reassess the applicability conditions on each resulting
subdomain.
We call a constraint \emph{applicable} on the current
domain if its rounding-aware Taylor model can be constructed.

\parahead{Soundness.}
Prior work has established rigorous enclosure guarantees
for Taylor models in real arithmetic~\cite{makino2003taylor}.
We establish the soundness of
our rounding-aware Taylor
models for floating-point expressions under
IEEE~754 semantics, and derive the corresponding guarantee
for constraint residuals.

For the following results, let
$\mathbf{x}:=(x_1,\ldots,x_n)^{\mathsf T}$ collect the variables
of the expression or constraint under consideration.
We use $\xi_i$ for the normalized symbolic variable associated
with $x_i$, and $\boldsymbol{\xi}$ for the vector of these variables.
For any floating-point assignment $\mathcal{A}$ within the
current domains, by a slight abuse of notation, we write
$\mathcal{A}[\xi_i]$ for its induced normalized coordinate and
$\mathcal{A}[\boldsymbol{\xi}]$ for the corresponding vector.
These coordinates satisfy
$\operatorname{rat}(\mathcal{A}\llbracket x_i\rrbracket)
=c_i+r_i\mathcal{A}[\xi_i]$
via \Cref{eq:taylor-normalization}.
We set $\mathcal{A}[\xi_i]=0$ when $r_i=0$, with
$\mathcal{A}[\boldsymbol{\xi}]
:=(\mathcal{A}[\xi_1],\ldots,\mathcal{A}[\xi_n])^{\mathsf T}$.
All models below are constructed over the interval hulls of
these domains and written as
$T^{\mathrm{fp}}(\boldsymbol{\xi})=\alpha+L(\boldsymbol{\xi})+E$.
We use subscript $S$ for the model of an expression $S$
and subscript $k$ for the model of a constraint residual $H_k$.
The floating-point result of $S$ under $\mathcal{A}$
is denoted by $v_S$.

\begin{theorem}[Soundness of Taylor models for floating-point expressions]
\label{thm:rounding-aware-relational-enclosure}
Let $S$ be a floating-point arithmetic expression
satisfying the applicability conditions over the
current variable domains.
Suppose applying the construction to $S$ yields $T_S^{\mathrm{fp}}$.
Then, for every floating-point assignment $\mathcal{A}$
within these domains, there exists $\rho_S\in E_S$ such that
\begin{equation}
\label{eq:taylor-expression-invariant}
    \operatorname{rat}(v_S)
    =
    \alpha_S+L_S(\mathcal{A}[\boldsymbol{\xi}])+\rho_S.
\end{equation}
\end{theorem}

Applying \Cref{thm:rounding-aware-relational-enclosure} to the two sides
of a constraint yields the following corollary.

\begin{corollary}[Soundness of Taylor models for floating-point constraint residuals]
\label{cor:rounding-aware-residual-enclosure}
Let $C_k$ be a floating-point numerical constraint
satisfying the applicability conditions over the
current variable domains, and let $H_k$ denote
its residual.
Suppose applying the construction to $H_k$ yields $T_k^{\mathrm{fp}}$.
Then, for every floating-point assignment $\mathcal{A}$
within these domains, there exists $\rho_k\in E_k$ such that
\begin{equation}
\label{eq:taylor-invariant}
    H_k(\mathcal{A}\llbracket\mathbf{x}\rrbracket)
    =
    \alpha_k+L_k(\mathcal{A}[\boldsymbol{\xi}])+\rho_k.
\end{equation}
\end{corollary}

The proofs are provided in \Cref{sec:app-relational-taylor-enclosure-soundness}.

\section{Strengthening Floating-Point CP with Taylor Models}
\label{sec:approach}
\toolname exploits the relational information retained
in rounding-aware Taylor models to enable Taylor model-based contraction, joint conflict detection, and
Taylor model-guided search.
These techniques strengthen constraint reasoning
and guide the search for models.

\subsection{Overall Solving Procedure}
\label{sec:overall-solving-procedure}

\toolname extends an interval-based CP framework with relational
reasoning while retaining interval propagation and systematic
search.
The solver maintains a domain map $\mathcal D$ that
associates each CP variable with a domain, including
input variables and auxiliary variables representing
intermediate expression values.
It assigns each variable $v$ its current domain
$D_v:=\mathcal D(v)$.
A floating-point domain contains values from the
corresponding IEEE~754 format, including finite
numbers, the two distinct
signed zeros, positive and negative
infinities, and NaN.
A rounding-mode domain is a subset of the five
IEEE~754 rounding modes and
a Boolean domain is a subset of
$\{\mathsf{false},\mathsf{true}\}$.

In \Cref{alg:search}, Boolean and interval tasks correspond to
primitive constraints in the network, while Taylor tasks correspond to
numerical constraints with supported residual representations.
Each task is represented by $(\mathrm{idx},t,C)$, where
$\mathrm{idx}$ is its fixed unique index, $t$ is the propagation type,
and $C$ is the associated constraint.
Each propagation task is associated with all CP variables whose
domains it may read or contract, including those used to check applicability.

\definecolor{flnovel}{HTML}{0072B2}

\begin{algorithm}[!htbp]
\caption{\textsc{Search}: floating-point CP with relational reasoning and Taylor model guidance}
\label{alg:search}
\small
\begin{algorithmic}[1]
\Statex \textbf{Input:} Formula $\varphi$; current domain map $\mathcal D$
\Statex \textbf{Output:} $(r,m)$, where $r\in\{\textsc{sat},\textsc{unsat}\}$;
$m$ is a model if $r=\textsc{sat}$ and \textsc{none} otherwise
\Function{Search}{$\varphi,\mathcal D$}
    \State $(s,\mathcal D)\gets\Call{Propagate}{\varphi,\mathcal D}$\label{ln:search-propagate}
    \If{$s=\textsc{conflict}$}\label{ln:search-propagation-conflict}
        \Return $(\textsc{unsat},\textsc{none})$
    \EndIf

    \State $\mathcal M \gets\Call{SelectCandidates}{\mathcal D}$\label{ln:search-candidate}
    \State $m\gets\Call{ValidateModels}{\varphi,\mathcal M}$\label{ln:search-validate}
    \If{$m\ne\textsc{none}$}
        \Return $(\textsc{sat},m)$
    \ElsIf{$\mathcal D$ determines a complete assignment}\label{ln:search-complete}
        \Return $(\textsc{unsat},\textsc{none})$
    \EndIf

    \State \textcolor{flnovel}{$\mathcal T\gets
        \Call{BuildTaylorModels}{\varphi,\mathcal D}$}\label{ln:search-build}
        \Comment{\textcolor{flnovel}{\Cref{sec:rounding-aware-relational-taylor-enclosures}}}
    \State \textcolor{flnovel}{$s\gets
        \Call{JointConflictDetection}{\varphi,\mathcal D,\mathcal T}$}\label{ln:search-joint}
        \Comment{\textcolor{flnovel}{\Cref{sec:joint-conflict-detection}}}
    \If{\textcolor{flnovel}{$s=\textsc{conflict}$}}\label{ln:search-joint-conflict}
        \textcolor{flnovel}{\Return $(\textsc{unsat},\textsc{none})$}
    \EndIf

    \State \textcolor{flnovel}{$(v,\mathcal P_v)\gets
        \Call{ChooseBranches}{\mathcal D,\mathcal T}$}\label{ln:search-choose}
        \Comment{\textcolor{flnovel}{\Cref{sec:taylor-guided-search}}}
    \For{each $D_v'\in\mathcal P_v$}\label{ln:search-branches}
        \State $(r,m)\gets
            \Call{Search}{\varphi,\mathcal D[v\mapsto D_v']}$
            \label{ln:search-recurse}
        \If{$r=\textsc{sat}$}\label{ln:search-child-sat}
            \Return $(\textsc{sat},m)$
        \EndIf
    \EndFor
    \State \Return $(\textsc{unsat},\textsc{none})$\label{ln:search-exhausted}
\EndFunction
\Statex
\Function{Propagate}{$\varphi,\mathcal D$}
    \If{some $\mathcal D(v)=\varnothing$}\label{ln:propagate-empty}
        \Return $(\textsc{conflict},\mathcal D)$
    \EndIf
    \State Register tasks $\{(\mathrm{idx},t_{\mathrm{idx}},C_{\mathrm{idx}})\mid \mathrm{idx}=1,\ldots,k\}$.
        \label{ln:propagate-register}
        \Comment{Boolean, Interval, then \textcolor{flnovel}{Taylor}}
    \State $Q\gets$ queue of all $(\mathrm{idx},t,C)$ tasks in increasing $\mathrm{idx}$ order
        \label{ln:propagate-queue}
    \While{$Q\ne\varnothing$}\label{ln:propagate-loop}
        \State $(\mathrm{idx},t,C)\gets\Call{PopFront}{Q}$\label{ln:propagate-pop}
        \If{$t=\textsc{Boolean}$}\label{ln:propagate-boolean-kind}
            \State $(s,\mathcal D)\gets
                \Call{BCP}{C,\mathcal D}$\label{ln:propagate-boolean}
        \ElsIf{$t=\textsc{Interval}$}\label{ln:propagate-kind}
            \State $(s,\mathcal D)\gets
                \Call{IntervalContract}{C,\mathcal D}$\label{ln:propagate-primitive}
        \ElsIf{\textcolor{flnovel}{
            $t=\textsc{Taylor}$}}
                \label{ln:propagate-applicable}
            \State \textcolor{flnovel}{$(s,\mathcal D)\gets
                \Call{TaylorContract}{C,\mathcal D}$}
                \label{ln:propagate-contract}
                \Comment{\textcolor{flnovel}{\Cref{sec:relational-taylor-contraction}}}
        \EndIf
        \If{$s=\textsc{conflict}$}\label{ln:propagate-conflict}
            \Return $(\textsc{conflict},\mathcal D)$
        \EndIf
        \State For each reduced domain, append its unqueued tasks to $Q$ in increasing $\mathrm{idx}$ order
            \label{ln:propagate-schedule}
    \EndWhile
    \State \Return $(\textsc{stable},\mathcal D)$
        \label{ln:propagate-stable}
\EndFunction
\end{algorithmic}
\end{algorithm}

\Cref{alg:search} presents the overall procedure,
consisting of the recursive \textsc{Search} procedure and its
\textsc{Propagate} subroutine. The components
introduced by \toolname are highlighted in \textcolor{flnovel}{blue}.
\textsc{Search} begins by invoking \textsc{Propagate} to
contract the current variable domains
(Line~\ref{ln:search-propagate}).
A detected conflict closes the current node with
\textsc{unsat} (Line~\ref{ln:search-propagation-conflict}).
Otherwise, \textsc{SelectCandidates} generates
candidate assignments from representative values
in the current domains, including IEEE~754 special
values and domain endpoints; in particular, whenever
all variable domains are singletons, $\mathcal M$
contains the resulting unique complete assignment.
\textsc{ValidateModels} checks these candidates
against the original formula
and returns a model if one is found
(Lines~\ref{ln:search-candidate}--\ref{ln:search-validate}).
If all variable domains are singletons, failed
validation of the sole remaining assignment
closes the node (Line~\ref{ln:search-complete}).

If no valid model is found and no conflict is detected,
\textsc{BuildTaylorModels} collects rounding-aware Taylor models
for applicable numerical constraints whose truth values
are fixed, respecting their required polarity\footnote{
Polarity indicates whether a constraint is required to be true
(positive polarity) or false (negative polarity).
In the latter case, reasoning uses the negated constraint.}
(Line~\ref{ln:search-build}).
\textsc{JointConflictDetection} checks the satisfiability
of their combined relaxed linear constraints
(Line~\ref{ln:search-joint}) and closes the node if the
system is unsatisfiable (Line~\ref{ln:search-joint-conflict}).
Otherwise, \textsc{ChooseBranches} selects a variable
with a nonsingleton domain and returns an ordered partition
of that domain into finitely many nonempty proper subdomains
(Line~\ref{ln:search-choose}).
Disjunctions are resolved by branching on the Boolean variables associated with numerical constraints.
Assigning a Boolean variable fixes the polarity of its associated constraint, determining whether the constraint or its negation is propagated.
When applicable, the Taylor model-guided heuristic selects the branching variable and orders its branches.
The procedure explores these subdomains recursively
(Lines~\ref{ln:search-branches}--\ref{ln:search-recurse}),
returning a model if found
(Line~\ref{ln:search-child-sat}) or \textsc{unsat}
after exhausting every child
(Line~\ref{ln:search-exhausted}).

We associate each constraint with one or more propagation tasks.
Numerical constraints may have both interval and Taylor propagation tasks.
All tasks are registered
and assigned indices, with Boolean tasks first,
then interval tasks, and finally Taylor tasks
(Line~\ref{ln:propagate-register}).
\textsc{Propagate} maintains a queue $Q$ of tasks.
Then, all registered tasks are enqueued in increasing index order (Line~\ref{ln:propagate-queue}).
At each iteration, a task $(\mathrm{idx},t,C)$ is removed from the front of $Q$
and processed according to its type (Line~\ref{ln:propagate-pop}).
For Boolean tasks,
\textsc{BCP} propagates truth assignments
through logical connectives~\cite{moskewicz2001chaff}
(Lines~\ref{ln:propagate-boolean-kind}--\ref{ln:propagate-boolean}).
For interval tasks, \textsc{IntervalContract} performs interval contraction~\cite{michel2001solving,marre2010improving}
(Lines~\ref{ln:propagate-kind}--\ref{ln:propagate-primitive}).
For a Taylor task, \textsc{TaylorContract} checks whether
$C$ has a fixed Boolean truth value and satisfies the
applicability conditions on the current domains; if so, it
constructs a rounding-aware Taylor model for the required
polarity and applies the corresponding contractions, and
otherwise leaves $\mathcal D$ unchanged
(Line~\ref{ln:propagate-contract}).
Any detected conflict terminates propagation
(Line~\ref{ln:propagate-conflict}).
For each reduced variable domain, the associated tasks not already in
$Q$ are appended to the tail of the queue in increasing $\mathrm{idx}$ order
(Line~\ref{ln:propagate-schedule}).
If no conflict is detected, propagation terminates when \(Q\) becomes empty
(Line~\ref{ln:propagate-stable}).
We provide proofs of the termination, soundness, and completeness
of the overall solving procedure in
\Cref{sec:app-search-correctness-completeness}.

\subsection{Taylor Model-Based Contraction}
\label{sec:relational-taylor-contraction}

Taylor model-based contraction strengthens propagation by
exploiting the relational information captured by
rounding-aware Taylor models.
\textsc{TaylorContract} uses this information to derive
tighter floating-point domains.

Consider a numerical constraint \(C_k\) with residual
\(H_k\) and rounding-aware Taylor model \(T_k\), using
the notations of \Cref{sec:relational-taylor-representation}.
We initialize \(I(H_k):=\mathcal I(T_k)\), where
\(\mathcal I(T_k)\) denotes the interval evaluation of $T_k=\alpha_k+L_k(\boldsymbol{\xi})+E_k$.
The constraint further restricts this interval
by updating
\[
I(H_k)\gets I(H_k)\cap J_k,
\]
where
\(J_k=(-\infty,0]\) if \(\triangleleft_k\) is \(\leq\),
and \(J_k=(-\infty,0)\) otherwise.
An empty intersection establishes a conflict.
Otherwise, the restricted residual interval is propagated
backward to the normalized coordinates.

Consider any satisfying assignment $\mathcal{A}$ of $C_k$
within the current domains.
By \Cref{cor:rounding-aware-residual-enclosure}, its residual satisfies
$H_k(\mathcal{A}\llbracket\mathbf{x}\rrbracket)
=\alpha_k+
\boldsymbol{\beta}_k^{\mathsf T}\mathcal{A}[\boldsymbol{\xi}]
+\rho_k$ for some $\rho_k\in E_k$.
This residual lies in the restricted interval $I(H_k)$.
Isolating coordinate $\xi_i$ and bounding the other
contributions using interval arithmetic yields
\[
\beta_{k,i}\mathcal{A}[\xi_i]
\in
I(H_k)-\alpha_k
-\sum_{j\ne i}\beta_{k,j}I(\xi_j)-E_k,
\]
where $I(\xi_j)$ denotes the current interval of
the normalized coordinate $\xi_j$, initialized to $[-1,1]$
(or $[0,0]$ when $r_j=0$).
For each coordinate $\xi_i$ with $r_i>0$ and
$\beta_{k,i}\ne0$, dividing the right-hand-side interval
by $\beta_{k,i}$ yields a bound that contains
$\mathcal{A}[\xi_i]$ for every satisfying assignment
$\mathcal{A}$.
Intersecting this bound with the current interval
$I(\xi_i)$ gives the following contraction:
\begin{equation}
\label{eq:taylor-coordinate-bound}
    I'(\xi_i)
    :=I(\xi_i)\cap
    \frac{I(H_k)-\alpha_k
        -\sum_{j\ne i}\beta_{k,j}I(\xi_j)-E_k}
         {\beta_{k,i}}.
\end{equation}
We first map the resulting interval back to the original
real coordinate using \Cref{eq:taylor-normalization}.
We then restrict the floating-point domain to values
lying within the mapped interval:
\begin{equation}
\label{eq:taylor-domain-restriction}
    D_i':=\{v\in D_i\mid
        \operatorname{rat}(v)\in c_i+r_i I'(\xi_i)\}.
\end{equation}
Taylor model-based contraction is sound because it
preserves every satisfying assignment.
The detailed proof is provided in
\Cref{sec:app-relational-taylor-contraction-soundness}.

\subsection{Joint Conflict Detection}
\label{sec:joint-conflict-detection}

Propagating each constraint in isolation may fail to detect
conflicts arising from their conjunction~\cite{bessiere2006constraint,araya2012contractor}.
To detect such conflicts, \toolname combines
relaxed linear constraints derived from rounding-aware Taylor
models and checks the resulting system
using rational simplex~\cite{dutertre2006fast}.

Let $K$ be the index set of applicable numerical constraints whose
Boolean truth values are fixed.
Let \(\mathbf{x}:=(x_1,\ldots,x_n)^{\mathsf T}\) collect
the floating-point variables appearing in these constraints,
with \(\boldsymbol{\xi}\in[-1,1]^n\) denoting
normalized coordinates. For each constraint
\(H_k\mathrel{\triangleleft_k}0\), where
\(\triangleleft_k\in\{\leq,<\}\), its rounding-aware Taylor model is
\(T_k=\alpha_k+\boldsymbol{\beta}_k^{\mathsf T}
\boldsymbol{\xi}+E_k\), with
\(E_k=[\rho_k^-,\rho_k^+]\).

Replacing each interval remainder by its lower bound
yields the following relaxed linear system
\begin{equation}
\label{eq:joint-necessary-system}
    \ell_k(\boldsymbol{\xi})
    :=
    \alpha_k
    +\boldsymbol{\beta}_k^{\mathsf T}\boldsymbol{\xi}
    +\rho_k^-
    \leq 0,
    \qquad
    k\in K,\quad
    \boldsymbol{\xi}\in[-1,1]^n.
\end{equation}
Every assignment satisfying the original
constraints also satisfies the relaxed linear system.
Therefore, if the relaxed linear system is unsatisfiable,
the original constraints are jointly unsatisfiable
within the current domains.
By \Cref{cor:rounding-aware-residual-enclosure},
every satisfying assignment \(\mathcal{A}\) of \(C_k\) has a residual
\(H_k(\mathcal{A}\llbracket\mathbf{x}\rrbracket)
=\alpha_k+\boldsymbol{\beta}_k^{\mathsf T}
\mathcal{A}[\boldsymbol{\xi}]+\rho_k\) for some
\(\rho_k\in E_k\).
Consequently,
\(\ell_k(\mathcal{A}[\boldsymbol{\xi}])
\leq H_k(\mathcal{A}\llbracket\mathbf{x}\rrbracket)\triangleleft_k0\).
We use rational simplex to check the satisfiability of
the relaxed linear system in \Cref{eq:joint-necessary-system}.

\subsection{Taylor Model-Guided Search}
\label{sec:taylor-guided-search}

When propagation reaches a fixed point and joint conflict
detection finds no conflict, \toolname proceeds to
branching.
Variable selection and branch ordering
significantly affect
the efficiency of model finding.
We use the first-order polynomial parts of Taylor models
to guide variable selection and branch ordering.

For each constraint with Taylor model \(T_k\), let
\(P_k(\boldsymbol{\xi})
:=\alpha_k+\boldsymbol{\beta}_k^{\mathsf T}\boldsymbol{\xi}\)
denote its first-order polynomial.
To make the coefficients comparable across constraints, define
\(m_k:=\max(|\alpha_k|,\|\boldsymbol{\beta}_k\|_\infty)\).
We consider only constraints with \(m_k>0\) in the search heuristic, since \(m_k=0\) implies \(P_k\equiv0\).
For \(m_k>0\), we normalize the coefficients as
\(\widehat{\alpha}_k:=\alpha_k/m_k\) and
\(\widehat{\boldsymbol{\beta}}_k:=\boldsymbol{\beta}_k/m_k\),
yielding the normalized polynomial
\(\widehat{P}_k(\boldsymbol{\xi})
:=\widehat{\alpha}_k+
\widehat{\boldsymbol{\beta}}_k^{\mathsf T}\boldsymbol{\xi}\).

\parahead{Variable selection.}
Our Taylor model guidance is used for floating-point
variable selection.
For each numerical constraint $C_k$, positive values of
$\widehat{P}_k$ indicate predicted constraint violations.
We therefore retain only constraints whose normalized polynomial
is positive at the box center, where its value is
$\widehat{\alpha}_k$.
We then define a local surrogate objective using the
squared residual approximations of the retained constraints:
\begin{equation}
\label{eq:taylor-violation-surrogate}
    \Phi(\boldsymbol{\xi})
    :=
    \frac12
    \sum_{k:\widehat{\alpha}_k>0}
    \left(
        \widehat{\alpha}_k
        +\widehat{\boldsymbol{\beta}}_k^{\mathsf T}
        \boldsymbol{\xi}
    \right)^2.
\end{equation}
At the box center $\boldsymbol{\xi}=\mathbf0$,
$\Phi(\mathbf0)$ measures the aggregate squared
residual approximations of the selected constraints.
To estimate the influence of each variable,
we compute the partial derivative of $\Phi$
at the box center
\begin{equation}
\label{eq:taylor-search-gradient}
    g_i
    :=
    \left.
    \frac{\partial\Phi}{\partial\xi_i}
    \right|_{\boldsymbol{\xi}=\mathbf0}
    =
    \sum_{k:\widehat{\alpha}_k>0}
        \widehat{\alpha}_k\widehat{\beta}_{k,i}.
\end{equation}
The gradient component $g_i$ measures the local sensitivity
of the surrogate objective $\Phi$ to the normalized
coordinate $\xi_i$.
Among floating-point variables with nonsingleton
domains, we define the branching score as
$\mathsf{score}(x_i):=|g_i|$ and prioritize
variables with higher scores.
Ties are broken by higher constraint degree,
defined as the number of constraints containing a variable,
followed by smaller domain size.
When no eligible variable has usable relational information from Taylor models,
\toolname falls back to constraint degree and domain size.

\parahead{Branch ordering.}
After selecting $x_i$, \toolname partitions its domain
into nonempty, disjoint subdomains that cover the original
domain, with each branch strictly reducing the domain.
For divisors whose domains cross zero, negative values,
the two signed zeros, and positive values are separated.
For other finite floating-point domains, Taylor model-guided branching
isolates a representable midpoint as a singleton branch
and partitions the remaining values into subdomains.

The sign of $g_i$ determines the preferred branching
direction for locally reducing the surrogate objective.
Branches corresponding to smaller values of $x_i$ are
prioritized when $g_i>0$, whereas those corresponding
to larger values are prioritized when $g_i<0$.

\section{Implementation and Experiments}
\label{sec:evaluation}

\toolname is implemented in C++17 and uses GMP/GMPXX
for exact rational arithmetic in rounding-aware Taylor
model construction and simplex reasoning.
We use SOMTParser\footnote{\url{https://github.com/fuqi-jia/SOMTParser}}
to parse input formulas in the SMT-LIB format.

We evaluate \toolname against five complete and six incomplete floating-point solvers, and assess the effectiveness of its relational reasoning techniques and search heuristics.
The evaluation addresses the following research questions.

\begin{itemize}
    \item \textbf{RQ1: Comparison with complete solvers.}
Can \toolname solve more instances and obtain lower
PAR-2 scores than existing complete floating-point
solvers on SMT-LIB and program-derived benchmarks?

    \item \textbf{RQ2: Comparison with incomplete solvers.}
Can \toolname find models for more instances
and obtain lower PAR-2 scores than existing incomplete
floating-point solvers on SMT-LIB and program-derived
benchmarks?
    \item \textbf{RQ3: Ablation study.}
    How do Taylor model-based contraction, joint conflict detection,
    and Taylor model-guided search contribute to solving
    effectiveness and search efficiency?
\end{itemize}

\parahead{Baselines.}
We compare \toolname with eleven existing floating-point
solvers spanning bit-blasting, constraint programming,
numerical optimization, and fuzzing.
The complete baselines are
Bitwuzla~\cite{niemetz2023bitwuzla},
cvc5~\cite{barbosa2022cvc5},
MathSAT5~\cite{cimatti2013mathsat5},
Z3~\cite{de2008z3}, and
COLIBRI~\cite{marre2017real}.
Among these solvers, Bitwuzla, COLIBRI, and cvc5
ranked first, second, and third, respectively,
in the \texttt{QF\_FP} Single Query Track of
SMT-COMP 2026\footnote{\href{https://smt-comp.github.io/2026/results/qf_fp-single-query/}{SMT-COMP 2026 \texttt{QF\_FP} results}}.
The incomplete baselines are
Grater~\cite{chen2025solving},
StageSAT~\cite{zhang2026scalable},
XSat~\cite{fu2016xsat},
goSAT~\cite{khadra2017gosat},
QSF~\cite{yang2025qsf}, and
JFS~\cite{liew2019just}.
Since StageSAT supports parallel solving, we evaluate
it with one worker (StageSAT) and 14 workers
(StageSAT-14C), matching the configuration used in its
original evaluation~\cite{zhang2026scalable}.

\parahead{Benchmarks and Preprocessing.}
We construct four benchmark groups according to the evaluation
objectives and benchmark sources, as summarized in
\Cref{tab:benchmark-groups}.
\emph{All-SMTLIB} and \emph{All-Program} cover
both satisfiable and unsatisfiable instances, whereas
\emph{Subset-SMTLIB} and \emph{Subset-Program}
contain only satisfiable instances supported by all
incomplete solvers.
\begingroup
\setlength{\leftmargini}{1em}
\begin{description}

\item[\textbf{All-SMTLIB.}]
All-SMTLIB consists of benchmarks from the 2025 SMT-LIB
release~\cite{preiner2025smtlib}.
It includes all 40,406 instances in the \texttt{QF\_FP}
collection and 245 Pine instances in the \texttt{FP}
collection. The Pine instances are derived from verification
conditions for the inductiveness of floating-point loop
invariants~\cite{izycheva2020counterexample}.
Although the \texttt{FP} logic permits quantifiers, all
Pine instances in this group are quantifier-free.
The resulting group contains 40,651 instances.

\item[\textbf{All-Program.}]
The QSF Program suite~\cite{yang2025qsf} provides
3,493 program-derived instances formulated in
the \texttt{QF\_BVFP} logic.
Since \toolname and the compared
incomplete solvers other than QSF do not support general
\texttt{QF\_BVFP} formulas, we convert the instances
that can be represented in pure \texttt{QF\_FP} using
three semantics-preserving rules.
First, bit-vector variables used to define floating-point
variables and used exclusively as floating-point values
are replaced with the corresponding floating-point variables.
Second, bit-vector constants are reinterpreted as their
corresponding floating-point constants, while real constants
are converted into floating-point constants according to
the rounding modes.
Finally, ITE expressions and bit-vector encodings of Boolean
conditions are eliminated while preserving their semantics.

Applying these rules yields 2,079 \texttt{QF\_FP} instances.
The remaining 1,414 instances cannot be converted and
are therefore excluded.
Removing 401 duplicate instances leaves 1,678 distinct
instances, which constitute the All-Program benchmark group.

\item[\textbf{Subset-SMTLIB.}]
We collect 874 candidate instances from the benchmark
suites used in the original evaluations of
Grater (234)~\cite{chen2025solving},
JFS (160)~\cite{liew2019just},
XSat (214)~\cite{fu2016xsat}, and
QSF (266)~\cite{yang2025qsf}.
StageSAT~\cite{zhang2026scalable} uses benchmarks from the
Grater and XSat suites, while
goSAT~\cite{khadra2017gosat} uses the XSat suite.
We then retain only instances supported by all
incomplete solvers under comparison.

We first exclude 118 instances, including 108 with features outside the common fragment supported by all compared incomplete solvers and 10 with no asserted constraints
or no free floating-point variables.
For the remaining instances,
we eliminate ITE expressions and bit-vector encodings of
Boolean conditions, and convert bit-vector and real constants
to their corresponding floating-point representations. 
We then use Bitwuzla to identify and exclude
112 UNSAT instances.
This leaves 644 satisfiable instances across the four source suites.
Deduplicating these suites yields 240 satisfiable instances.
We refer to the resulting benchmark as Subset-SMTLIB,
reflecting its origin in the SMT-LIB \texttt{QF\_FP}
and Pine \texttt{FP} collections.

\item[\textbf{Subset-Program.}]
Starting from the 1,678 distinct instances in All-Program,
we exclude 832 instances containing features not supported
by all compared incomplete solvers (specifically,
\texttt{fp.abs} and floating-point classification predicates).
We further use Bitwuzla to identify 12 unsatisfiable
instances, which are excluded from the benchmark,
leaving 834 satisfiable instances in the
Subset-Program group.

\end{description}
\endgroup

\begin{table*}[!htbp]
\centering
\caption{Benchmark groups, sources, and filtering statistics.
\emph{Excluded} counts instances removed due to conversion or
fragment restrictions, missing asserted constraints, or the
absence of free floating-point variables.
\emph{Filtered} counts instances remaining after these exclusions
and the removal of UNSAT cases.
\emph{Deduplicated} counts distinct instances retained
in the final benchmark group after deduplication.
}
\label{tab:benchmark-groups}
\small
\setlength{\tabcolsep}{3pt}
\renewcommand{\arraystretch}{1.1}

\begin{tabular*}{\linewidth}{@{}@{\extracolsep{\fill}}llrrrrr@{}}
\toprule
Benchmark group & Source suite & Initial & Excluded & UNSAT & Filtered & Deduplicated \\
\midrule

\multirow[c]{2}{*}{All-SMTLIB\tablefootnote{
\href{https://doi.org/10.5281/zenodo.16740866}
{2025 SMT-LIB release (non-incremental benchmarks), version 2025.08.04}}}
& SMT-LIB \texttt{QF\_FP}
& 40,406 & - & - & 40,406
& \multirow[c]{2}{*}{\textbf{40,651}} \\

& SMT-LIB \texttt{FP} (Pine)~\cite{izycheva2020counterexample}
& 245 & - & - & 245 & \\

\midrule

All-Program
& QSF Program suite~\cite{yang2025qsf}
& 3,493 & 1,414 & - & 2,079 & \textbf{1,678} \\

\midrule

\multirow[c]{4}{*}{Subset-SMTLIB}
& Grater suite~\cite{chen2025solving}
& 234 & 5 & 0 & 229
& \multirow[c]{4}{*}{\textbf{240}} \\

& JFS suite~\cite{liew2019just}
& 160 & 24 & 13 & 123 & \\

& XSat suite~\cite{fu2016xsat}
& 214 & 28 & 71 & 115 & \\

& QSF SMT-LIB suite~\cite{yang2025qsf}
& 266 & 61 & 28 & 177 & \\

\midrule

Subset-Program
& All-Program
& 1,678 & 832 & 12 & 834 & \textbf{834} \\

\bottomrule
\end{tabular*}
\end{table*}

\parahead{Experimental Environment.}
All experiments were conducted on servers running
Ubuntu 20.04.6 LTS, each equipped with two Intel Xeon
Silver 4314 processors (2.40\,GHz) and 128\,GiB of RAM.
Each solver was restricted to a single CPU core,
except StageSAT-14C, which was allocated 14 cores
to match its original evaluation configuration~\cite{zhang2026scalable}.
Each run was subject to a 1,200\,s timeout,
following SMT-COMP,
and a 32\,GiB memory limit.

\parahead{Metrics.}
Each incomplete baseline is run independently five times,
and we report the average results across these runs.
SAT results from \toolname and all other baseline solvers
are credited only when their reported models are independently
validated against the input formulas using
Bitwuzla~\cite{niemetz2023bitwuzla}.
UNSAT results from incomplete solvers are treated as \emph{Unknown}.

We report \emph{SAT}, \emph{UNSAT}, \emph{Solved},
\emph{Error}, \emph{OOM}, \emph{Timeout}, \emph{Unknown},
\emph{Invalid}, and \emph{PAR-2}.
\emph{SAT} and \emph{UNSAT} count satisfiable
and unsatisfiable results, respectively, while
\emph{Solved} is their sum.
\emph{Error} includes execution failures and unsupported
inputs. For complete solvers, it also includes inconsistent
UNSAT results contradicted by models.
\emph{OOM} denotes runs exceeding the 32\,GiB memory
limit.
\emph{Timeout} denotes runs exceeding the time limit
of $T=1{,}200$\,s, following the SMT-COMP setting.
\emph{Unknown} counts runs that terminate without a
credited SAT or UNSAT result, excluding failures and
rejected models.
\emph{Invalid} counts SAT results whose reported models
fail independent validation.
For \emph{PAR-2}, solved instances contribute their
measured solving time, while all other outcomes incur
a penalty of $2T=2{,}400$\,s. We report the arithmetic mean of these
contributions over all instances in the benchmark group.

\subsection{RQ1: Comparison with Complete Solvers}
\label{sec:rq1-complete-solvers}

We evaluate \toolname against five complete floating-point solvers on All-SMTLIB and All-Program.
We report the results for the two benchmark groups separately.

\begin{table}[!htbp]
\centering
\caption{Solver comparison on All-SMTLIB with complete baselines.}
\label{tab:rq1-smt-complete-baselines}
\small
\setlength{\tabcolsep}{3pt}
\renewcommand{\arraystretch}{1.1}
\begin{tabular*}{\linewidth}{@{}@{\extracolsep{\fill}}lrrrrrrrrr@{}}
\toprule
Solver & SAT & UNSAT & Solved & Error & OOM & Timeout & Unknown & Invalid & PAR-2 (s) \\
\midrule
Bitwuzla & 20,475 & 20,141 & 40,616 & \textbf{0} & \textbf{0} & 35 & \textbf{0} & \textbf{0} & 3.47 \\
cvc5 & 20,438 & 20,106 & 40,544 & \textbf{0} & 4 & 103 & \textbf{0} & \textbf{0} & 7.65 \\
MathSAT5 & 17,580 & 17,265 & 34,845 & 5,668 & \textbf{0} & 138 & \textbf{0} & \textbf{0} & 344.09 \\
COLIBRI & 20,455 & 20,129 & 40,584 & \textbf{0} & \textbf{0} & 67 & \textbf{0} & \textbf{0} & 4.98 \\
Z3 & 20,359 & 20,096 & 40,455 & \textbf{0} & 33 & 163 & \textbf{0} & \textbf{0} & 14.02 \\
\midrule
\toolname & \textbf{20,490} & \textbf{20,161} & \textbf{40,651} & \textbf{0} & \textbf{0} & \textbf{0} & \textbf{0} & \textbf{0} & \textbf{0.05} \\
\bottomrule
\end{tabular*}
\end{table}

\parahead{All-SMTLIB.}
\Cref{tab:rq1-smt-complete-baselines} presents the results
on All-SMTLIB. 
\toolname solves all 40,651 instances,
including 20,490 SAT and 20,161 UNSAT instances.
Among the complete baselines, Bitwuzla is the
SOTA solver, solving the largest number
of instances and achieving the lowest PAR-2 score.
Compared with Bitwuzla, \toolname solves 35 additional
instances and reduces PAR-2 from 3.47\,s to 0.05\,s,
a reduction of approximately 98.6\%.
On this benchmark,
\toolname outperforms both bit-blasting and CP-based baselines
in the number of solved instances and PAR-2.
MathSAT5 encounters 5,668 errors due to unsupported
\texttt{fp.fma} or \texttt{fp.rem} operations, which
are counted as \emph{Error}.
We further analyze these results using per-instance runtime
scatter plots and line plots of remaining unsolved instances
versus time budget in \Cref{sec:app-rq1-smt-runtime-comparison}.

\begin{table}[!htbp]
\centering
\caption{Solver comparison on All-Program with complete baselines.}
\label{tab:rq1-program-complete-baselines}
\small
\setlength{\tabcolsep}{3pt}
\renewcommand{\arraystretch}{1.1}
\begin{tabular*}{\linewidth}{@{}@{\extracolsep{\fill}}lrrrrrrrrr@{}}
\toprule
Solver & SAT & UNSAT & Solved & Error & OOM & Timeout & Unknown & Invalid & PAR-2 (s) \\
\midrule
Bitwuzla & 1,532 & 83 & 1,615 & \textbf{0} & \textbf{0} & 63 & \textbf{0} & \textbf{0} & 107.94 \\
cvc5 & 1,524 & 12 & 1,536 & \textbf{0} & \textbf{0} & 142 & \textbf{0} & \textbf{0} & 219.04 \\
MathSAT5 & 1,490 & 4 & 1,494 & \textbf{0} & \textbf{0} & 184 & \textbf{0} & \textbf{0} & 272.47 \\
COLIBRI & 1,510 & \textbf{93} & 1,603 & 15 & \textbf{0} & 57 & 3 & \textbf{0} & 111.74 \\
Z3 & 1,408 & 0 & 1,408 & \textbf{0} & 60 & 210 & \textbf{0} & \textbf{0} & 408.92 \\
\midrule
\toolname & \textbf{1,555} & 82 & \textbf{1,637} & \textbf{0} & \textbf{0} & \textbf{41} & \textbf{0} & \textbf{0} & \textbf{59.44} \\
\bottomrule
\end{tabular*}
\end{table}

\parahead{All-Program.}
In \Cref{tab:rq1-program-complete-baselines}, \toolname solves the most
instances overall (1,637 of 1,678),
including the most
SAT instances (1,555) and 82 UNSAT instances.
Compared with Bitwuzla, the SOTA baseline,
\toolname solves 22 more instances and reduces
PAR-2 from 107.94\,s to 59.44\,s,
a reduction of 44.9\%.

\toolname solves the largest number of satisfiable instances.
COLIBRI solves the largest number of unsatisfiable instances.
However, COLIBRI also reports UNSAT for 15 additional
instances for which validated models are found.
We classify these contradictory results as \emph{Error}
and exclude them from both the \emph{UNSAT} and
\emph{Solved} categories.
We further analyze these results using per-instance runtime
scatter plots and line plots of remaining unsolved instances
versus time budget in \Cref{sec:app-rq1-program-runtime-comparison}.

\subsection{RQ2: Comparison with Incomplete Solvers}
\label{sec:rq2-incomplete-solvers}

We compare the performance of
\toolname and the incomplete baselines on Subset-SMTLIB and
Subset-Program.
For these baselines, the reported results are averaged
over five independent runs.

\begin{table}[!htbp]
\centering
\caption{Solver comparison on Subset-SMTLIB with incomplete baselines.}
\label{tab:rq2-smt-incomplete-baselines}
\small
\setlength{\tabcolsep}{3pt}
\renewcommand{\arraystretch}{1.1}
\begin{tabular*}{\linewidth}{@{}@{\extracolsep{\fill}}lrrrrrrr@{}}
\toprule
Solver & SAT & Error & OOM & Timeout & Unknown & Invalid & PAR-2 (s) \\
\midrule
Grater & 169.8 & \textbf{0} & \textbf{0} & 12.8 & \textbf{0} & 57.4 & 705.64 \\
JFS & 136.0 & \textbf{0} & \textbf{0} & 104.0 & \textbf{0} & \textbf{0} & 1,043.25 \\
StageSAT & 216.6 & \textbf{0} & \textbf{0} & 1.0 & 22.4 & \textbf{0} & 245.78 \\
StageSAT-14C & 228.2 & \textbf{0} & \textbf{0} & 1.0 & 10.8 & \textbf{0} & 125.86 \\
XSat & 92.0 & \textbf{0} & \textbf{0} & \textbf{0} & 123.0 & 25.0 & 1,482.33 \\
goSAT & 151.2 & \textbf{0} & \textbf{0} & \textbf{0} & 71.6 & 17.2 & 888.05 \\
QSF & 145.4 & \textbf{0} & \textbf{0} & 82.8 & \textbf{0} & 11.8 & 946.48 \\
\midrule
\toolname & \textbf{240} & \textbf{0} & \textbf{0} & \textbf{0} & \textbf{0} & \textbf{0} & \textbf{1.32} \\
\bottomrule
\end{tabular*}
\end{table}

\parahead{Subset-SMTLIB.}
\Cref{tab:rq2-smt-incomplete-baselines} presents the results
on Subset-SMTLIB.
\toolname finds valid models for all 240 instances,
achieving a PAR-2 of 1.32\,s.
Among the incomplete baselines, StageSAT-14C has
the largest average number of satisfiable instances solved (228.2).
Compared with StageSAT-14C, \toolname solves an
additional 11.8 instances on average and reduces PAR-2 from
125.86\,s to 1.32\,s, corresponding to a 99.0\% reduction.
We provide per-instance runtime scatter plots and line plots
of remaining unsolved instances versus time budget in
\Cref{sec:app-rq2-smt-runtime-comparison}.
We also evaluate the solvers on the benchmark suites
used in their original evaluations to extend the
comparison beyond our selected benchmarks
(\Cref{sec:app-rq2-source-collections}).

\begin{table}[!htbp]
\centering
\caption{Solver comparison on Subset-Program with incomplete baselines.}
\label{tab:rq2-program-incomplete-baselines}
\small
\setlength{\tabcolsep}{3pt}
\renewcommand{\arraystretch}{1.1}
\begin{tabular*}{\linewidth}{@{}@{\extracolsep{\fill}}lrrrrrrr@{}}
\toprule
Solver & SAT & Error & OOM & Timeout & Unknown & Invalid & PAR-2 (s) \\
\midrule
Grater & 711.8 & 1.6 & \textbf{0} & 19.8 & \textbf{0} & 100.8 & 357.39 \\
JFS & 813.0 & \textbf{0} & \textbf{0} & 21.0 & \textbf{0} & \textbf{0} & 69.57 \\
StageSAT & 790.8 & \textbf{0} & \textbf{0} & \textbf{0} & 42.2 & 1.0 & 130.64 \\
StageSAT-14C & 833.0 & \textbf{0} & \textbf{0} & \textbf{0} & 1.0 & \textbf{0} & 6.18 \\
XSat & 306.8 & 0.6 & \textbf{0} & \textbf{0} & 385.0 & 141.6 & 1,519.31 \\
goSAT & 595.6 & \textbf{0} & \textbf{0} & \textbf{0} & 238.4 & \textbf{0} & 686.27 \\
QSF & 833.2 & \textbf{0} & \textbf{0} & 0.8 & \textbf{0} & \textbf{0} & 2.79 \\
\midrule
\toolname & \textbf{834} & \textbf{0} & \textbf{0} & \textbf{0} & \textbf{0} & \textbf{0} & \textbf{0.04} \\
\bottomrule
\end{tabular*}
\end{table}

\parahead{Subset-Program.}
\Cref{tab:rq2-program-incomplete-baselines} presents
the results on Subset-Program.
\toolname finds models for all 834 instances,
achieving a PAR-2 score of 0.04\,s.
Among the incomplete baselines, QSF solves the largest
average number of satisfiable instances (833.2) and
records the lowest PAR-2 score (2.79\,s).
Overall, \toolname reduces PAR-2 by 98.6\% compared
with QSF.
We provide additional runtime analyses using per-instance
runtime scatter plots and line plots of remaining unsolved
instances versus time budget in \Cref{sec:app-rq2-program-runtime-comparison}.
We further compare \toolname with QSF on an expanded set
of program-derived instances in \Cref{sec:app-rq2-source-collections}.

\subsection{RQ3: Ablation Study}
\label{sec:rq3-ablation}

We compare the following four \toolname configurations:
\begingroup
\setlength{\leftmargini}{1em}
\begin{itemize}
    \item \textsf{Primitive CP}: implements a baseline
    floating-point CP solver 
    based on interval propagation
    and systematic search~\cite{michel2001solving}.
    \item \textsf{+ Taylor model-based contraction}: adds domain
    contraction using rounding-aware Taylor models
    (\Cref{sec:relational-taylor-contraction}).
    \item \textsf{+ Joint conflict detection}: adds conflict
    detection by checking the satisfiability of the relaxed
    linear system (\Cref{sec:joint-conflict-detection}).
    \item \textsf{+ Guided search} (\toolname): uses the
    retained Taylor coefficients to guide variable selection
    and branch ordering (\Cref{sec:taylor-guided-search}).
\end{itemize}
\endgroup
We evaluate these configurations on all 42,329 RQ1 instances
and the \emph{Root-Unresolved} subset.
The subset consists of 516 instances that remain unresolved
at the root node by \textsf{Primitive CP} with branching
disabled (under the 1,200\,s limit), including 404 instances
from All-SMTLIB and 112 from All-Program.
We additionally include COLIBRI as an external CP-based
reference in the ablation study.
\Cref{tab:rq3-ablation} reports the results.

\begin{table}[!htbp]
\centering
\caption{Ablation results on all RQ1 instances (42,329) and
root-unresolved instances (516).}
\label{tab:rq3-ablation}
\small
\setlength{\tabcolsep}{2pt}
\renewcommand{\arraystretch}{1.1}
\begin{tabular*}{\linewidth}{@{}@{\extracolsep{\fill}}lrrrrrrrr@{}}
\toprule
& \multicolumn{4}{c}{All (42,329)} & \multicolumn{4}{c}{Root-Unresolved (516)} \\
\cmidrule(lr){2-5}\cmidrule(l){6-9}
Configuration & SAT & UNSAT & Solved & PAR-2 (s) & SAT & UNSAT & Solved & PAR-2 (s) \\
\midrule
COLIBRI & 21,965 & 20,222 & 42,187 & 9.21 & 295 & 125 & 420 & 488.37 \\
\midrule
\textsf{Primitive CP} & 21,994 & 20,174 & 42,168 & 9.25 & 283 & 72 & 355 & 756.91 \\
\textsf{+ Taylor model-based contraction} & 22,012 & 20,217 & 42,229 & 5.84 & 301 & 115 & 416 & 477.40 \\
\textsf{+ Joint conflict detection} & 22,020 & 20,237 & 42,257 & 4.25 & 309 & 135 & 444 & 346.51 \\
\textsf{+ Guided search} (\toolname) & \textbf{22,045} & \textbf{20,243} & \textbf{42,288} & \textbf{2.40} & \textbf{334} & \textbf{141} & \textbf{475} & \textbf{195.29} \\
\bottomrule
\end{tabular*}
\end{table}

\parahead{All RQ1 Instances.}
Across all 42,329 instances, full \toolname solves
42,288 instances, 120 more than \textsf{Primitive CP}.
As the three components are progressively enabled,
PAR-2 decreases from 9.25\,s to 5.84\,s, 4.25\,s,
and 2.40\,s, respectively, achieving an overall
reduction of 74.1\%.
\textsf{Primitive CP} solves 19 fewer instances than COLIBRI
and has a higher PAR-2 (9.25\,s versus 9.21\,s).
With Taylor model-based contraction enabled, the configuration
already outperforms COLIBRI in both the number of solved
instances and PAR-2.
With all three components enabled, full \toolname solves 101
more instances than COLIBRI and reduces PAR-2 from 9.21\,s
to 2.40\,s.

\parahead{Root-Unresolved Instances.}
All increases in the number of solved instances come from
the root-unresolved subset.
Taylor model-based contraction increases the numbers of
satisfiable and unsatisfiable instances solved by 18 and 43,
respectively, demonstrating
its effectiveness in strengthening constraint propagation.
Joint conflict detection solves 
20 additional unsatisfiable
and 8 additional satisfiable instances 
by detecting conflicts
across constraints and pruning unsatisfiable branches.
Taylor model-guided search primarily accelerates model finding,
solving 25 additional satisfiable and 6 additional unsatisfiable
instances.
Overall, full \toolname solves 475 of the 516
instances and reduces PAR-2 by 74.2\% compared
with \textsf{Primitive CP}.
These results demonstrate the complementary contributions
of the three components to domain contraction,
conflict detection, and search guidance.

\subsection{Discussion and Limitations}
\label{sec:discussion-and-limitations}

\parahead{Benchmark Conversion.}
Formula transformations may alter satisfiability if
applied outside their valid conditions.
Accordingly, when constructing All-Program,
Subset-SMTLIB, and Subset-Program, we apply only
satisfiability-preserving transformations and exclude
instances that cannot be converted under these rules.
Thus, all retained instances are equisatisfiable
with their original formulas.

\parahead{Result Trustworthiness.}
Although the soundness of relational reasoning is established
theoretically, implementation errors remain possible.
We validate every SAT model produced by \toolname against the
input formula and cross-check its UNSAT results against complete
solvers, including Bitwuzla, cvc5, and Z3.
No conflicts involving \toolname{} were observed in these cross-checks.
However, cross-checking does not produce independently checkable
UNSAT certificates; adding proof logging for UNSAT derivations
remains an important direction for future work.

\parahead{Limitations.}
The current rounding-aware Taylor model construction covers
addition, subtraction, multiplication, division, and unary
negation over finite floating-point domains.
Constraints involving other floating-point operations (such as
\texttt{fp.fma}, \texttt{fp.sqrt}, or \texttt{fp.rem}), domains
containing infinities or NaN, or operations whose pre-rounding
enclosures may overflow fall back to primitive CP propagation
and branching until splitting restores applicability.
Moreover, \toolname currently targets pure \texttt{QF\_FP}
formulas and does not natively handle general mixed
bit-vector and floating-point constraints (\texttt{QF\_BVFP}).
Finally, on wide domains or strongly nonlinear constraints,
first-order truncation remainders can become coarse and exact
rational arithmetic introduces per-node overhead, which
contributes to the 41 remaining timeouts on All-Program.

\section{Related Work}
\label{sec:related-work}

\parahead{Floating-Point Solving via Constraint Programming and Interval Reasoning.}
Floating-point CP combines sound propagation over
floating-point domains with systematic search,
providing another approach to complete floating-point
solving~\cite{michel2001solving,marre2010improving,marre2017real}.
Early work developed dedicated projection functions
for floating-point operations, while subsequent work
improved domain representations and search strategies~\cite{marre2017real,zitoun2017search}.
Related interval-based approaches integrate abstract conflict-driven
clause learning (ACDCL)~\cite{brain2014deciding} or interval constraint
propagation (ICP)~\cite{scheibler2016accurate} into SMT solving.
FPLP~\cite{belaid2012boosting} and
COLIBRI~\cite{marre2017real} strengthen floating-point
CP using safe linear relaxations.
FPLP constructs linear relaxations of floating-point
operations and uses mixed-integer linear programming
to contract variable domains, but does not retain
the derived relations for subsequent search.
COLIBRI combines difference constraints with
linearization and a rational simplex method to strengthen
propagation. Its Difference-Bound Matrix (DBM) representation
is restricted to difference constraints, and it does not
exploit the retained relational information to guide search.
In contrast, \toolname constructs rounding-aware
Taylor models of comparison residuals
over the original variables.
The retained first-order terms capture
dependencies, while interval remainders soundly
enclose nonlinear contributions and rounding errors.
The resulting representation is
exploited for domain contraction, joint conflict
detection, and search guidance.

\parahead{Floating-Point Solving via Bit-Blasting.}
Bit-blasting is a mainstream approach to complete
floating-point constraint solving.
SMT solvers such as Z3, MathSAT5, cvc5, and
Bitwuzla~\cite{de2008z3,cimatti2013mathsat5,barbosa2022cvc5,niemetz2023bitwuzla}
commonly translate floating-point constraints into
bit-vector formulas and apply bit-blasting for
bit-precise reasoning~\cite{brain2015automatable,brain2019building}.
The effectiveness of this approach is demonstrated
by the strong performance of Bitwuzla and cvc5 in
SMT-COMP 2026.
However, the resulting encodings can be large and
complex~\cite{brain2019building}.
In contrast, \toolname performs propagation and search
directly over floating-point domains, exploiting
numerical relationships among variables to prune
infeasible regions while preserving soundness
and completeness.

\parahead{Floating-Point Solving via Optimization and Fuzzing.}
Incomplete solvers such as XSat~\cite{fu2016xsat},
goSAT~\cite{khadra2017gosat}, JFS~\cite{liew2019just},
Grater~\cite{chen2025solving},
StageSAT~\cite{zhang2026scalable}, and
QSF~\cite{yang2025qsf} employ optimization or fuzzing
for floating-point constraint solving.
These methods primarily focus on solving satisfiable
instances and lack completeness guarantees.
Moreover, when satisfiability is assessed using
approximate objectives or numerical tolerances,
solutions may fail to satisfy the
input formula~\cite{chen2025graterartifact}.
In contrast, \toolname combines numerical guidance
with systematic floating-point CP search to solve
both satisfiable and unsatisfiable instances.
Numerical guidance improves search efficiency while
preserving the soundness and completeness of the
underlying CP procedure.

\parahead{Taylor Models and Relational Numerical Reasoning.}
Taylor models represent variable relations through polynomial
approximations with interval remainders~\cite{makino2003taylor}.
Validated implementations such as COSY account for
floating-point rounding when evaluating real-valued Taylor
models on a computer~\cite{revol2005taylor}, whereas \toolname
models the IEEE~754 semantics of floating-point expressions
themselves at each rounded operation.
X-Newton~\cite{araya2012contractor} contracts domains of nonlinear real
constraints using linear programming over convex polyhedral relaxations
derived from interval Taylor forms.
FPTaylor~\cite{solovyev2018rigorous} bounds roundoff errors by expanding
expressions in rounding-error variables; Miné~\cite{mine2004relational}
uses linear forms with interval coefficients and Rivera et al.~\cite{rivera2024floating}
develop a floating-point TVPI abstract domain for floating-point static
analysis.
\toolname targets floating-point constraint solving, retaining first-order
dependencies among the original variables in rounding-aware Taylor models
whose remainders enclose nonlinear contributions and rounding effects
at each operation to support complete floating-point CP.
\section{Conclusion}
\label{sec:conclusion}

We presented \toolname, a floating-point CP solver
that exploits rounding-aware Taylor models
to strengthen domain contraction, detect conflicts
across constraints, and guide search while preserving
soundness and completeness.
Extensive experiments on SMT-LIB and program-derived
benchmarks demonstrate substantial improvements over
complete and incomplete solvers, with ablation results
confirming the effectiveness of relational reasoning
and search techniques.
Future work includes independently checkable proofs
and extensions to mixed floating-point and bit-vector
constraints.

\FloatBarrier
\bibliographystyle{ACM-Reference-Format}
\bibliography{references}

\clearpage
\appendix
\numberwithin{equation}{section}
\renewcommand{\theequation}{\thesection\arabic{equation}}
\raggedbottom
\renewcommand{\topfraction}{0.90}
\renewcommand{\bottomfraction}{0.85}
\renewcommand{\textfraction}{0.08}
\renewcommand{\floatpagefraction}{0.75}
\setcounter{topnumber}{3}
\setcounter{bottomnumber}{3}
\setcounter{totalnumber}{5}
\setlength{\intextsep}{8pt plus 2pt minus 2pt}
\setlength{\textfloatsep}{10pt plus 2pt minus 2pt}
\setlength{\floatsep}{10pt plus 2pt minus 2pt}
\makeatletter
\setlength{\@fptop}{0pt}
\setlength{\@fpsep}{12pt plus 2pt minus 2pt}
\setlength{\@fpbot}{0pt plus 1fil}
\makeatother

\section*{Appendices}

\Cref{sec:app-motivation-enclosure-derivations} derives the
three rounding-aware Taylor models used in the motivating example.
\Cref{sec:app-soundness-completeness} establishes the soundness
of the IEEE~754 rounding bounds, the resulting
rounding-aware Taylor models for expressions and constraint residuals,
Taylor model-based contraction, and joint conflict detection.
It also establishes the termination, correctness, and
completeness of the integrated finite-domain
\textsc{Search} procedure presented in \Cref{alg:search}.
\Cref{sec:app-supplementary-experiments} provides
a more detailed description of the experimental setup
and reports additional results for RQ1 and RQ2.

\section{Construction of the Motivating Taylor Models}
\label{sec:app-motivation-enclosure-derivations}

This section presents the derivation of the rounding-aware Taylor models
$T_1$, $T_2$, and $T_3$ used in
\Cref{sec:motivation-and-overview}, together with their
accumulated rounding bounds.
Each operation in the original expressions is evaluated
in FP64 under RNE.
The models are derived using the compositional
and rounding rules in
\Cref{sec:rounding-aware-relational-taylor-enclosures}.
All interval endpoints and first-order coefficients are
represented as exact rational values.

\parahead{Local and accumulated rounding bounds.}
For each arithmetic node $S=A\odot B$, where
$\odot\in\{\oplus,\ominus,\otimes,\oslash\}$,
let $r_S$ bound the rounding error introduced by the operation
at $S$, and let $u_S$ bound the accumulated rounding error,
including both $r_S$ and the errors propagated from its operands.

To compute $r_S$, we first construct the real
model $T_S^{\mathrm{real}}=P_S+E_S^{\mathrm{real}}$.
Let $V:=\mathcal I(T_S^{\mathrm{real}})$.
Under RNE, the local rounding bound and the resulting
floating-point model are given by
\begin{equation}
\label{eq:app-motivation-node-rounding}
\begin{aligned}
M_S&:=\max_{v\in V}|v|,
& r_S&:=\frac12u_{\mathrm{FP64}}\!(V),
& \mathcal R_S&:=[-r_S,r_S],\\
T_S^{\mathrm{fp}}&:=P_S+E_S,
& E_S&:=E_S^{\mathrm{real}}+\mathcal R_S.
\end{aligned}
\end{equation}
Here, $V$ is the interval
evaluation of the real model, and $M_S$ is its
maximum absolute value.
The function $u_{\mathrm{FP64}}$ gives an upper bound
on the ULP over this interval.
Under RNE, the local rounding error is bounded by
$r_S$, which defines the symmetric rounding interval
$\mathcal R_S$.
Adding $\mathcal R_S$ to the real remainder
$E_S^{\mathrm{real}}$ gives the complete remainder
$E_S$, which accounts for both nonlinear contributions
and rounding errors.
The resulting floating-point model is
$T_S^{\mathrm{fp}}=P_S+E_S$.

For all arithmetic nodes considered below, $M_S>0$,
and the FP64 rounding bound is
\[
    r_S=2^{\max(\lfloor\log_2 M_S\rfloor,-1022)-53}.
\]

For each arithmetic node, we first construct its
Taylor model over real arithmetic.
We then compute the local and accumulated rounding bounds
to obtain the corresponding rounding-aware Taylor model.

\tikzset{apptaylornumber/.style={circle,draw=black!55,fill=white,
    line width=0.45pt,inner sep=0pt,minimum size=3.1mm,
    font=\scriptsize\sffamily\bfseries}}
\newcommand{\appEnclosureNode}[1]{%
    \tikz[baseline=-0.6ex]{\node[apptaylornumber]{#1};}}

\subsection{Constructing \texorpdfstring{$T_1$}{T1} on the Initial Box \texorpdfstring{$B_0$}{B0}}
\label{sec:app-motivation-initial-enclosure}

On $B_0=[0,1]\times[1,2]$, we construct the model
for $C_1$ in \Cref{eq:motivation-single-constraint}.
We introduce the following intermediate nodes:
\[
\begin{aligned}
a&=4\otimes x, & b&=10\otimes y, & t&=y\otimes y, & c&=4\otimes t,\\
p&=a\oplus b, & q&=p\ominus c, & h&=q\ominus7.
\end{aligned}
\]
The final node $h$ defines the residual
\[
    C_1:\quad H_1(x,y)=\operatorname{rat}(h)\leq0.
\]
We derive $T_1$ by first constructing the variable
models and then applying the model construction
rules to each arithmetic node.
\Cref{tab:app-initial-enclosure-bounds} summarizes the
resulting rounding-aware Taylor models and their local
and accumulated rounding bounds.

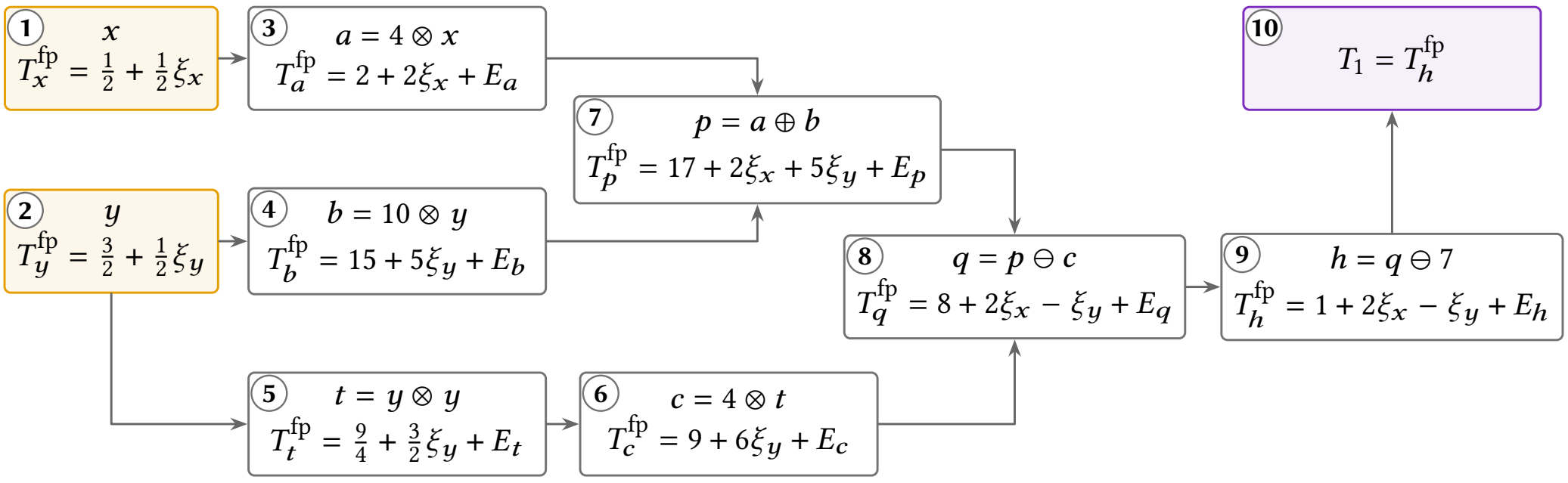
\begin{figure}[tbp]
    \centering
    \definecolor{apptaylorinput}{HTML}{E69F00}
    \definecolor{apptayloroutput}{HTML}{7B2CBF}
    \begin{tikzpicture}[
        line cap=round,
        line join=round,
        every node/.style={font=\footnotesize},
        enclosure/.style={draw=black!55,line width=0.55pt,
            rounded corners=1.5pt,fill=white,align=center,
            inner sep=3pt,minimum width=2.6cm,minimum height=0.9cm},
        input/.style={enclosure,draw=apptaylorinput,
            fill=apptaylorinput!8,minimum width=1.8cm},
        output/.style={enclosure,draw=apptayloroutput,
            fill=apptayloroutput!7},
        dependency/.style={draw=black!60,line width=0.55pt,
            -{Stealth[length=1.5mm,width=1.1mm]}}
    ]
        \node[input] (x) at (0,1.6)
            {$x$\\$T_x^{\mathrm{fp}}=\frac12+\frac12\xi_x$};
        \node[input] (y) at (0,0)
            {$y$\\$T_y^{\mathrm{fp}}=\frac32+\frac12\xi_y$};
        \node[enclosure] (a) at (2.5,1.6)
            {$a=4\otimes x$\\$T_a^{\mathrm{fp}}=2+2\xi_x+E_a$};
        \node[enclosure] (b) at (2.5,0)
            {$b=10\otimes y$\\$T_b^{\mathrm{fp}}=15+5\xi_y+E_b$};
        \node[enclosure] (t) at (2.5,-1.6)
            {$t=y\otimes y$\\$T_t^{\mathrm{fp}}=\frac94+\frac32\xi_y+E_t$};
        \node[enclosure] (c) at (5.4,-1.6)
            {$c=4\otimes t$\\$T_c^{\mathrm{fp}}=9+6\xi_y+E_c$};
        \node[enclosure] (p) at (5.65,0.8)
            {$p=a\oplus b$\\$T_p^{\mathrm{fp}}=17+2\xi_x+5\xi_y+E_p$};
        \node[enclosure] (q) at (7.9,-0.4)
            {$q=p\ominus c$\\$T_q^{\mathrm{fp}}=8+2\xi_x-\xi_y+E_q$};
        \node[enclosure] (h) at (11.2,-0.4)
            {$h=q\ominus7$\\$T_h^{\mathrm{fp}}=1+2\xi_x-\xi_y+E_h$};
        \node[output] (result) at (11.2,1.6)
            {$T_1=T_h^{\mathrm{fp}}$};

        \foreach \nodename/\nodeid in
            {x/1,y/2,a/3,b/4,t/5,c/6,p/7,q/8,h/9,result/10}
            \node[apptaylornumber] at
                ([xshift=1.9mm,yshift=-1.9mm]\nodename.north west)
                {\nodeid};

        \draw[dependency] (x.east) -- (a.west);
        \draw[dependency] (y.east) -- (b.west);
        \draw[dependency] (y.south) |- (t.west);
        \draw[dependency] (a.east) -| (p.north);
        \draw[dependency] (b.east) -| (p.south);
        \draw[dependency] (t.east) -- (c.west);
        \draw[dependency] (p.east) -| (q.north);
        \draw[dependency] (c.east) -| (q.south);
        \draw[dependency] (q.east) -- (h.west);
        \draw[dependency] (h.north) -- (result.south);

    \end{tikzpicture}
    \caption{Compositional construction of $T_1$ on $B_0$.}
    \Description{A forward dependency graph constructing Taylor model T1.
    Orange boxes mark variable inputs, purple marks the final model, and
    arrows connect operand models to operation models. The shared y model
    feeds both the linear and square branches, preserving their dependence
    as the branches combine. Operation boxes show Taylor models with remainders.}
    \label{fig:app-taylor-construction-network}
\end{figure}

\parahead{\appEnclosureNode{1}, \appEnclosureNode{2} Constructing $T_x^{\mathrm{fp}}$ and $T_y^{\mathrm{fp}}$.}
We construct the rounding-aware Taylor models of the variables $x$ and $y$,
using normalized symbolic variables $\xi_x$ and $\xi_y$.
These models are first-order and introduce no rounding,
so their initial remainders are zero:
\[
\begin{aligned}
T_x^{\mathrm{fp}}&=\frac12+\frac12\xi_x+E_x,
& E_x&=[0,0],\\
T_y^{\mathrm{fp}}&=\frac32+\frac12\xi_y+E_y,
& E_y&=[0,0],
\qquad (\xi_x,\xi_y)^{\mathsf T}\in[-1,1]^2.
\end{aligned}
\]
Their accumulated rounding bounds are $u_x=u_y=0$.
\Cref{fig:app-taylor-construction-network} illustrates the
order of model construction.
At each arithmetic node, the operand models are
combined according to the corresponding construction rule,
and the local rounding bound is incorporated to obtain
the floating-point model.

\parahead{\appEnclosureNode{3}, \appEnclosureNode{4} Constructing $T_a^{\mathrm{fp}}$ and $T_b^{\mathrm{fp}}$.}

Both operations are linear, and their operands have
zero remainders. Thus, their real models
introduce no additional remainders:
\[
\begin{aligned}
T_a^{\mathrm{real}}&=2+2\xi_x,
& E_a^{\mathrm{real}}&=[0,0],
& r_a&=2^{-51},\\
T_b^{\mathrm{real}}&=15+5\xi_y,
& E_b^{\mathrm{real}}&=[0,0],
& r_b&=2^{-49}.
\end{aligned}
\]
The complete remainders are the local rounding intervals,
and the accumulated rounding bounds equal the local bounds.
Therefore,
\[
\begin{aligned}
T_a^{\mathrm{fp}}&=2+2\xi_x+E_a,
& E_a&=[-2^{-51},2^{-51}],
& u_a&=r_a=2^{-51},\\
T_b^{\mathrm{fp}}&=15+5\xi_y+E_b,
& E_b&=[-2^{-49},2^{-49}],
& u_b&=r_b=2^{-49}.
\end{aligned}
\]

\parahead{\appEnclosureNode{5} Constructing $T_t^{\mathrm{fp}}$.}
Expanding the square of $T_y^{\mathrm{fp}}$ gives
\[
    \left(T_y^{\mathrm{fp}}\right)^2
    =\frac94+\frac32\xi_y+\frac14\xi_y^2.
\]
Bounding the quadratic term using $\xi_y^2\in[0,1]$
yields the real model and local rounding bound
\[
\begin{aligned}
T_t^{\mathrm{real}}&=\frac94+\frac32\xi_y+E_t^{\mathrm{real}},
& E_t^{\mathrm{real}}&=[0,\frac14],
& r_t&=2^{-51}.
\end{aligned}
\]
Adding the local rounding bound gives the complete
remainder and the resulting floating-point model
\[
\begin{aligned}
\mathcal R_t&=[-2^{-51},2^{-51}],
& u_t&=r_t=2^{-51},\\
T_t^{\mathrm{fp}}&=\frac94+\frac32\xi_y+E_t,
& E_t&=[-2^{-51},\frac14+2^{-51}].
\end{aligned}
\]

\parahead{\appEnclosureNode{6} Constructing $T_c^{\mathrm{fp}}$.}
Multiplying $T_t^{\mathrm{fp}}$ by four gives the real
model and local rounding bound
\[
\begin{aligned}
T_c^{\mathrm{real}}&=9+6\xi_y+E_c^{\mathrm{real}},
& E_c^{\mathrm{real}}&=4E_t
    =[-2^{-49},1+2^{-49}],
& r_c&=2^{-49}.
\end{aligned}
\]
Adding the local rounding bound gives the complete
remainder and the resulting floating-point model
\[
\begin{aligned}
\mathcal R_c&=[-2^{-49},2^{-49}],
& u_c&=4u_t+r_c=2^{-48},\\
T_c^{\mathrm{fp}}&=9+6\xi_y+E_c,
& E_c&=[-2^{-48},1+2^{-48}].
\end{aligned}
\]
The factor four scales the rounding errors accumulated
at $t$, while $r_c$ bounds the local rounding error.

\parahead{\appEnclosureNode{7} Constructing $T_p^{\mathrm{fp}}$.}
Adding $T_a^{\mathrm{fp}}$ and $T_b^{\mathrm{fp}}$ gives the real
model and local rounding bound
\[
\begin{aligned}
T_p^{\mathrm{real}}&=17+2\xi_x+5\xi_y+E_p^{\mathrm{real}},
& E_p^{\mathrm{real}}&=E_a+E_b
    =[-5\cdot2^{-51},5\cdot2^{-51}],
& r_p&=2^{-49}.
\end{aligned}
\]
Adding the local rounding bound gives the complete
remainder and the resulting floating-point model
\[
\begin{aligned}
\mathcal R_p&=[-2^{-49},2^{-49}],
& u_p&=u_a+u_b+r_p=9\cdot2^{-51},\\
T_p^{\mathrm{fp}}&=17+2\xi_x+5\xi_y+E_p,
& E_p&=[-9\cdot2^{-51},9\cdot2^{-51}].
\end{aligned}
\]

\parahead{\appEnclosureNode{8} Constructing $T_q^{\mathrm{fp}}$.}
Subtracting $T_c^{\mathrm{fp}}$ from $T_p^{\mathrm{fp}}$
gives the real model and local rounding bound
\[
\begin{aligned}
T_q^{\mathrm{real}}&=8+2\xi_x-\xi_y+E_q^{\mathrm{real}},
& E_q^{\mathrm{real}}&=E_p-E_c
    =[-1-17\cdot2^{-51},17\cdot2^{-51}],
& r_q&=2^{-50}.
\end{aligned}
\]
Adding the local rounding bound gives the complete
remainder and the resulting floating-point model
\[
\begin{aligned}
\mathcal R_q&=[-2^{-50},2^{-50}],
& u_q&=u_p+u_c+r_q=19\cdot2^{-51},\\
T_q^{\mathrm{fp}}&=8+2\xi_x-\xi_y+E_q,
& E_q&=[-1-19\cdot2^{-51},19\cdot2^{-51}].
\end{aligned}
\]

\parahead{\appEnclosureNode{9} Constructing $T_h^{\mathrm{fp}}$.}
Subtracting the exact constant seven from $T_q^{\mathrm{fp}}$
gives the real model and local rounding bound
\[
\begin{aligned}
T_h^{\mathrm{real}}&=1+2\xi_x-\xi_y+E_h^{\mathrm{real}},
& E_h^{\mathrm{real}}&=E_q
    =[-1-19\cdot2^{-51},19\cdot2^{-51}],
& r_h&=2^{-51}.
\end{aligned}
\]
Adding the local rounding bound gives the complete
remainder and the resulting floating-point model
\[
\begin{aligned}
\mathcal R_h&=[-2^{-51},2^{-51}],
& u_h&=u_q+r_h=20\cdot2^{-51},\\
T_h^{\mathrm{fp}}&=1+2\xi_x-\xi_y+E_h,
& E_h&=[-1-20\cdot2^{-51},20\cdot2^{-51}].
\end{aligned}
\]
The accumulated rounding bound at the final arithmetic
node is
\[
    u:=u_h=20\cdot2^{-51}=5\cdot2^{-49}.
\]
Hence, the accumulated rounding error $\varepsilon_1$
in \Cref{sec:motivation-relational-taylor-contraction}
satisfies $\varepsilon_1\in[-u,u]$.

Therefore, the residual at \appEnclosureNode{10}
has the same model, giving
\begin{equation}
\label{eq:app-motivation-initial-enclosure}
\begin{aligned}
T_1=T_h^{\mathrm{fp}}&=1+2\xi_x-\xi_y+E_1,
& E_1&=[-1-u,u].
\end{aligned}
\end{equation}
This agrees with \Cref{eq:motivation-taylor-enclosure}.

\begin{table}[tbp]
    \centering
    \caption{Rounding-aware Taylor models and rounding bounds for constructing $T_1$ on $B_0$.}
    \label{tab:app-initial-enclosure-bounds}
    \normalsize
    \setlength{\tabcolsep}{6pt}
    \renewcommand{\arraystretch}{1.18}
    \begin{tabular*}{\textwidth}{@{\extracolsep{\fill}}llcc@{}}
        \toprule
        $S$ & $T_S^{\mathrm{fp}}$ & $r_S$ & $u_S$\\
        \midrule
        \multicolumn{4}{@{}l}{\textit{Inputs on $B_0$}}\\
        $x$ & $T_x^{\mathrm{fp}}=\frac12+\frac12\xi_x+[0,0]$ & $0$ & $0$\\
        \addlinespace[2pt]
        $y$ & $T_y^{\mathrm{fp}}=\frac32+\frac12\xi_y+[0,0]$ & $0$ & $0$\\
        \midrule
        \multicolumn{4}{@{}l}{\textit{Constructing $T_1$ on $B_0$}}\\
        $a=4\otimes x$ & $T_a^{\mathrm{fp}}=2+2\xi_x+[-u_S,u_S]$ & $2^{-51}$ & $2^{-51}$\\
        \addlinespace[2pt]
        $b=10\otimes y$ & $T_b^{\mathrm{fp}}=15+5\xi_y+[-u_S,u_S]$ & $2^{-49}$ & $2^{-49}$\\
        \addlinespace[2pt]
        $t=y\otimes y$ & $T_t^{\mathrm{fp}}=\frac94+\frac32\xi_y+[-u_S,\frac14+u_S]$ & $2^{-51}$ & $2^{-51}$\\
        \addlinespace[2pt]
        $c=4\otimes t$ & $T_c^{\mathrm{fp}}=9+6\xi_y+[-u_S,1+u_S]$ & $2^{-49}$ & $2^{-48}$\\
        \addlinespace[2pt]
        $p=a\oplus b$ & $T_p^{\mathrm{fp}}=17+2\xi_x+5\xi_y+[-u_S,u_S]$ & $2^{-49}$ & $9\cdot2^{-51}$\\
        \addlinespace[2pt]
        $q=p\ominus c$ & $T_q^{\mathrm{fp}}=8+2\xi_x-\xi_y+[-1-u_S,u_S]$ & $2^{-50}$ & $19\cdot2^{-51}$\\
        \addlinespace[2pt]
        $h=q\ominus7$ & $T_h^{\mathrm{fp}}=1+2\xi_x-\xi_y+[-1-u_S,u_S]$ & $2^{-51}$ & $20\cdot2^{-51}$\\
        \addlinespace[2pt]
        $H_1=\operatorname{rat}(h)$ & $T_1=1+2\xi_x-\xi_y+[-1-u,u]$ & $0$ & $5\cdot2^{-49}$\\
        \bottomrule
    \end{tabular*}
\end{table}

\subsection{Reconstructing \texorpdfstring{$T_1$}{T1} on the Contracted Box \texorpdfstring{$B_{\mathrm T}$}{BT}}
\label{sec:app-motivation-contracted-enclosure}

After the contraction in
\Cref{sec:motivation-relational-taylor-contraction},
the variable domains become
$B_{\mathrm T}=[0,\bar x]\times[1,2]$.
We express the variables using normalized symbolic variables as
\[
    x=\frac{\bar x}{2}(1+\xi_x),\qquad
    y=\frac32+\frac12\xi_y,
    \qquad (\xi_x,\xi_y)^{\mathsf T}\in[-1,1]^2.
\]
Since the domain of $y$ remains unchanged, the
models and rounding bounds of nodes $b$, $t$,
and $c$ remain as derived in
\Cref{sec:app-motivation-initial-enclosure}.
We therefore reconstruct the models at nodes
$a$, $p$, $q$, and $h$.
\Cref{tab:app-contracted-enclosure-bounds} summarizes
the models of variables and arithmetic nodes used
to construct $T_1$ on the contracted
box $B_{\mathrm T}$.

Let $s:=4\bar x\xi_x-2\xi_y$.
We write $u_{h_1}:=u_h$ for the accumulated rounding
bound at the final node $h$ recomputed on $B_{\mathrm T}$.
Bounding the quadratic term by
$-\xi_y^2\in[-1,0]$ and using the recomputed
accumulated rounding bound
$u_{h_1}=19\cdot2^{-51}$ gives
\[
    T_1=T_{h}^{\mathrm{fp}}=2\bar x-1+\frac{s}{2}+E_1,
    \qquad E_1=[-1-u_{h_1},u_{h_1}].
\]

\begin{table}[htbp]
    \centering
    \caption{Rounding-aware Taylor models and rounding bounds for reconstructing $T_1$ on $B_{\mathrm T}$.}
    \label{tab:app-contracted-enclosure-bounds}
    \normalsize
    \setlength{\tabcolsep}{6pt}
    \renewcommand{\arraystretch}{1.18}
    \begin{tabular*}{\textwidth}{@{\extracolsep{\fill}}llcc@{}}
        \toprule
        $S$ & $T_S^{\mathrm{fp}}$ & $r_S$ & $u_S$\\
        \midrule
        \multicolumn{4}{@{}l}{\textit{Inputs on $B_{\mathrm T}$}}\\
        $x$ & $T_x^{\mathrm{fp}}=\frac{\bar x}{2}(1+\xi_x)+[0,0]$ & $0$ & $0$\\
        \addlinespace[2pt]
        $y$ & $T_y^{\mathrm{fp}}=\frac32+\frac12\xi_y+[0,0]$ & $0$ & $0$\\
        \midrule
        \multicolumn{4}{@{}l}{\textit{Reconstructing $T_1$ on $B_{\mathrm T}$}}\\
        $a=4\otimes x$ & $T_a^{\mathrm{fp}}=2\bar x(1+\xi_x)+[-u_S,u_S]$ & $2^{-52}$ & $2^{-52}$\\
        \addlinespace[2pt]
        $b=10\otimes y$ & $T_b^{\mathrm{fp}}=15+5\xi_y+[-u_S,u_S]$ & $2^{-49}$ & $2^{-49}$\\
        \addlinespace[2pt]
        $t=y\otimes y$ & $T_t^{\mathrm{fp}}=\frac94+\frac32\xi_y+[-u_S,\frac14+u_S]$ & $2^{-51}$ & $2^{-51}$\\
        \addlinespace[2pt]
        $c=4\otimes t$ & $T_c^{\mathrm{fp}}=9+6\xi_y+[-u_S,1+u_S]$ & $2^{-49}$ & $2^{-48}$\\
        \addlinespace[2pt]
        $p=a\oplus b$ & $T_p^{\mathrm{fp}}=15+2\bar x(1+\xi_x)+5\xi_y+[-u_S,u_S]$ & $2^{-49}$ & $17\cdot2^{-52}$\\
        \addlinespace[2pt]
        $q=p\ominus c$ & $T_q^{\mathrm{fp}}=6+2\bar x+\frac{s}{2}+[-1-u_S,u_S]$ & $2^{-50}$ & $37\cdot2^{-52}$\\
        \addlinespace[2pt]
        $h=q\ominus7$ & $T_h^{\mathrm{fp}}=2\bar x-1+\frac{s}{2}+[-1-u_S,u_S]$ & $2^{-52}$ & $19\cdot2^{-51}$\\
        \addlinespace[2pt]
        $H_1=\operatorname{rat}(h)$ & $T_1=2\bar x-1+\frac{s}{2}+[-1-u_{h_1},u_{h_1}]$ & $0$ & $19\cdot2^{-51}$\\
        \bottomrule
    \end{tabular*}
\end{table}

\subsection{Constructing \texorpdfstring{$T_2$}{T2} and \texorpdfstring{$T_3$}{T3} on the Contracted Box \texorpdfstring{$B_{\mathrm T}\times[0,1]$}{BT x [0,1]}}
\label{sec:app-motivation-affine-enclosures}

The example in \Cref{sec:motivation-joint-conflict-detection}
introduces an FP64 variable $z\in[0,1]$ and the constraints
$C_2$ and $C_3$ in \Cref{eq:motivation-constraint-system}.
On $B_{\mathrm T}\times[0,1]$, we reuse the variable
models for $x$ and $y$ and construct
\[
    T_z^{\mathrm{fp}}=\frac12+\frac12\xi_z+E_z,
    \qquad E_z=[0,0],\quad \xi_z\in[-1,1].
\]
\Cref{tab:app-affine-enclosure-bounds} summarizes
the corresponding models and rounding bounds.

\begin{table}[htbp]
    \centering
    \caption{Rounding-aware Taylor models and rounding bounds for constructing $T_2$ and $T_3$ on $B_{\mathrm T}\times[0,1]$.}
    \label{tab:app-affine-enclosure-bounds}
    \normalsize
    \setlength{\tabcolsep}{6pt}
    \renewcommand{\arraystretch}{1.18}
    \begin{tabular*}{\textwidth}{@{\extracolsep{\fill}}llcc@{}}
        \toprule
        $S$ & $T_S^{\mathrm{fp}}$ & $r_S$ & $u_S$\\
        \midrule
        \multicolumn{4}{@{}l}{\textit{Inputs on $B_{\mathrm T}\times[0,1]$}}\\
        $x$ & $T_x^{\mathrm{fp}}=\frac{\bar x}{2}(1+\xi_x)+[0,0]$ & $0$ & $0$\\
        \addlinespace[2pt]
        $y$ & $T_y^{\mathrm{fp}}=\frac32+\frac12\xi_y+[0,0]$ & $0$ & $0$\\
        \addlinespace[2pt]
        $z$ & $T_z^{\mathrm{fp}}=\frac12+\frac12\xi_z+[0,0]$ & $0$ & $0$\\
        \midrule
        \multicolumn{4}{@{}l}{\textit{Shared products for $T_2$ and $T_3$}}\\
        $m_y=4\otimes y$ & $T_{m_y}^{\mathrm{fp}}=6+2\xi_y+[-u_S,u_S]$ & $2^{-50}$ & $2^{-50}$\\
        \addlinespace[2pt]
        $m_z=6\otimes z$ & $T_{m_z}^{\mathrm{fp}}=3+3\xi_z+[-u_S,u_S]$ & $2^{-51}$ & $2^{-51}$\\
        \addlinespace[2pt]
        $m_x=8\otimes x$ & $T_{m_x}^{\mathrm{fp}}=4\bar x(1+\xi_x)+[-u_S,u_S]$ & $2^{-51}$ & $2^{-51}$\\
        \midrule
        \multicolumn{4}{@{}l}{\textit{Constructing $T_2$ on $B_{\mathrm T}\times[0,1]$}}\\
        $p_2=m_y\oplus m_z$ & $T_{p_2}^{\mathrm{fp}}=9+2\xi_y+3\xi_z+[-u_S,u_S]$ & $2^{-50}$ & $5\cdot2^{-51}$\\
        \addlinespace[2pt]
        $q_2=p_2\ominus m_x$ & $T_{q_2}^{\mathrm{fp}}=9-4\bar x-s+3\xi_z+[-u_S,u_S]$ & $2^{-50}$ & $2^{-48}$\\
        \addlinespace[2pt]
        $h_2=q_2\ominus4$ & $T_{h_2}^{\mathrm{fp}}=5-4\bar x-s+3\xi_z+[-u_S,u_S]$ & $2^{-50}$ & $5\cdot2^{-50}$\\
        \addlinespace[2pt]
        $H_2=\operatorname{rat}(h_2)$ & $T_2=5-4\bar x-s+3\xi_z+[-u/2,u/2]$ & $0$ & $5\cdot2^{-50}$\\
        \midrule
        \multicolumn{4}{@{}l}{\textit{Constructing $T_3$ on $B_{\mathrm T}\times[0,1]$}}\\
        $p_3=m_y\ominus m_z$ & $T_{p_3}^{\mathrm{fp}}=3+2\xi_y-3\xi_z+[-u_S,u_S]$ & $2^{-50}$ & $5\cdot2^{-51}$\\
        \addlinespace[2pt]
        $q_3=p_3\ominus m_x$ & $T_{q_3}^{\mathrm{fp}}=3-4\bar x-s-3\xi_z+[-u_S,u_S]$ & $2^{-50}$ & $2^{-48}$\\
        \addlinespace[2pt]
        $h_3=q_3\oplus2$ & $T_{h_3}^{\mathrm{fp}}=5-4\bar x-s-3\xi_z+[-u_S,u_S]$ & $2^{-50}$ & $5\cdot2^{-50}$\\
        \addlinespace[2pt]
        $H_3=\operatorname{rat}(h_3)$ & $T_3=5-4\bar x-s-3\xi_z+[-u/2,u/2]$ & $0$ & $5\cdot2^{-50}$\\
        \bottomrule
    \end{tabular*}
\end{table}

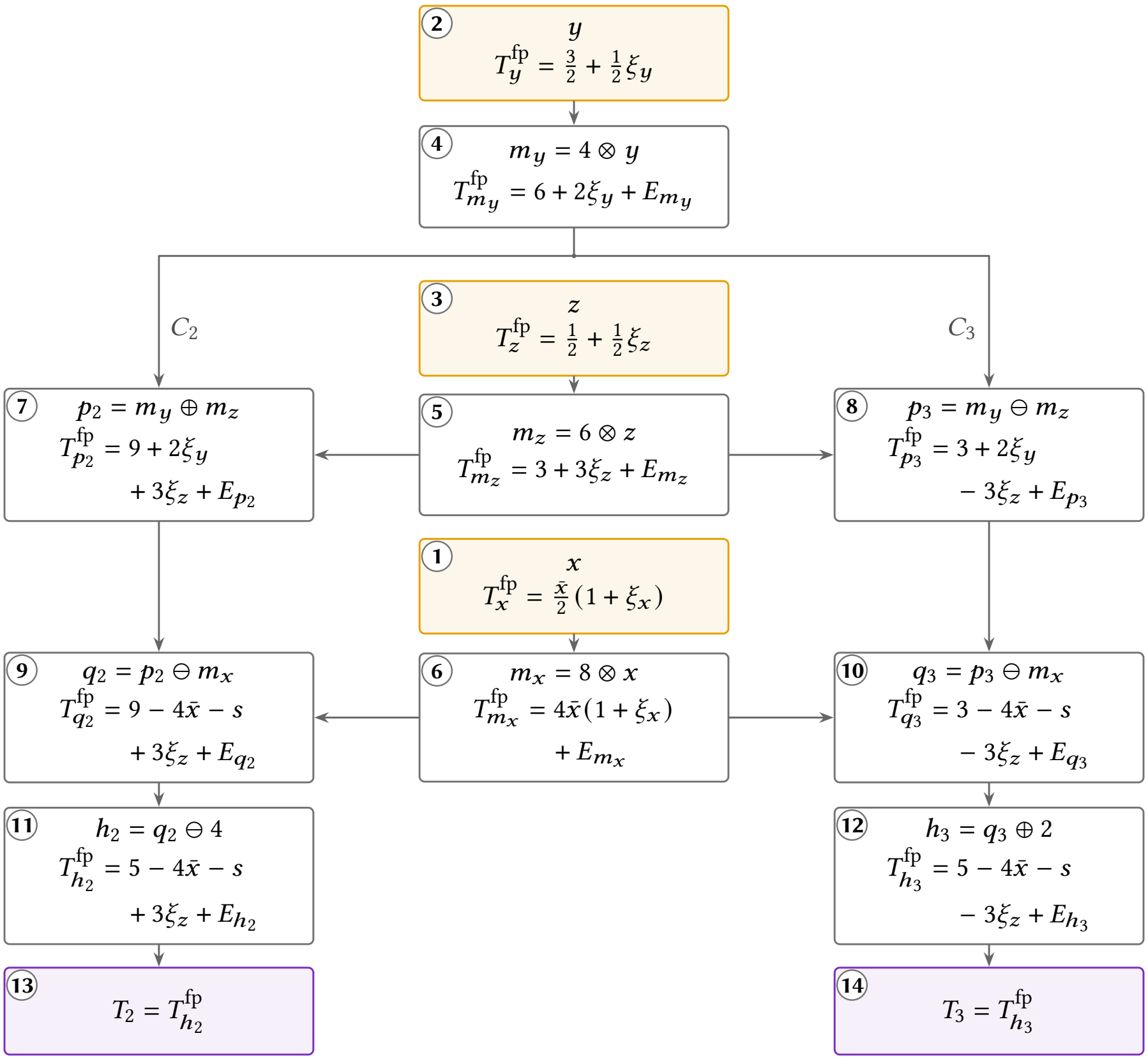
\begin{figure}[htbp]
    \centering
    \definecolor{apptaylorinput}{HTML}{E69F00}
    \definecolor{apptayloroutput}{HTML}{7B2CBF}
    \begin{tikzpicture}[
        line cap=round,
        line join=round,
        every node/.style={font=\footnotesize},
        enclosure/.style={draw=black!55,line width=0.55pt,
            rounded corners=1.5pt,fill=white,align=center,
            inner sep=3pt,minimum width=3.2cm,minimum height=1.25cm},
        input/.style={enclosure,draw=apptaylorinput,
            fill=apptaylorinput!8,minimum height=0.98cm},
        output/.style={enclosure,draw=apptayloroutput,
            fill=apptayloroutput!7,minimum height=0.9cm},
        wire/.style={draw=black!60,line width=0.55pt},
        dependency/.style={wire,-{Stealth[length=1.5mm,width=1.1mm]}}
    ]
        \node[input] (x) at (0,-5.52)
            {$x$\\$T_x^{\mathrm{fp}}=\frac{\bar x}{2}(1+\xi_x)$};
        \node[input] (y) at (0,0)
            {$y$\\$T_y^{\mathrm{fp}}=\frac32+\frac12\xi_y$};
        \node[input] (z) at (0,-2.85)
            {$z$\\$T_z^{\mathrm{fp}}=\frac12+\frac12\xi_z$};
        \node[enclosure,minimum height=1.05cm] (my) at (0,-1.28)
            {$m_y=4\otimes y$\\$T_{m_y}^{\mathrm{fp}}=6+2\xi_y+E_{m_y}$};
        \node[enclosure] (mz) at (0,-4.16)
            {$m_z=6\otimes z$\\$T_{m_z}^{\mathrm{fp}}=3+3\xi_z+E_{m_z}$};
        \node[enclosure] (mx) at (0,-6.88)
            {$m_x=8\otimes x$\\$\begin{aligned}
                T_{m_x}^{\mathrm{fp}}&=4\bar x(1+\xi_x)\\
                &\quad +E_{m_x}
            \end{aligned}$};
        \node[enclosure] (p2) at (-4.3,-4.16)
            {$p_2=m_y\oplus m_z$\\$\begin{aligned}
                T_{p_2}^{\mathrm{fp}}&=9+2\xi_y\\
                &\quad +3\xi_z+E_{p_2}
            \end{aligned}$};
        \node[enclosure] (p3) at (4.3,-4.16)
            {$p_3=m_y\ominus m_z$\\$\begin{aligned}
                T_{p_3}^{\mathrm{fp}}&=3+2\xi_y\\
                &\quad -3\xi_z+E_{p_3}
            \end{aligned}$};
        \node[enclosure] (q2) at (-4.3,-6.88)
            {$q_2=p_2\ominus m_x$\\$\begin{aligned}
                T_{q_2}^{\mathrm{fp}}&=9-4\bar x-s\\
                &\quad +3\xi_z+E_{q_2}
            \end{aligned}$};
        \node[enclosure] (q3) at (4.3,-6.88)
            {$q_3=p_3\ominus m_x$\\$\begin{aligned}
                T_{q_3}^{\mathrm{fp}}&=3-4\bar x-s\\
                &\quad -3\xi_z+E_{q_3}
            \end{aligned}$};
        \node[enclosure] (h2) at (-4.3,-8.52)
            {$h_2=q_2\ominus4$\\$\begin{aligned}
                T_{h_2}^{\mathrm{fp}}&=5-4\bar x-s\\
                &\quad +3\xi_z+E_{h_2}
            \end{aligned}$};
        \node[enclosure] (h3) at (4.3,-8.52)
            {$h_3=q_3\oplus2$\\$\begin{aligned}
                T_{h_3}^{\mathrm{fp}}&=5-4\bar x-s\\
                &\quad -3\xi_z+E_{h_3}
            \end{aligned}$};
        \node[output] (result2) at (-4.3,-9.92)
            {$T_2=T_{h_2}^{\mathrm{fp}}$};
        \node[output] (result3) at (4.3,-9.92)
            {$T_3=T_{h_3}^{\mathrm{fp}}$};

        \foreach \nodename/\nodeid in
            {x/1,y/2,z/3,my/4,mz/5,mx/6,p2/7,p3/8,
             q2/9,q3/10,h2/11,h3/12,result2/13,result3/14}
            \node[apptaylornumber] at
                ([xshift=1.9mm,yshift=-1.9mm]\nodename.north west)
                {\nodeid};

        \draw[dependency] (y.south) -- (my.north);
        \draw[dependency] (z.south) -- (mz.north);
        \draw[dependency] (x.south) -- (mx.north);

        \coordinate (mybranch) at (0,-2.10);
        \draw[wire] (my.south) -- (mybranch);
        \draw[dependency] (mybranch) -| (p2.north);
        \draw[dependency] (mybranch) -| (p3.north);
        \fill[black!60] (mybranch) circle[radius=0.65pt];
        \node[right,text=black!70] at (-4.3,-2.85) {$C_2$};
        \node[left,text=black!70] at (4.3,-2.85) {$C_3$};
        \draw[dependency] (mz.west) -- (p2.east);
        \draw[dependency] (mz.east) -- (p3.west);
        \draw[dependency] (mx.west) -- (q2.east);
        \draw[dependency] (mx.east) -- (q3.west);

        \draw[dependency] (p2.south) -- (q2.north);
        \draw[dependency] (p3.south) -- (q3.north);
        \draw[dependency] (q2.south) -- (h2.north);
        \draw[dependency] (q3.south) -- (h3.north);
        \draw[dependency] (h2.south) -- (result2.north);
        \draw[dependency] (h3.south) -- (result3.north);
    \end{tikzpicture}
    \caption{Compositional construction of $T_2$ and $T_3$
    on $B_{\mathrm T}\times[0,1]$.}
    \Description{A forward dependency graph constructing Taylor models T2
    and T3 through two constraint branches. Both branches reuse the product
    models derived from x, y, and z. Arrows show dependencies from operands
    to operations; orange boxes mark variable inputs and purple boxes mark
    final models. Operation boxes show the source operations and Taylor models.}
    \label{fig:app-affine-construction-network}
\end{figure}

\Cref{fig:app-affine-construction-network} illustrates
the construction of $T_2$ and $T_3$, including the shared
intermediate nodes $m_y=4\otimes y$, $m_z=6\otimes z$,
and $m_x=8\otimes x$.
The two branches terminate at nodes $h_2$ and $h_3$,
where $H_i(x,y,z)=\operatorname{rat}(h_i)$ for
$i\in\{2,3\}$.
Thus, $T_2=T_{h_2}^{\mathrm{fp}}$ and
$T_3=T_{h_3}^{\mathrm{fp}}$.

Since the expressions for $C_2$ and $C_3$ are first-order,
their real models introduce no nonlinear remainders.
Thus, $E_S=[-u_S,u_S]$.
The accumulated rounding bounds at the final nodes are
$u_{h_2}=u_{h_3}=5\cdot2^{-50}=u/2$.
The rational interpretation of the final floating-point
results introduces no additional rounding.
Together with the reconstructed model $T_1$, we obtain
\begin{equation}
\label{eq:app-motivation-contracted-enclosures}
\begin{aligned}
T_1&=2\bar x-1+\frac{s}{2}+E_1,
& E_1&=[-1-u_{h_1},u_{h_1}],\\
T_2&=5-4\bar x-s+3\xi_z+E_2,
& E_2&=[-u/2,u/2],\\
T_3&=5-4\bar x-s-3\xi_z+E_3,
& E_3&=[-u/2,u/2].
\end{aligned}
\end{equation}
Taking the lower endpoints of these remainders
recovers the relaxed linear constraints in
\Cref{eq:motivation-affine-conditions}.

\FloatBarrier

\section{Soundness and Completeness}
\label{sec:app-soundness-completeness}

We first prove the soundness of the IEEE~754 rounding
bounds and the resulting rounding-aware Taylor models
for floating-point expressions, and derive the corresponding
guarantee for constraint residuals.
We then show that Taylor model-based contraction preserves
every satisfying assignment and that joint conflict
detection rejects only unsatisfiable states.
Finally, we establish the termination, correctness, and
completeness of the
\textsc{Search} procedure presented in \Cref{alg:search}.
For deductions during search, each selected numerical constraint is
expressed in the polarity
implied by its fixed Boolean truth value,
as described in \Cref{sec:overall-solving-procedure}.

\subsection{Rounding Error Bound Soundness}
\label{sec:app-rounding-bound-soundness}

Let $F$ be the target IEEE~754 floating-point format.
Let $T^{\mathrm{real}}$ be the Taylor model enclosing the
exact real result of the current binary operation
applied to its already rounded operands.
Its interval evaluation $V:=\mathcal{I}(T^{\mathrm{real}})=[v_l,v_u]$
therefore encloses the result before rounding to $F$.
Let $u:=u_F(V)$ be the ULP bound defined in
\Cref{eq:taylor-ulp-bound}.

\begin{lemma}[Soundness of the rounding error bound]
\label{lem:app-rounding-bound-soundness}
Let $f_{\max}$ denote the largest finite magnitude
representable in $F$.
Assume that the operand domains contain only finite
floating-point values, and $V=[v_l,v_u]$ satisfies
$-f_{\max}\leq v_l\leq v_u\leq f_{\max}$.
Then, for every $v\in V$ and
$\mathrm{rm}\in
\{\mathrm{RNE},\mathrm{RNA},\mathrm{RTP},\mathrm{RTN},\mathrm{RTZ}\}$,
\[
    \operatorname{rat}(\operatorname{rnd}_{F,\mathrm{rm}}(v))-v
    \in\mathcal R_{F,\mathrm{rm}}(V)\subseteq[-u,u].
\]
In particular, $[-u,u]$ is a sound rounding-error enclosure
when the rounding mode is unfixed.
\end{lemma}

\begin{proof}
Fix $v\in V$ and a rounding mode $\mathrm{rm}$,
and let $\widehat v:= \operatorname{rnd}_{F,\mathrm{rm}}(v)$.
If $v$ is exactly representable in $F$, then
$\operatorname{rat}(\widehat v)-v=0$,
and the claimed enclosure holds trivially.

Otherwise, $v$ is not representable in $F$.
The assumed bounds on $V$ ensure
$v\in[-f_{\max},f_{\max}]$.
Thus, there exist adjacent finite floating-point values
$\underline{v}$ and $\overline{v}$ of $F$ such that
$\underline{v}<v<\overline{v}$.
By the definition of $u_F(V)$, their spacing satisfies
$\overline{v}-\underline{v}\leq u$.

Since $\underline{v}$ and $\overline{v}$ are the adjacent
representable values bracketing $v$, rounding $v$ under
any supported rounding mode selects one of these two
values. We consider the rounding modes separately.

Under RNE and RNA, $\widehat v$ is a nearest
representable value to $v$. Therefore,
\[
    \left|\operatorname{rat}(\widehat v)-v\right|
    \leq
    \frac{\overline{v}-\underline{v}}{2}
    \leq \frac{u}{2}.
\]

Under RTP, $\widehat v=\overline{v}$, and hence
\[
    0
    < \operatorname{rat}(\widehat v)-v
    = \overline{v}-v
    < \overline{v}-\underline{v}
    \leq u.
\]

Similarly, under RTN, $\widehat v=\underline{v}$, giving
\[
    -u
    \leq \underline{v}-\overline{v}
    < \underline{v}-v
    = \operatorname{rat}(\widehat v)-v
    < 0.
\]

Under RTZ, rounding toward zero selects
$\underline{v}$ when $v>0$ and $\overline{v}$ when
$v<0$. Thus, the rounding error has magnitude at most
$u$ and has the opposite sign to $v$.
Consequently, the error lies in $[-u,0]$ when
$v_l\geq0$, and in $[0,u]$ when $v_u\leq0$.
When $v_l<0<v_u$, both error directions are possible,
and the symmetric interval $[-u,u]$ provides
a conservative enclosure.

The resulting bounds establish the rounding-error
bound specified in
\Cref{eq:taylor-rounding-bound}, and every case is contained
in $[-u,u]$, confirming the conservative bound for an unfixed
rounding mode.
\end{proof}

\subsection{Soundness of Rounding-Aware Taylor Models}
\label{sec:app-relational-taylor-enclosure-soundness}

We first prove the soundness of rounding-aware Taylor models
for floating-point expressions, as stated in
\Cref{thm:rounding-aware-relational-enclosure}, and then derive the
constraint-residual guarantee in
\Cref{cor:rounding-aware-residual-enclosure}.

For the following results, let
$\mathbf{x}:=(x_1,\ldots,x_n)^{\mathsf T}$ collect the variables
of the expression or constraint under consideration.
We use $\xi_i$ for the normalized symbolic variable associated
with $x_i$, and $\boldsymbol{\xi}$ for the vector of these variables.
We use the normalized-assignment notation introduced in
\Cref{sec:soundness-and-applicability}.
All models below are constructed over the interval hulls of
these domains and written as
$T^{\mathrm{fp}}(\boldsymbol{\xi})=\alpha+L(\boldsymbol{\xi})+E$.
We use subscript $S$ for the model of an expression $S$
and subscript $k$ for the model of a constraint residual $H_k$.
The floating-point result of $S$ under $\mathcal{A}$
is denoted by $v_S$.

\begingroup
\newtheorem*{restatedrelationaltaylor}{Theorem~\ref{thm:rounding-aware-relational-enclosure}}
\begin{restatedrelationaltaylor}[Soundness of Taylor models for floating-point expressions]
Let $S$ be a floating-point arithmetic expression
satisfying the applicability conditions over the
current variable domains.
Suppose applying the construction to $S$ yields $T_S^{\mathrm{fp}}$.
Then, for every floating-point assignment $\mathcal{A}$
within these domains, there exists $\rho_S\in E_S$ such that
\begin{equation*}
    \operatorname{rat}(v_S)
    =
    \alpha_S+L_S(\mathcal{A}[\boldsymbol{\xi}])+\rho_S.
\end{equation*}
\end{restatedrelationaltaylor}
\endgroup

\begin{proof}
Fix an ordinary binary operator
$\diamond\in\{+,-,\times,/\}$
and its corresponding floating-point operator
$\odot\in\{\oplus,\ominus,\otimes,\oslash\}$.
Let $S=A\odot B$ be a binary floating-point
expression with target format $F$ and rounding mode $\mathrm{rm}$.
Write the rounding-aware Taylor model constructed for $S$ as
$T_S^{\mathrm{fp}}(\boldsymbol{\xi})=P_S(\boldsymbol{\xi})+E_S$, where
$P_S(\boldsymbol{\xi})=\alpha_S+L_S(\boldsymbol{\xi})$ is the retained first-order polynomial.
Write the operand models as
\[
    T_A^{\mathrm{fp}}(\boldsymbol{\xi})=P_A(\boldsymbol{\xi})+E_A,
    \qquad
    T_B^{\mathrm{fp}}(\boldsymbol{\xi})=P_B(\boldsymbol{\xi})+E_B.
\]
For arbitrary exact rational values $a$ and $b$ represented as
\[
    a=P_A(\boldsymbol{\xi})+\rho_A,
    \qquad
    b=P_B(\boldsymbol{\xi})+\rho_B,
\]
where $\rho_A\in E_A$ and $\rho_B\in E_B$,
we show that
\[
    a\diamond b
    \in T_S^{\mathrm{real}}
\]
and
\[
    \operatorname{rat}
    \bigl(\operatorname{rnd}_{F,\mathrm{rm}}
    (a\diamond b)\bigr)
    \in T_S^{\mathrm{fp}}.
\]
Unary negation is handled separately without rounding.
For brevity, we omit the argument $\boldsymbol{\xi}$
from $T$, $P$, and $L$ throughout the proof.

\noindent\textbf{Negation.}
For $S=\ominus A$, consider an arbitrary value
\[
    a=P_A+\rho_A,
    \qquad \rho_A\in E_A.
\]
The exact negation satisfies
\[
\begin{aligned}
    -a
    &=-P_A-\rho_A\\
    &\in -P_A+(-E_A)\\
    &=T_S^{\mathrm{real}}.
\end{aligned}
\]
Since floating-point negation introduces no rounding,
$T_S^{\mathrm{fp}}=T_S^{\mathrm{real}}$.
Thus, the negated result is contained in
$T_S^{\mathrm{fp}}$.

\noindent\textbf{Addition and subtraction.}
For $S=A\oplus B$ or $S=A\ominus B$, with the corresponding
ordinary operator $\diamond\in\{+,-\}$, the construction gives
the real Taylor model
\[
T_S^{\mathrm{real}}:=P_S+E_S^{\mathrm{real}},
\qquad P_S:=P_A\diamond P_B,
\qquad E_S^{\mathrm{real}}:=E_A\diamond E_B.
\]
The exact real result expands as
\[
\begin{aligned}
r
&=(P_A+\rho_A)
  \diamond(P_B+\rho_B)\\
&=P_A \diamond P_B
  +(\rho_A\diamond\rho_B).
\end{aligned}
\]
The polynomial $P_S$ is exactly the first term
$P_A\diamond P_B$, while $E_S^{\mathrm{real}}$ bounds
the second term $\rho_A\diamond\rho_B$.
Since $\rho_A\diamond\rho_B
\in E_A\diamond E_B$, we obtain
\[
    r\in P_S
         +E_S^{\mathrm{real}}
      =T_S^{\mathrm{real}}.
\]

\noindent\textbf{Multiplication.}
For $S=A\otimes B$, the construction gives the real Taylor model
\[
T_S^{\mathrm{real}}:=P_S+E_S^{\mathrm{real}},
\qquad P_S:=\alpha_A\alpha_B+\alpha_A L_B+\alpha_B L_A.
\]
As in \Cref{eq:taylor-multiplication}, the pre-rounding remainder is
\[
    E_S^{\mathrm{real}}
    :=Q_S+\mathcal I(P_A)E_B
         +\mathcal I(P_B)E_A+E_AE_B.
\]
Here, writing $L_A=\sum_i a_i\xi_i$ and $L_B=\sum_i b_i\xi_i$,
we define the interval for the quadratic contribution by
\[
Q_S:=
\sum_i[\min(0,a_ib_i),\max(0,a_ib_i)]+\sum_{i<j}
[-|a_ib_j+a_jb_i|,|a_ib_j+a_jb_i|].
\]
Expanding the exact real product gives
\[
\begin{aligned}
r
={}&(P_A+\rho_A)
    (P_B+\rho_B)\\
={}&P_AP_B
    +P_A\rho_B+P_B\rho_A+\rho_A\rho_B.
\end{aligned}
\]
The product of the retained first-order polynomials satisfies
\[
P_AP_B
=
\underbrace{
    \alpha_A\alpha_B
    +\alpha_A L_B
    +\alpha_B L_A
}_{P_S}
+L_AL_B.
\]

The quadratic term expands as
\[
L_AL_B
=\sum_i a_ib_i\xi_i^2
+\sum_{i<j}(a_ib_j+a_jb_i)\xi_i\xi_j.
\]
Since $\xi_i^2\in[0,1]$ and
$\xi_i\xi_j\in[-1,1]$ for $i\ne j$,
we obtain
\[
    L_AL_B
    \in Q_S.
\]
Moreover,
\[
P_A\rho_B
\in\mathcal I(P_A)E_B,
\qquad
P_B\rho_A
\in\mathcal I(P_B)E_A,
\qquad
\rho_A\rho_B\in E_AE_B.
\]
Thus, $P_S$ retains the constant and linear terms of the product,
while $E_S^{\mathrm{real}}$ encloses the quadratic term
and the three terms involving operand remainders.
Combining these bounds gives
\[
    r\in P_S(\boldsymbol{\xi})+E_S^{\mathrm{real}}
    =T_S^{\mathrm{real}}.
\]

\noindent\textbf{Division.}
For $S=A\oslash B$, the applicability conditions require
$\alpha_B\ne0$ and
$0\notin\mathcal I(T_B^{\mathrm{fp}})$.
We first construct the real reciprocal model
\[
T_{1/B}^{\mathrm{real}}:=P_{1/B}+E_{1/B},
\qquad P_{1/B}:=\frac1{\alpha_B}-\frac{L_B}{\alpha_B^2},
\]
with remainder
\[
E_{1/B}:=
-\frac{E_B}{\alpha_B^2}
+\frac{(\mathcal I(L_B)+E_B)^2}
       {\alpha_B^2\mathcal I(T_B^{\mathrm{fp}})}.
\]
Applying the multiplication construction to $T_A^{\mathrm{fp}}$
and this reciprocal model gives
\[
T_S^{\mathrm{real}}:=P_S+E_S^{\mathrm{real}},
\qquad P_S:=\frac{\alpha_A}{\alpha_B}
    +\frac{L_A}{\alpha_B}
    -\frac{\alpha_A L_B}{\alpha_B^2},
\]
where
\[
E_S^{\mathrm{real}}:=Q_S+\mathcal I(P_A)E_{1/B}
    +\mathcal I(P_{1/B})E_A+E_AE_{1/B}.
\]
Here, $Q_S$ is computed by the preceding quadratic-term rule
using the linear parts $L_A$ and $-L_B/\alpha_B^2$.

To prove that these models enclose the exact results,
we first consider the reciprocal.
Since $b=P_B+\rho_B$
belongs to $\mathcal I(T_B^{\mathrm{fp}})$,
we have $b\ne0$.

Using
$b=\alpha_B+L_B+\rho_B$,
we obtain the following exact reciprocal identity
\[
\frac1b
=\underbrace{
    \frac1{\alpha_B}
    -\frac{L_B}{\alpha_B^2}
}_{P_{1/B}}
+\underbrace{
    -\frac{\rho_B}{\alpha_B^2}
    +\frac{(L_B+\rho_B)^2}
           {\alpha_B^2 b}
}_{\rho_{1/B}}.
\]
By the operand model,
$\rho_B\in E_B$ and
$L_B\in\mathcal I(L_B)$.
Together with
$b\in\mathcal I(T_B^{\mathrm{fp}})$,
interval evaluation yields
\[
\begin{aligned}
\rho_{1/B}
\in{}&
-\frac{E_B}{\alpha_B^2}
+\frac{(\mathcal I(L_B)+E_B)^2}
       {\alpha_B^2\mathcal I(T_B^{\mathrm{fp}})}
=E_{1/B}.
\end{aligned}
\]
The interval division is well-defined because
$0\notin\mathcal I(T_B^{\mathrm{fp}})$.
Therefore,
\[
    \frac1b
    \in P_{1/B}+E_{1/B}
    =T_{1/B}^{\mathrm{real}}.
\]
Applying the multiplication bound proved above to
$a\in P_A+E_A$
and the reciprocal model gives
\[
    r=\frac ab
    \in P_S+E_S^{\mathrm{real}}
    =T_S^{\mathrm{real}}.
\]

\noindent\textbf{Rounding.}
The preceding cases establish that,
for every binary floating-point expression $S=A\odot B$,
\[
    r=P_S+\rho,
    \qquad
    \rho\in E_S^{\mathrm{real}}.
\]
Let $V:=\mathcal I(T_S^{\mathrm{real}})$.
Since $r\in V$, \Cref{lem:app-rounding-bound-soundness}
ensures that
\[
    \delta:=
    \operatorname{rat}
    \bigl(\operatorname{rnd}_{F,\mathrm{rm}}(r)\bigr)-r
    \in\mathcal R_{F,\mathrm{rm}}(V).
\]
Consequently,
\[
\begin{aligned}
&\operatorname{rat}
  \bigl(\operatorname{rnd}_{F,\mathrm{rm}}(r)\bigr)\\
&\quad=P_S+(\rho+\delta)\\
&\quad\in P_S
    +E_S^{\mathrm{real}}
    +\mathcal R_{F,\mathrm{rm}}(V)\\
&\quad=P_S
    +E_S\\
&\quad=T_S^{\mathrm{fp}}.
\end{aligned}
\]
The corresponding rounding-aware Taylor models enclose
all possible operand values.
Therefore, the constructed model for $S$ contains
all possible rounded results.

\noindent\textbf{Expression enclosure.}
Fix an arbitrary admissible assignment $\mathcal{A}$.
We establish the enclosure property by structural induction
on subexpressions.
For each subexpression $S$, let $v_S$ denote its
concrete finite floating-point result under $\mathcal{A}$.

\emph{Base cases.}
Finite floating-point constants are represented by their
exact rational values with zero remainders.
Each floating-point variable $x_i$ is represented
exactly by $c_i+r_i\xi_i$, with zero remainder.
Evaluating this model at $\mathcal{A}[\boldsymbol{\xi}]$ gives
\[
\operatorname{rat}(\mathcal{A}\llbracket x_i\rrbracket)
=c_i+r_i\mathcal{A}[\xi_i].
\]
Thus, the enclosure property holds for both base cases.

\emph{Inductive step.}
Assume that the concrete results of the operands satisfy
\[
\begin{aligned}
\operatorname{rat}(v_A)
    &=P_A(\mathcal{A}[\boldsymbol{\xi}])+\rho_A,
    &\rho_A&\in E_A,\\
\operatorname{rat}(v_B)
    &=P_B(\mathcal{A}[\boldsymbol{\xi}])+\rho_B,
    &\rho_B&\in E_B.
\end{aligned}
\]

For a binary expression
$S=A\odot B$,
the constructed rounding-aware Taylor model
$T_S^{\mathrm{fp}}(\boldsymbol{\xi})=P_S(\boldsymbol{\xi})+E_S$
accounts for both operand remainders and rounding errors.
Consequently, there exists $\rho_S\in E_S$ such that
$\operatorname{rat}(v_S)
=P_S(\mathcal{A}[\boldsymbol{\xi}])+\rho_S$.

For unary negation $S=\ominus A$, no additional rounding
is introduced.
The constructed model is
$T_S^{\mathrm{fp}}(\boldsymbol{\xi})=-P_A(\boldsymbol{\xi})+(-E_A)$.
By the induction hypothesis,
\[
\begin{aligned}
    \operatorname{rat}(v_S)
    &=-\operatorname{rat}(v_A)\\
    &=-P_A(\mathcal{A}[\boldsymbol{\xi}])-\rho_A,
    \qquad -\rho_A\in -E_A.
\end{aligned}
\]
Thus, the enclosure property also holds for unary negation.

By structural induction, every subexpression $S$ satisfies
\begin{equation}
\label{eq:app-subexpression-enclosure}
    \operatorname{rat}(v_S)
    =P_S(\mathcal{A}[\boldsymbol{\xi}])+\rho_S,
    \qquad \rho_S\in E_S.
\end{equation}

Since $P_S(\mathcal{A}[\boldsymbol{\xi}])=\alpha_S+L_S(\mathcal{A}[\boldsymbol{\xi}])$
and $\mathcal{A}$ was arbitrary, this establishes
\Cref{eq:taylor-expression-invariant}.
\end{proof}

\begingroup
\newtheorem*{restatedresidualtaylor}{Corollary~\ref{cor:rounding-aware-residual-enclosure}}
\begin{restatedresidualtaylor}[Soundness of Taylor models for floating-point constraint residuals]
Let $C_k$ be a floating-point numerical constraint
satisfying the applicability conditions over the
current variable domains, and let $H_k$ denote
its residual.
Suppose applying the construction to $H_k$ yields $T_k^{\mathrm{fp}}$.
Then, for every floating-point assignment $\mathcal{A}$
within these domains, there exists $\rho_k\in E_k$ such that
\begin{equation*}
    H_k(\mathcal{A}\llbracket\mathbf{x}\rrbracket)
    =
    \alpha_k+L_k(\mathcal{A}[\boldsymbol{\xi}])+\rho_k.
\end{equation*}
\end{restatedresidualtaylor}
\endgroup

\begin{proof}
Fix an arbitrary admissible assignment $\mathcal{A}$.
For each expression $e$ on either side of $C_k$, let $v_e$
denote its finite floating-point result under $\mathcal{A}$.
Applying \Cref{thm:rounding-aware-relational-enclosure}
to the left and right expressions of $C_k$ gives
\[
    \operatorname{rat}(v_e)
    =P_e(\mathcal{A}[\boldsymbol{\xi}])+\rho_e,
    \qquad \rho_e\in E_e,
\]
for each $e\in\{e_k^{\mathrm L},e_k^{\mathrm R}\}$.

The rounding-aware Taylor model for the constraint residual is obtained
by subtracting the models of the two expressions
in real arithmetic:
\[
T_k^{\mathrm{fp}}
    =T_{e_k^{\mathrm L}}^{\mathrm{fp}}
      -T_{e_k^{\mathrm R}}^{\mathrm{fp}}
      =P_k+E_k,
\qquad
P_k
    =P_{e_k^{\mathrm L}}-P_{e_k^{\mathrm R}},
\qquad
E_k
    =E_{e_k^{\mathrm L}}-E_{e_k^{\mathrm R}}.
\]

For the concrete assignment $\mathcal{A}$, the residual
therefore satisfies
\[
\begin{aligned}
H_k(\mathcal{A}\llbracket\mathbf{x}\rrbracket)
&=\operatorname{rat}(v_{e_k^{\mathrm L}})
  -\operatorname{rat}(v_{e_k^{\mathrm R}})\\
&=P_k(\mathcal{A}[\boldsymbol{\xi}])
  +\rho_{e_k^{\mathrm L}}
  -\rho_{e_k^{\mathrm R}}\\
&=\alpha_k+L_k(\mathcal{A}[\boldsymbol{\xi}])+\rho_k,
\end{aligned}
\]
where
$\rho_k:=\rho_{e_k^{\mathrm L}}-\rho_{e_k^{\mathrm R}}
\in E_k$.
Since $\mathcal{A}$ is arbitrary, this establishes
\Cref{eq:taylor-invariant}.
Moreover, interval evaluation of the constructed model
gives
\begin{equation}
\label{eq:app-taylor-range-inclusion}
    H_k(\mathcal{A}\llbracket\mathbf{x}\rrbracket)
    \in\mathcal I(T_k^{\mathrm{fp}}).
\end{equation}
\end{proof}

\subsection{Soundness of Taylor Model-Based Contraction}
\label{sec:app-relational-taylor-contraction-soundness}

\begin{corollary}[Soundness of Taylor Model-Based Contraction]
\label{cor:app-relational-taylor-contraction-soundness}
Under the assumptions of
\Cref{cor:rounding-aware-residual-enclosure},
the domain restriction in
\Cref{eq:taylor-domain-restriction}
preserves every satisfying assignment of $C_k$
within the current domains.
\end{corollary}

\begin{proof}
Fix a satisfying assignment $\mathcal{A}$ of $C_k$
within the current domains.
By \Cref{cor:rounding-aware-residual-enclosure},
there exists $\rho_k\in E_k$ such that
\[
    H_k(\mathcal{A}\llbracket\mathbf{x}\rrbracket)
    =\alpha_k+\sum_j\beta_{k,j}\mathcal{A}[\xi_j]+\rho_k.
\]

Since $\mathcal{A}$ satisfies $C_k$, its residual
satisfies
$H_k(\mathcal{A}\llbracket\mathbf{x}\rrbracket)
\triangleleft_k 0$, where
$\triangleleft_k\in\{<,\le\}$.
Combining this condition with the enclosure guarantee
gives
\[
    H_k(\mathcal{A}\llbracket\mathbf{x}\rrbracket)
    \in I(H_k)
    :=\mathcal I(T_k)\cap J_k,
\]
where $J_k=(-\infty,0)$ for a strict comparison
and $J_k=(-\infty,0]$ for a non-strict comparison.

Consider any coordinate $\mathcal{A}[\xi_i]$
with $r_i>0$ and $\beta_{k,i}\ne0$.
Rearranging the Taylor model gives
\[
    \mathcal{A}[\xi_i]=
    \frac{
        H_k(\mathcal{A}\llbracket\mathbf{x}\rrbracket)
        -\alpha_k
        -\sum_{j\ne i}\beta_{k,j}\mathcal{A}[\xi_j]
        -\rho_k
    }{\beta_{k,i}}.
\]
Since
$H_k(\mathcal{A}\llbracket\mathbf{x}\rrbracket)\in I(H_k)$,
$\rho_k\in E_k$, and
$\mathcal{A}[\xi_j]\in I(\xi_j)$ for every $j$,
sound interval evaluation yields
\[
    \mathcal{A}[\xi_i]\in
    \frac{I(H_k)-\alpha_k
        -\sum_{j\ne i}\beta_{k,j}I(\xi_j)-E_k}
         {\beta_{k,i}}.
\]
Intersecting this interval with the current interval
$I(\xi_i)$ therefore preserves $\mathcal{A}[\xi_i]$:
\[
    \mathcal{A}[\xi_i]\in I'(\xi_i)
    :=I(\xi_i)\cap
    \frac{I(H_k)-\alpha_k
        -\sum_{j\ne i}\beta_{k,j}I(\xi_j)-E_k}
         {\beta_{k,i}}.
\]

By the normalization relation,
\[
    \operatorname{rat}(\mathcal{A}\llbracket x_i\rrbracket)
    =c_i+r_i\mathcal{A}[\xi_i]
    \in c_i+r_iI'(\xi_i).
\]
Since $\mathcal{A}$ assigns a value in the current domain
$D_i$, its assigned value also belongs to the restricted
domain
\[
    D_i'
    :=\{v\in D_i\mid
        \operatorname{rat}(v)\in c_i+r_iI'(\xi_i)\}.
\]
Coordinates with $r_i=0$ or $\beta_{k,i}=0$
are left unchanged.

Thus, every variable value assigned by $\mathcal{A}$
remains in its restricted domain.
Since the argument applies to every satisfying assignment
of $C_k$ within the current domains, the contraction
removes no satisfying assignment.
\end{proof}

\subsection{Joint Conflict Detection Soundness}
\label{sec:app-joint-conflict-detection-soundness}

\begin{corollary}[Soundness of joint conflict detection]
\label{cor:app-joint-conflict-detection-soundness}
Let $K$ index the numerical constraints for which the
construction yields rounding-aware Taylor models of their
residuals over the current domains.
If the relaxed linear system in
\Cref{eq:joint-necessary-system} is unsatisfiable,
then the constraints indexed by $K$ cannot be
satisfied simultaneously within the current domains.
\end{corollary}

\begin{proof}
Assume that the relaxed linear system in
\Cref{eq:joint-necessary-system} is unsatisfiable.
For contradiction, suppose there exists an assignment
$\mathcal{A}$ within the current domains that satisfies
every constraint $C_k$ with $k\in K$.
Let $\mathbf{x}:=(x_1,\ldots,x_n)^{\mathsf T}$ collect
the floating-point variables appearing in the constraints
$C_k$ with $k\in K$.
Let $\boldsymbol{\xi}\in[-1,1]^n$ denote the vector of
their normalized symbolic variables.

For each $k\in K$, let
\[
    T_k(\boldsymbol{\xi})=\alpha_k+
    \boldsymbol{\beta}_k^{\mathsf T}\boldsymbol{\xi}+E_k,
    \qquad E_k=[\rho_k^-,\rho_k^+],
\]
denote the rounding-aware Taylor model of the
residual $H_k$, where $\alpha_k$ and
$\boldsymbol{\beta}_k$ are the constant and
coefficient vector, respectively, and $E_k$
is the interval remainder.
By \Cref{cor:rounding-aware-residual-enclosure},
there exists $\rho_k\in E_k$ such that
\[
    H_k(\mathcal{A}\llbracket\mathbf{x}\rrbracket)
    =\alpha_k+
    \boldsymbol{\beta}_k^{\mathsf T}
    \mathcal{A}[\boldsymbol{\xi}]+\rho_k.
\]

Since $\rho_k\in E_k$, we have
$\rho_k\geq\rho_k^-$.
Consequently, the linear expression
\[
    \ell_k(\boldsymbol{\xi})
    :=\alpha_k+
    \boldsymbol{\beta}_k^{\mathsf T}
    \boldsymbol{\xi}+\rho_k^-
\]
satisfies
$\ell_k(\mathcal{A}[\boldsymbol{\xi}])\leq H_k(\mathcal{A}\llbracket\mathbf{x}\rrbracket)$.
Moreover, since $\mathcal{A}$ satisfies $C_k$,
we have $H_k(\mathcal{A}\llbracket\mathbf{x}\rrbracket)\leq0$.
This non-strict inequality is necessary for
both strict and non-strict comparisons.
Combining these relations gives
\[
    \ell_k(\mathcal{A}[\boldsymbol{\xi}])
    \leq H_k(\mathcal{A}\llbracket\mathbf{x}\rrbracket)\leq0.
\]
Thus, $\mathcal{A}[\boldsymbol{\xi}]$ satisfies the relaxed
linear constraint associated with $C_k$.

Since the same $\mathcal{A}[\boldsymbol{\xi}]$ satisfies
these inequalities for every $k\in K$ and
also lies within $[-1,1]^n$, it is a feasible
solution to the relaxed linear system in
\Cref{eq:joint-necessary-system}.
This contradicts the assumed unsatisfiability.
Therefore, no assignment within the current
domains can satisfy all constraints indexed by $K$.
\end{proof}

\subsection{Search Correctness and Completeness}
\label{sec:app-search-correctness-completeness}

We establish the correctness and completeness of
\textsc{Search} in \Cref{alg:search} through sound
deductions and exhaustive finite-domain search.

\begin{corollary}[Correctness and completeness of integrated search]
\label{cor:app-search-correctness-completeness}
Without resource limits, \textsc{Search} in \Cref{alg:search}
terminates for every supported input formula $\varphi$
and finite domain map $\mathcal D$.
It returns $(\textsc{sat},m)$ with a model $m$
satisfying $\varphi$ if $\varphi$ is satisfiable
within $\mathcal D$, and
$(\textsc{unsat},\textsc{none})$ otherwise.
\end{corollary}

\begin{proof}
\noindent\textbf{Soundness of deductions.}
We first show that all deductions preserve the
satisfying assignments within the current domains.
Boolean propagation respects the logical structure
of the formula, and primitive interval propagation
uses sound contractors for floating-point operations.
By \Cref{cor:rounding-aware-residual-enclosure},
applicable rounding-aware Taylor models provide sound
enclosures of numerical constraint residuals.
Taylor model-based contraction and joint conflict
detection are sound by
\Cref{cor:app-relational-taylor-contraction-soundness,cor:app-joint-conflict-detection-soundness}.
Taylor reasoning is applied only when a sound residual
condition is available for the required polarity.
In particular, SMT-LIB \texttt{=} constraints and negated
\texttt{fp.eq} constraints are excluded from direct Taylor
model construction and are handled by primitive CP.
Consequently, domain contraction preserves every
satisfying assignment within the current domains,
and every detected conflict implies that no such
assignment exists.
Moreover, every returned model is validated against
the original formula.

\noindent\textbf{Termination of propagation.}
All supported variable domains are finite, including
floating-point, Boolean, and rounding-mode domains.
We consider domain maps with nonempty domains, since
an empty domain immediately constitutes a conflict.
Let $\mathcal V=\{v_1,\ldots,v_n\}$ denote the set
of all variables.
For a domain map $\mathcal D$, define
\[
    \mu(\mathcal D)
    :=\sum_{i=1}^{n}
      \bigl(|\mathcal D(v_i)|-1\bigr).
\]
Since propagation only removes domain values,
every strict domain reduction decreases
$\mu(\mathcal D)$ by at least one.
As $\mu(\mathcal D)$ is a nonnegative integer,
only finitely many strict domain reductions can occur.

The propagation queue is initially finite.
New tasks are enqueued only in response to domain
reductions, and each reduction enqueues finitely many
tasks.
Hence, only finitely many tasks can be enqueued.
Since every individual propagation task terminates,
the queue is eventually exhausted unless a conflict
is detected earlier.
Therefore, \textsc{Propagate} terminates.

\noindent\textbf{Correctness and completeness of search.}
We prove by strong induction on $\mu(\mathcal D)$
that \textsc{Search} terminates and returns a validated
model if $\varphi$ is satisfiable within the current
domains, and $(\textsc{unsat},\textsc{none})$ otherwise.

\emph{Base case.}
When $\mu(\mathcal D)=0$, every variable domain
is a singleton.
After propagation, a detected conflict justifies
returning $(\textsc{unsat},\textsc{none})$ by soundness.
Otherwise, the domains determine a unique complete
assignment.
\textsc{SelectCandidates} generates this assignment,
and \textsc{ValidateModels} checks it against $\varphi$.
Thus, \textsc{Search} returns the validated model
if the assignment satisfies $\varphi$, and
$(\textsc{unsat},\textsc{none})$ otherwise.
Hence, the base case holds.

\emph{Inductive step.}
Consider a domain map $\mathcal D$ with
$\mu(\mathcal D)>0$, and assume that the claim holds
for all domain maps with smaller measures.
By the termination argument above, \textsc{Propagate}
terminates.
If propagation detects a conflict, its soundness
ensures that no satisfying assignment of $\varphi$
exists within the current domains.
Thus, \textsc{Search} correctly returns
$(\textsc{unsat},\textsc{none})$.

Otherwise, let $\widehat{\mathcal D}$ denote the domain map
returned by propagation.
\textsc{SelectCandidates} generates a set $\mathcal M$
of candidate assignments, which
\textsc{ValidateModels} checks against the original formula.
If a candidate validates, \textsc{Search} correctly returns
$(\textsc{sat},m)$.
If no candidate validates and every variable domain
is a singleton, $\mathcal M$ contains the unique
remaining assignment.
Its failed validation therefore implies that no
satisfying assignment exists, and \textsc{Search}
correctly returns $(\textsc{unsat},\textsc{none})$.

In the remaining case, \textsc{BuildTaylorModels} constructs
Taylor models for the applicable numerical constraints.
If \textsc{JointConflictDetection} finds the relaxed
linear system unsatisfiable, the soundness of joint
conflict detection implies that the original constraints
have no satisfying assignment within the current
domains.
Hence, \textsc{Search} correctly returns
$(\textsc{unsat},\textsc{none})$.

Otherwise, \textsc{ChooseBranches} selects a variable
$v$ with a nonsingleton domain and partitions
$\widehat{\mathcal D}(v)$ into finitely many nonempty
proper subdomains whose union is
$\widehat{\mathcal D}(v)$.
For each branch, let $\mathcal D'$ agree with
$\widehat{\mathcal D}$ on all variables except $v$,
where $\mathcal D'(v)$ is the corresponding subdomain.
The recursive call receives $\mathcal D'$.
Since $\mathcal D'(v)$ is a proper subdomain,
\[
    \mu(\mathcal D')
    < \mu(\widehat{\mathcal D})
    \leq \mu(\mathcal D).
\]
By the induction hypothesis, every recursive call
terminates and correctly determines satisfiability
within its assigned domains.

By soundness of propagation, every satisfying assignment
within $\mathcal D$ is preserved in
$\widehat{\mathcal D}$.
Moreover, the branches cover all assignments within
$\widehat{\mathcal D}$ because their subdomains partition
the selected variable's domain.
Therefore, $\varphi$ is satisfiable within
$\widehat{\mathcal D}$ if and only if it is satisfiable
within at least one branch.
If a recursive call returns a validated model,
\textsc{Search} returns that model.
If every recursive call returns
$(\textsc{unsat},\textsc{none})$,
no satisfying assignment exists within the current
domains, and \textsc{Search} returns
$(\textsc{unsat},\textsc{none})$.
All auxiliary procedures invoked by \textsc{Search}
terminate on their finite inputs.
Since the branching partition is finite and every
recursive call terminates by the induction hypothesis,
the current call also terminates.
This completes the induction.
\end{proof}

Resource limits may cause \textsc{Search} to return
\textsc{unknown}, without affecting the correctness
of completed \textsc{sat} or \textsc{unsat} results.

\FloatBarrier
\section{Supplementary Experiments}
\label{sec:app-supplementary-experiments}

We first document the baseline versions
and benchmark filtering procedures. We then present per-instance
runtime scatter plots and line plots of remaining unsolved
instances versus time budget for RQ1 and RQ2.
We also provide additional comparisons with incomplete solvers
on their original benchmark suites.

\subsection{Baseline Solvers}
\label{sec:app-baseline-solvers}

We compare \toolname against five complete solvers
(Bitwuzla~\cite{niemetz2023bitwuzla}, cvc5~\cite{barbosa2022cvc5},
MathSAT5~\cite{cimatti2013mathsat5}, Z3~\cite{de2008z3}, and
COLIBRI~\cite{marre2017real}) and six incomplete solvers
(Grater~\cite{chen2025solving}, StageSAT~\cite{zhang2026scalable},
XSat~\cite{fu2016xsat}, goSAT~\cite{khadra2017gosat},
QSF~\cite{yang2025qsf}, and JFS~\cite{liew2019just}).
\Cref{tab:app-baseline-solvers} records the upstream versions or source
revisions.

\begin{table*}[!htbp]
\centering
\caption{Baseline solvers, upstream versions or revisions, and primary solving techniques.}
\label{tab:app-baseline-solvers}
\small
\setlength{\tabcolsep}{3pt}
\renewcommand{\arraystretch}{1.1}
\begin{tabular*}{\linewidth}{@{}@{\extracolsep{\fill}}lll@{}}
\toprule
Solver & Version / revision & Primary technique \\
\midrule
\multicolumn{3}{@{}l}{\textit{Complete solvers}} \\
Bitwuzla~\cite{niemetz2023bitwuzla} &
    \href{https://github.com/bitwuzla/bitwuzla/releases/tag/0.9.1}{\texttt{0.9.1}} &
    Bit-blasting \\
cvc5~\cite{barbosa2022cvc5} &
    \href{https://github.com/cvc5/cvc5/releases/tag/cvc5-1.3.4}{\texttt{1.3.4}} &
    Bit-blasting \\
MathSAT5~\cite{cimatti2013mathsat5} &
    \href{https://mathsat.fbk.eu/download.html}{\texttt{5.6.17}} &
    Bit-blasting \\
Z3~\cite{de2008z3} &
    \href{https://github.com/Z3Prover/z3/releases/tag/z3-5.1.0}{\texttt{5.1.0}} &
    Bit-blasting \\
COLIBRI~\cite{marre2017real} &
    \href{https://colibri.frama-c.com/download.html}{\texttt{2026.06}} &
    Constraint programming \\
\midrule
\multicolumn{3}{@{}l}{\textit{Incomplete solvers}} \\
Grater~\cite{chen2025solving} &
    \href{https://github.com/grater-exp/grater-experiment/commit/e4056488f8b5664e433e66b301f98573f48ae61a}{\texttt{e405648}} &
    Continuous optimization \\
StageSAT~\cite{zhang2026scalable} &
    \href{https://github.com/stagesat-solver/stagesat/commit/6d019c23518eb72416038d7b16c8134578f086c0}{\texttt{6d019c2}} &
    Staged optimization \\
StageSAT-14C &
    \href{https://github.com/stagesat-solver/stagesat/commit/6d019c23518eb72416038d7b16c8134578f086c0}{\texttt{6d019c2}} &
    Staged optimization (14 workers) \\
XSat~\cite{fu2016xsat} &
    \href{https://github.com/zhoulaifu/xsat/commit/f757a7af36953b8b9100c06dc59d342bf46ebb63}{\texttt{f757a7a}} &
    Mathematical optimization \\
goSAT~\cite{khadra2017gosat} &
    \href{https://github.com/abenkhadra/gosat/commit/dd4bd306119f2411dbda05514985ff94535f18ff}{\texttt{dd4bd30}} &
    Mathematical optimization \\
QSF~\cite{yang2025qsf} &
    \href{https://github.com/xuyang-nudt/QSF/commit/a45ea75feae4f0d826a717da19ad1f460eeaf099}{\texttt{a45ea75}} &
    Multiobjective optimization \\
JFS~\cite{liew2019just} &
    \href{https://github.com/mc-imperial/jfs/commit/c45b12c5383e0242099b645cac4376fb0216a60d}{\texttt{c45b12c}} &
    Coverage-guided fuzzing \\
\bottomrule
\end{tabular*}
\end{table*}

\parahead{Baseline Modifications and Patches.}
We provide patches for all six incomplete solvers,
based on the source revisions listed in
\Cref{tab:app-baseline-solvers}.
The patches enable or extend candidate model export
to include the original variables and preserve their
exact floating-point values.
This allows independent model validation without
precision loss during serialization.
The modifications to each solver are described below.

\begingroup
\setlength{\leftmargini}{1em}
\begin{itemize}
\item \textbf{Grater.}
The patch caches shared floating-point subexpressions
to avoid redundant expansion and introduces temporary
variables for nested Boolean objectives to avoid
exceeding Python's parser depth limit.
The original negation handler assumes binary operands,
which can cause invalid indexing or incorrect polarity
for nested negations.
The patch revises the translation of conjunctions,
disjunctions, and negations to propagate polarity correctly.
It also handles NaNs, infinities, and signed zeros
explicitly in generated Python code.
Comparison distance construction preserves complete
operand expressions to avoid truncation at whitespace.
A consistent variable name mapping prevents collisions,
unintended substring replacements, and mismatches
between code generation and model export.

\item \textbf{XSat.}
The patch extends Boolean expression translation to
support disjunctions and compound negations.
It also handles NaNs in negated ordered comparisons,
where simply reversing the comparison is insufficient.
Cached AST objects are retained to prevent their
identifiers from being reused for unrelated expressions.
The patch separates SMT variable names from generated
C identifiers to ensure valid C code and consistent
model export.

\item \textbf{StageSAT and StageSAT-14C.}
The original linearity check may classify division by
a constant as linear, although the linear coefficient
parser does not support division and raises an exception
when division remains after simplification.
The patch handles floating-point division, including
division by constants, using the existing general
objective function to avoid this unsupported path.
Both configurations use the same patch, with one
and fourteen workers, respectively.

\item \textbf{goSAT.}
The patch adds candidate model export at the existing
SAT return point, allowing independent validation
against the original formula.

\item \textbf{QSF.}
In addition to candidate model export, the build script
replaces developer-specific dependency paths with
those available in the container, allowing compilation
with Z3, LLVM, and NLopt.
To address an interface mismatch with the custom
NLopt dependency, it replaces
\texttt{nlopt\_set\_outSeed} with
\texttt{nlopt\_set\_outData} while preserving
the call arguments.

\item \textbf{JFS.}
JFS already supports SMT-LIB model output through
\texttt{-get-model}, but variables eliminated during
preprocessing may be omitted from the exported model.
The patch records the free variables appearing in the
original assertions before preprocessing and completes
any missing assignments after the existing model
reconstruction and before model export.
Existing assignments are preserved, and this completion
step does not invoke an additional satisfiability search.
\end{itemize}
\endgroup

\subsection{Benchmark Construction and Preprocessing}
\label{sec:app-benchmark-construction}

We provide further details on the exclusion criteria for the Subset-SMTLIB and Subset-Program groups.
We then introduce the original benchmark suites and Extend-Program,
used in the supplementary comparisons with incomplete solvers.

\parahead{Subset-SMTLIB Exclusions.}
We begin with 874 SMT-LIB instances from the original 
Grater (234),
JFS (160), XSat (214), and QSF (266) suites.
To restrict the benchmark to the common
supported fragment of all incomplete baselines, we exclude
108 instances involving unsupported features, including 55 with
unsupported rounding modes, 36 with free Boolean variables,
16 with floating-point classification predicates, and one with
\texttt{fp.sqrt}. We further exclude four instances with no
asserted constraints and six with no free floating-point
variables, bringing the total number of exclusions to 118.

\parahead{Subset-Program Exclusions.}
Starting from the 1,678 All-Program instances, we exclude
739 instances containing \texttt{fp.abs} and 93 containing
floating-point classification predicates, as these features
are not supported by every compared incomplete solver.

\parahead{Original and Extended Suites.}
For a broader comparison, we evaluate each incomplete
baseline and \toolname on the original benchmark suite
used to evaluate that baseline.
We exclude instances
identified as UNSAT by Bitwuzla to focus these comparisons
on model finding.
To construct the extended program suite, named Extend-Program,
we start from all instances in All-Program and use Bitwuzla
with a timeout of up to 48 hours per instance to identify
and exclude trusted UNSAT instances.
The numbers of excluded and retained
instances for each suite are reported in
\Cref{tab:app-original-benchmark-suites}.

\begin{table}[!htbp]
\centering
\caption{Benchmark sizes for comparisons on the original
suites and Extend-Program.}
\label{tab:app-original-benchmark-suites}
\small
\setlength{\tabcolsep}{5pt}
\renewcommand{\arraystretch}{1.1}
\begin{tabular*}{\linewidth}{@{}@{\extracolsep{\fill}}lrrr@{}}
\toprule
Source suite & Initial & UNSAT excluded & Retained \\
\midrule
Grater suite~\cite{chen2025solving} & 234 & 0 & 234 \\
JFS suite~\cite{liew2019just} & 160 & 17 & 143 \\
XSat suite~\cite{fu2016xsat} & 214 & 96 & 118 \\
StageSAT suite~\cite{zhang2026scalable} & 448 & 96 & 352 \\
goSAT suite~\cite{khadra2017gosat} & 214 & 96 & 118 \\
QSF SMT-LIB suite~\cite{yang2025qsf} & 266 & 30 & 236 \\
Extend-Program & 1,678 & 90 & 1,588 \\
\bottomrule
\end{tabular*}
\end{table}
\subsection{RQ1: Comparison with Complete Solvers}
\label{sec:app-rq1-complete-solvers}

We provide per-instance runtime scatter plots and line plots of
remaining unsolved instances versus time budget for
both RQ1 benchmark groups, All-SMTLIB and All-Program.

\begin{figure}[!htbp]
    \centering
    \includegraphics[width=\linewidth]{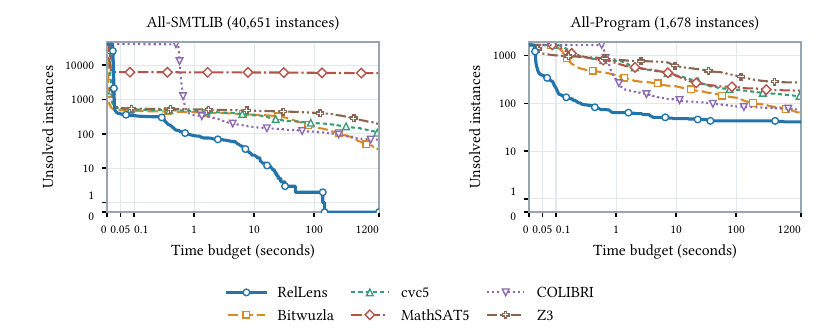}
    \caption{Line plots of remaining unsolved instances versus
    time budget for complete solvers on
    All-SMTLIB (left) and All-Program (right).}
    \Description{Line plots compare RelLens with complete baselines on
    All-SMTLIB and All-Program. The horizontal axis shows the time budget
    in seconds; the vertical axis shows the number of remaining unsolved
    instances. Both axes are linear near zero and logarithmic thereafter.
    Colors, line styles, and marker shapes identify the solvers.
    RelLens solves all All-SMTLIB instances and leaves the fewest
    All-Program instances unsolved at the time limit.}
    \label{fig:app-rq1-unsolved-profiles}
\end{figure}

\subsubsection{Evaluation on All-SMTLIB}
\label{sec:app-rq1-smt-runtime-comparison}

The left panel of \Cref{fig:app-rq1-unsolved-profiles} includes
all 40,651 instances. The horizontal axis shows the time budget
in seconds, and the vertical axis shows the number of instances
remaining unsolved at that budget. Instances with either SAT
or UNSAT results are considered solved, so lower curves indicate
that more instances have been solved.

Although all solvers solve most instances early, the baseline
curves eventually plateau, leaving some instances unresolved.
At the time limit, \toolname solves all 40,651 instances, whereas
Bitwuzla and COLIBRI leave 35 and 67 instances unsolved,
respectively. The line plots thus highlight differences in the
number of instances solved near the time limit that are less
apparent in the early stages of the runs.

\begin{figure}[!htbp]
    \centering
    \includegraphics[width=\linewidth]{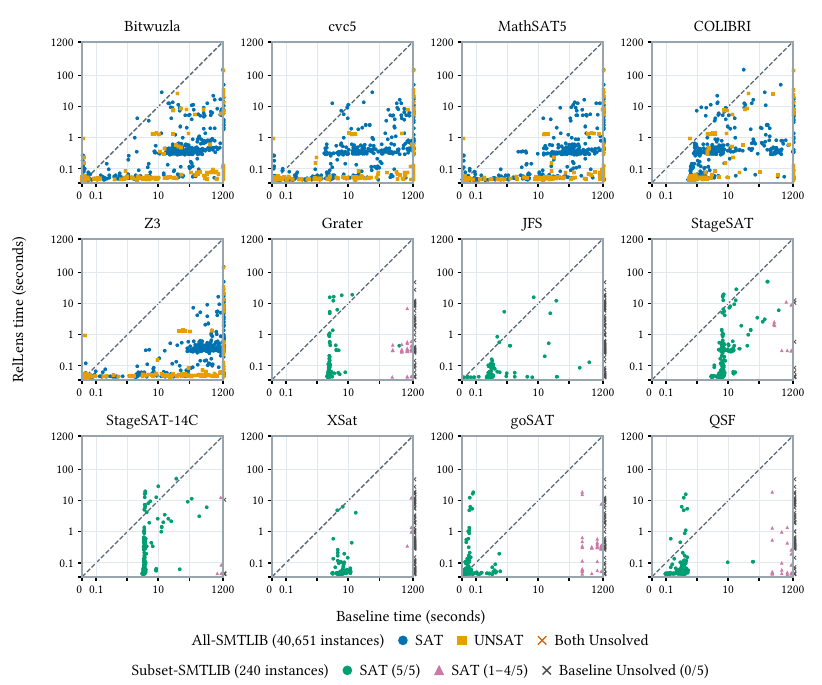}
    \caption{Per-instance runtime scatter plots comparing \toolname
    with baseline solvers.
    The first five panels compare \toolname with five
    complete solvers on All-SMTLIB (RQ1), while the
    remaining seven panels compare it with seven incomplete
    baseline configurations on Subset-SMTLIB (RQ2).
    For RQ1, blue circles and orange squares denote SAT and
    UNSAT instances, respectively, and red crosses denote
    instances unsolved by both solvers.
    For RQ2, green circles, purple triangles, and gray crosses
    denote validated SAT results in 5/5, 1--4/5, and 0/5
    baseline runs, respectively.}
    \Description{Per-instance runtime scatter plots compare RelLens with
    complete baselines on All-SMTLIB and incomplete baselines on
    Subset-SMTLIB. The horizontal axis shows baseline runtime and the
    vertical axis shows RelLens runtime, both in seconds.
    Complete-solver comparisons use blue SAT circles, orange UNSAT squares,
    and red crosses for instances solved by neither solver.
    Incomplete-solver comparisons use green circles, purple triangles,
    and gray crosses for validated SAT results in all, some, or none of
    the five baseline runs, respectively. The diagonal marks equal runtime.
    On All-SMTLIB, most points lie above it for the bit-blasting baselines
    and below it for COLIBRI. On Subset-SMTLIB, most points lie below it
    for every baseline.}
    \label{fig:app-smt-runtime-scatter}
\end{figure}

The first five panels of \Cref{fig:app-smt-runtime-scatter}
compare the runtimes of \toolname and the complete baselines
on individual instances.
Each point represents one instance, with unsuccessful runs
mapped to 1,200\,s. Points below the diagonal indicate
faster solving by \toolname.
While the solvers exhibit comparable performance on many
easy instances, \toolname shows a growing advantage as
baseline runtimes increase, particularly when the baselines
time out.
This trend suggests that the PAR-2 improvements arise
primarily from better performance on challenging instances.

\subsubsection{Evaluation on All-Program}
\label{sec:app-rq1-program-runtime-comparison}

The right panel of \Cref{fig:app-rq1-unsolved-profiles} covers all
1,678 Program instances. Throughout the time budget, \toolname
leaves no more instances unsolved than any complete baseline.
At the time limit, \toolname leaves 41 instances unsolved,
compared with 63 for Bitwuzla and 75 for COLIBRI.

\begin{figure}[!htbp]
    \centering
    \includegraphics[width=\linewidth]{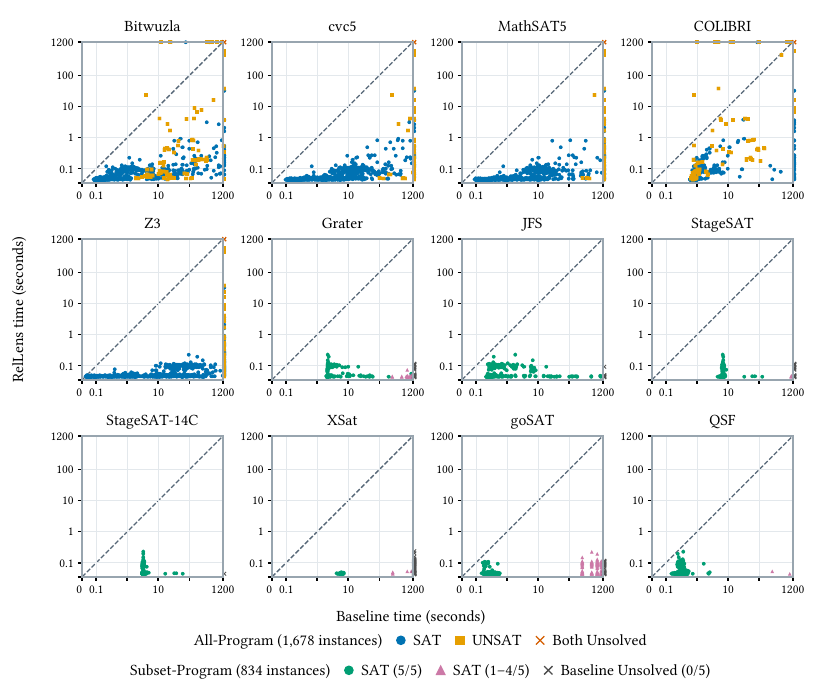}
    \caption{Per-instance runtime scatter plots on Program benchmarks.
    The first five panels compare complete solvers on All-Program;
    the remaining seven compare incomplete solvers on Subset-Program.}
    \Description{Per-instance runtime scatter plots compare RelLens with
    complete baselines on All-Program and incomplete baselines on
    Subset-Program. The horizontal axis shows baseline runtime and the
    vertical axis shows RelLens runtime, both in seconds.
    Complete-solver comparisons use blue SAT circles, orange UNSAT squares,
    and red crosses for instances solved by neither solver.
    Incomplete-solver comparisons use green circles, purple triangles,
    and gray crosses for validated SAT results in all, some, or none of
    the five baseline runs, respectively. The diagonal marks equal runtime.
    Most points lie below it, indicating lower runtimes for RelLens,
    particularly on instances that are difficult for the baselines.}
    \label{fig:app-program-runtime-scatter}
\end{figure}

The first five panels of
\Cref{fig:app-program-runtime-scatter} compare per-instance
runtimes between \toolname and the five complete baselines.
Most points lie below the diagonal, indicating that \toolname
solves most instances faster than the baselines. Its advantage
generally increases with baseline runtimes, particularly for
instances that are difficult for the baselines.

\subsection{RQ2: Comparison with Incomplete Solvers}
\label{sec:app-rq2-incomplete-solvers}

RQ2 compares \toolname with six incomplete solvers
across seven configurations.
We first present per-instance runtime scatter plots and
line plots of remaining unsolved instances versus time budget.
We then report comparisons on each incomplete solver's
original benchmark suite, together with additional
results for QSF on more program-derived instances.

\begin{figure}[!htbp]
    \centering
    \includegraphics[width=\linewidth]{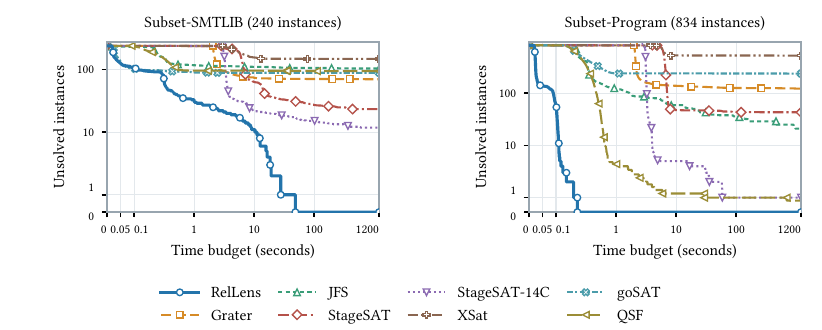}
    \caption{Line plots of remaining unsolved instances versus time budget
    on Subset-SMTLIB (left) and Subset-Program (right).
    An instance is unsolved if no validated SAT model has been found.}
    \Description{Line plots compare RelLens with incomplete baselines on
    Subset-SMTLIB and Subset-Program. The horizontal axis shows the time
    budget in seconds; the vertical axis shows the number of instances
    without validated SAT models, averaged over five runs for each baseline.
    Both axes are linear near zero and logarithmic thereafter.
    Colors, line styles, and marker shapes identify the solvers.
    RelLens reaches zero unsolved instances in both groups,
    while the baselines leave some unresolved at the time limit.}
    \label{fig:app-rq2-unsolved-profiles}
\end{figure}

\subsubsection{Evaluation on Subset-SMTLIB}
\label{sec:app-rq2-smt-runtime-comparison}

The left panel of \Cref{fig:app-rq2-unsolved-profiles} covers
all 240 instances in Subset-SMTLIB. The solvers perform comparably under short
time budgets, but the advantage of \toolname becomes more
pronounced as the time budget increases.
\toolname eventually finds models for all 240
instances, whereas StageSAT-14C and StageSAT leave an
average of 11.8 and 23.4 instances unsolved, respectively,
at the time limit.

The last seven panels of \Cref{fig:app-smt-runtime-scatter}
compare the runtimes of \toolname and the incomplete baselines
on individual instances.
For each incomplete baseline, runtimes are averaged over
five independent runs, with unsuccessful runs assigned
1,200\,s before averaging.
Most points lie below the diagonal, and \toolname's advantage generally increases with baseline runtimes, particularly on instances that the baseline solvers fail to solve.
This trend suggests that the PAR-2 improvements arise
primarily from better performance on challenging instances.

\subsubsection{Evaluation on Subset-Program}
\label{sec:app-rq2-program-runtime-comparison}

The right panel of \Cref{fig:app-rq2-unsolved-profiles}
shows line plots for all 834 instances.
Throughout the time-budget range from 0.05\,s to the
time limit, the \toolname curve remains below all
baseline curves, indicating that it consistently leaves
fewer instances unresolved.
At the time limit, \toolname solves all 834 instances,
while QSF and StageSAT-14C leave averages of 0.8 and
1.0 instances unresolved, respectively.

The last seven panels of
\Cref{fig:app-program-runtime-scatter} compare per-instance
runtimes. For each baseline, the plotted runtime is the
mean over five runs, with unsuccessful runs assigned the
1,200\,s timeout.
In every panel, all 834 points lie below the diagonal,
indicating that \toolname is faster than the corresponding
baseline's five-run mean on every instance. Moreover,
\toolname finds models for all instances, whereas
the incomplete baselines have unsuccessful runs on some
instances. These results demonstrate the runtime advantage of
\toolname and its ability to find models
for all instances.

\subsubsection{Evaluation Beyond the Common Supported Fragment}
\label{sec:app-rq2-source-collections}

\Cref{tab:app-rq2-source-collections} summarizes the results
on the original benchmark suites of the incomplete baselines,
along with an additional evaluation of QSF on Extend-Program.
All incomplete baselines are evaluated over five runs, with
results averaged across runs.

\begin{table}[!htbp]
\centering
\caption{Solving results on the original benchmark suites
and Extend-Program.}
\label{tab:app-rq2-source-collections}
\small
\setlength{\tabcolsep}{3pt}
\renewcommand{\arraystretch}{1.1}
\begin{tabular*}{\linewidth}{@{}@{\extracolsep{\fill}}lrrrrrrr@{}}
\toprule
Solver & SAT & Error & OOM & Timeout & Unknown & Invalid & PAR-2 (s) \\
\midrule
\multicolumn{8}{@{}l}{\textit{JFS suite (143 retained, 17 UNSAT excluded)}} \\
JFS & 87.0 & \textbf{0} & \textbf{0} & 56.0 & \textbf{0} & \textbf{0} & 949.75 \\
\toolname & \textbf{143} & \textbf{0} & \textbf{0} & \textbf{0} & \textbf{0} & \textbf{0} & \textbf{2.24} \\
\midrule
\multicolumn{8}{@{}l}{\textit{Grater suite (234 retained, 0 UNSAT excluded)}} \\
Grater & 169.8 & \textbf{0} & \textbf{0} & 5.0 & \textbf{0} & 59.2 & 662.26 \\
\toolname & \textbf{234} & \textbf{0} & \textbf{0} & \textbf{0} & \textbf{0} & \textbf{0} & \textbf{1.54} \\
\midrule
\multicolumn{8}{@{}l}{\textit{XSat suite (118 retained, 96 UNSAT excluded)}} \\
XSat & 55.0 & \textbf{0} & \textbf{0} & \textbf{0} & 52.0 & 11.0 & 1,284.71 \\
\toolname & \textbf{118} & \textbf{0} & \textbf{0} & \textbf{0} & \textbf{0} & \textbf{0} & \textbf{2.63} \\
\midrule
\multicolumn{8}{@{}l}{\textit{StageSAT suite (352 retained, 96 UNSAT excluded)}} \\
StageSAT & 322.8 & \textbf{0} & \textbf{0} & 2.0 & 27.2 & \textbf{0} & 207.72 \\
StageSAT-14C & 338.2 & \textbf{0} & \textbf{0} & 2.0 & 11.8 & \textbf{0} & 103.48 \\
\toolname & \textbf{352} & \textbf{0} & \textbf{0} & \textbf{0} & \textbf{0} & \textbf{0} & \textbf{1.93} \\
\midrule
\multicolumn{8}{@{}l}{\textit{goSAT suite (118 retained, 96 UNSAT excluded)}} \\
goSAT & 84.4 & \textbf{0} & \textbf{0} & \textbf{0} & 32.4 & 1.2 & 683.47 \\
\toolname & \textbf{118} & \textbf{0} & \textbf{0} & \textbf{0} & \textbf{0} & \textbf{0} & \textbf{2.63} \\
\midrule
\multicolumn{8}{@{}l}{\textit{QSF SMT-LIB suite (236 retained, 30 UNSAT excluded)}} \\
QSF & 157.6 & \textbf{0} & \textbf{0} & 34.2 & \textbf{0} & 44.2 & 797.30 \\
\toolname & \textbf{236} & \textbf{0} & \textbf{0} & \textbf{0} & \textbf{0} & \textbf{0} & \textbf{1.37} \\
\midrule
\multicolumn{8}{@{}l}{\textit{Extend-Program (1,588 retained, 90 UNSAT excluded)}} \\
QSF & 1,552.6 & \textbf{0} & \textbf{0} & 35.4 & \textbf{0} & \textbf{0} & 54.06 \\
\toolname & \textbf{1,555} & \textbf{0} & \textbf{0} & \textbf{33} & \textbf{0} & \textbf{0} & \textbf{49.97} \\
\bottomrule
\end{tabular*}
\end{table}

\begin{figure}[!htbp]
    \centering
    \includegraphics[width=\linewidth]{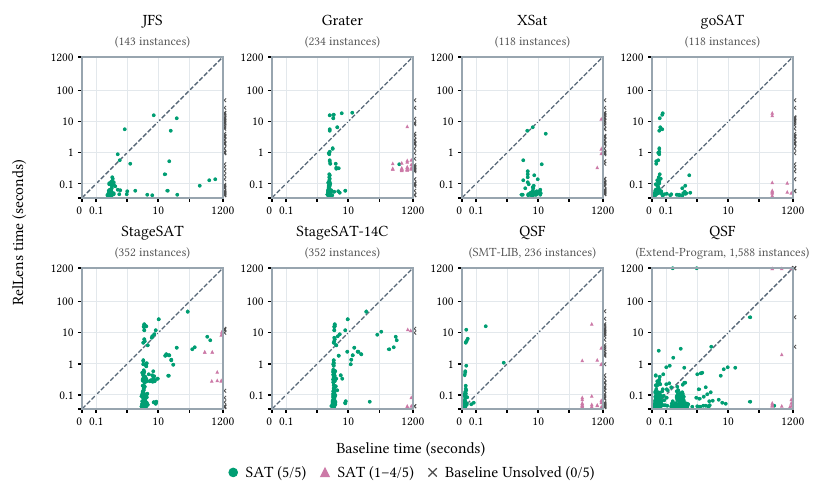}
    \caption{Per-instance runtime scatter plots on the original benchmark suites and Extend-Program.}
    \Description{Per-instance runtime scatter plots compare RelLens with
    incomplete baselines on their original suites and with QSF on
    Extend-Program. The horizontal axis shows baseline runtime and the
    vertical axis shows RelLens runtime, both in seconds.
    Green circles, purple triangles, and gray crosses indicate validated
    SAT results in all, some, or none of the five baseline runs, respectively.
    The diagonal marks equal runtime; many points below it show lower
    runtimes for RelLens. On Extend-Program, points on the right and top
    boundaries, excluding the upper-right corner, show instances solved
    only by RelLens or QSF, respectively.}
    \label{fig:app-original-suite-runtime-scatter}
\end{figure}

\parahead{Original benchmark suites.}
Across the six original benchmark suites,
\toolname solves all 1,201 retained instances,
whereas each incomplete baseline solves fewer instances
on its respective suite on average.

The PAR-2 results further demonstrate this performance
advantage.
Across the six suites, \toolname achieves PAR-2 scores
ranging from 1.37\,s to 2.63\,s, compared with
103.48\,s to 1,284.71\,s for the incomplete baselines.
Compared with the best-performing incomplete baseline
on each suite, \toolname reduces PAR-2 by
98.1\%--99.8\%.

\Cref{fig:app-original-suite-runtime-scatter} further
compares the runtimes of \toolname and the incomplete
baselines on individual instances.
For instances solved by both solvers, many points lie
below the diagonal, indicating that \toolname solves
them faster.
More importantly, the right-boundary points represent
instances that the corresponding baseline solves in none of the five runs, many of which are solved by \toolname
within the time limit.
Although goSAT and QSF outperform \toolname on some
individual instances, the per-instance comparisons
are consistent with the aggregate results, demonstrating
that the performance advantage of \toolname extends
beyond the common supported benchmark subset
to the original evaluation suites of the incomplete baselines.

\parahead{Extend-Program.}
On the 1,588 instances in Extend-Program, \toolname
solves 1,555 instances, more than QSF's
five-run average of 1,552.6.
It also achieves a lower PAR-2 score of 49.97\,s,
compared with 54.06\,s for QSF, demonstrating
an overall performance advantage.

In the Extend-Program panel of
\Cref{fig:app-original-suite-runtime-scatter},
the right boundary represents instances that QSF solves
in none of the five runs, whereas the top boundary
represents instances that \toolname fails to solve
within the time limit.
The upper-right corner contains instances unsolved
by both solvers.
Excluding the upper-right corner, points on the right
boundary represent instances solved only by \toolname,
while points on the top boundary represent instances
solved by QSF in at least one run but not by \toolname.
Among jointly solved instances, points below the diagonal
indicate lower runtimes for \toolname, whereas points
above the diagonal indicate lower runtimes for QSF.
These results demonstrate complementary strengths
between the two solvers.

\FloatBarrier

\end{document}